\documentclass[11pt]{article}
\usepackage[T1]{fontenc}
\usepackage{lmodern}
\usepackage[a4paper,margin=20mm]{geometry}
\usepackage{amsmath,amssymb,amsthm,mathtools}
\usepackage{microtype,booktabs,array,enumitem,capt-of,needspace}
\usepackage{tikz}
\usetikzlibrary{arrows.meta,decorations.pathreplacing,calc,positioning}
\usepackage[colorlinks=true,linkcolor=blue!60!black,citecolor=green!40!black,urlcolor=blue!60!black,bookmarksnumbered=true]{hyperref}
\usepackage[nameinlink,capitalise]{cleveref}
\hypersetup{
  bookmarksdepth=2,linktoc=all,
  pdftitle={Optimal sequential unitary inversion},
  pdfauthor={Dmitry Grinko, Seiseki Akibue, Michał Studziński, Satoshi Yoshida, Mio Murao, Maris Ozols}
}
\numberwithin{equation}{section}
\allowdisplaybreaks

\newtheorem{theorem}{Theorem}[section]
\newtheorem{lemma}[theorem]{Lemma}
\newtheorem{proposition}[theorem]{Proposition}
\newtheorem{corollary}[theorem]{Corollary}
\theoremstyle{definition}
\newtheorem{definition}[theorem]{Definition}
\newtheorem{example}[theorem]{Example}
\newtheorem{remark}[theorem]{Remark}

\newcommand{\CC}{\mathbb{C}}
\newcommand{\RR}{\mathbb{R}}
\newcommand{\U}{\mathrm{U}}
\newcommand{\SU}{\mathrm{SU}}

\newcommand{\SYT}{\operatorname{SYT}}

\newcommand{\Tr}{\operatorname{Tr}}

\newcommand{\diag}{\operatorname{diag}}
\newcommand{\one}{\mathbf{1}}

\newcommand{\nmin}{n_{\min}}
\newcommand{\ket}[1]{|#1\rangle}
\newcommand{\bra}[1]{\langle #1|}
\newcommand{\braket}[2]{\langle #1|#2\rangle}
\newcommand{\proj}[1]{|#1\rangle\!\langle #1|}
\newcommand{\dket}[1]{|#1\rangle\!\rangle}
\newcommand{\dbra}[1]{\langle\!\langle #1|}
\newcommand{\dbraket}[2]{\langle\!\langle #1|#2\rangle\!\rangle}
\newcommand{\dproj}[1]{|#1\rangle\!\rangle\!\langle\!\langle #1|}

\makeatletter
\@for\ui@env:={theorem,lemma,proposition,corollary,definition,problem,remark,example}\do{%
  \edef\ui@tmp{\noexpand\AddToHook{env/\ui@env/begin}{\noexpand\crefalias{theorem}{\ui@env}}}\ui@tmp}
\makeatother
\crefname{problem}{Problem}{Problems}

\newcommand{\AC}{\mathrm{AC}}                   
\newcommand{\RC}{\mathrm{RC}}                   
\newcommand{\hook}{\operatorname{hook}}         
\newcommand{\Sym}{\operatorname{Sym}}           
\newcommand{\CG}{\mathrm{CG}}                   
\newcommand{\dCG}{\mathrm{dCG}}                 
\newcommand{\Fopt}{f^\star}                     
\newcommand{\Racah}{F}                          
\newcommand{\nclean}{n_{\mathrm{clean}}}         
\newcommand{\Energy}{\mathcal{E}}               
\newcommand{\pend}{m}                           
\newcommand{\Sq}{R}                             
\newcommand{\reg}[1]{\mathsf{#1}}               
\newcommand{\rc}[1]{\mathfrak{c}_{#1}}            

\colorlet{invMuted}{black!65}
\colorlet{invGrid}{black!40}
\definecolor{invAccent}{HTML}{315F96}
\definecolor{invMark}{HTML}{9FBDDE}
\definecolor{invContrast}{HTML}{F4D99C}
\tikzset{
  inv figure/.style={font=\footnotesize,line join=round,line cap=round},
  inv cell/.style={draw=black,fill=white,line width=.42pt},
  inv marked/.style={inv cell,fill=invMark},
  inv secondary/.style={inv cell,fill=invContrast},
  inv open/.style={inv cell,fill=black!6,line width=.5pt,dash pattern=on 2pt off 1.15pt},
  inv formal/.style={inv cell,line width=.72pt,densely dotted},
  inv arrow/.style={-{Stealth[length=4pt,width=3.7pt]},draw=black,line width=.55pt},
  inv secondary arrow/.style={inv arrow,draw=invMuted},
  inv small/.style={font=\scriptsize,inner sep=0pt},
  inv label/.style={font=\footnotesize,inner sep=1.5pt}
}
\newcommand{\InvDiagram}[1]{%
  \foreach \iw [count=\ir] in {#1}{%
    \foreach \ic in {1,...,\iw}{\draw[inv cell] (\ic-1,1-\ir) rectangle ++(1,-1);}}}
\newcommand{\InvCell}[4]{%
  \draw[#1] (#3-1,1-#2) rectangle ++(1,-1);
  \node[inner sep=0pt] at (#3-.5,.5-#2) {#4};}

\colorlet{bdEdge}{black!26}
\tikzset{
  bdarrow/.style={-{Stealth[length=2.7pt,width=2.4pt]},draw=black,line width=.60pt},
  bdneg/.style={dash pattern=on 1.65pt off 1.05pt},
  bdlab/.style={font=\scriptsize,inner sep=0pt},
  bdcontent/.style={inner sep=.3pt,font=\fontsize{7}{8}\selectfont}
}

\newcommand{\InvCircuitStyle}{%
  \tikzset{operator/.append style={fill=white,draw=black},
           inv query/.style={fill=invMark!60,draw=black},
           circle phase/.append style={draw=black,fill=black}}}

\usepackage{quantikz}

\title{\vspace{-1.5em}Optimal sequential unitary inversion}
\author{%
  Dmitry Grinko\textsuperscript{1,2,3,}\thanks{Corresponding author (\href{mailto:d.grinko@uva.nl}{\texttt{d.grinko@uva.nl}}).}
  \qquad Seiseki Akibue\textsuperscript{4,5} \qquad Michał Studziński\textsuperscript{6}\\[0.3em]
  Satoshi Yoshida\textsuperscript{7} \qquad Mio Murao\textsuperscript{7,8} \qquad Maris Ozols\textsuperscript{1,2,3}\\[0.6em]
  {\small\renewcommand{\arraystretch}{1.1}%
  \begin{tabular}{@{}c@{}}
    \textsuperscript{1}\,QuSoft, Amsterdam, The Netherlands\\
    \textsuperscript{2}\,Institute for Logic, Language and Computation, University of Amsterdam, The Netherlands\\
    \textsuperscript{3}\,Korteweg-de Vries Institute for Mathematics, University of Amsterdam, The Netherlands\\
    \textsuperscript{4}\,NTT Communication Science Laboratories, NTT, Inc., Japan\\
    \textsuperscript{5}\,NTT Research Center for Theoretical Quantum Information, NTT, Inc., Japan\\
    \textsuperscript{6}\,International Centre for Theory of Quantum Technologies, University of Gdańsk, Poland\\
    \textsuperscript{7}\,Department of Physics, Graduate School of Science, The University of Tokyo, Japan\\
    \textsuperscript{8}\,Trans-Scale Quantum Science Institute, The University of Tokyo, Japan
  \end{tabular}}}
\date{}

\begin{document}
\begingroup
\hypersetup{hidelinks}
\maketitle
\vspace{-1.5em}
\endgroup
\setlength{\abovedisplayskip}{8pt plus 2pt minus 3pt}
\setlength{\belowdisplayskip}{8pt plus 2pt minus 3pt}
\setlength{\abovedisplayshortskip}{0pt plus 2pt}
\setlength{\belowdisplayshortskip}{5pt plus 2pt minus 2pt}

\begin{abstract}
How many applications of a black-box unitary does one need to reverse it exactly?
We prove that the minimum number of sequential forward queries for exact deterministic inversion is $d^2+1$ in every dimension $d\geq3$, compared with the known four queries for qubits.
The clean version of the protocol, which restores all auxiliary registers to their initial pure state, requires exactly $d^2+d-1$ queries for every $d\geq2$.
We describe a protocol that achieves both minima simultaneously.
We explain the representation-theoretic structure of optimal inversion protocols and construct our circuit from a probability flow on Young diagrams.
For $d\geq3$ the optimal Haar-average entanglement fidelity equals $(n+1)/d^2$ for $0\leq n\leq d^2-3$ and falls strictly below this line at the next query.
\end{abstract}

\setcounter{tocdepth}{2}
\begingroup
\hypersetup{hidelinks}
\tableofcontents
\endgroup

\suppressfloats[t]
\section{Introduction}\label{intro:sec}

Quantum algorithms often use a unitary in both directions.
For example, quantum singular value transformation alternates a unitary and its adjoint~\cite{GSLW2019qsvt}.
Given a circuit, one can take the adjoints of its gates in reverse order.
With only forward access to a device implementing an unknown $U$, one must synthesize the inverse from repeated calls.

The order of the calls matters.
For $d\geq2$, no finite number of parallel calls to an unknown $U\in\U(d)$ suffices for deterministic exact inversion~\cite{QDSSM2019inversion,QDSSM2019probabilistic}.
A sequential circuit can process the output of one call before making the next and can retain a quantum memory.
For qubits, Yoshida, Soeda and Murao gave such a circuit with four calls~\cite{YSM2023qubit}, later simplified by Mo et al.~\cite{MZCLLW2025pqcomb}.
For arbitrary $d$, Chen et al.~\cite[Theorem~1]{CMLZW2024qura} used amplitude amplification to invert $U$ and reset the memory with $n\sim\frac{\pi}{2}d^2$ forward queries.
Odake, Yoshida and Murao proved a lower bound of $d^2$ queries even when the memory can be discarded~\cite[Corollary~3]{OYM2025lower}.
The qubit circuit meets this bound.
\begin{center}
\emph{How many forward queries are necessary and sufficient for exact sequential inversion?}
\end{center}
When $n$ queries do not suffice for exact inversion, the aim is to approximate $U^\dagger$ as closely as possible.
We measure the performance of a sequential circuit, or quantum comb, by its entanglement fidelity averaged over Haar-random $U$.
\begin{center}
\emph{What is the optimal fidelity for universal unitary inversion with $n$ sequential queries?}
\end{center}

\subsection{Our results}\label{intro:subsec:results}

Each query applies $U$ once, and all other gates are independent of $U$.
The same circuit must implement $\sigma\mapsto U^\dagger\sigma U$ for every $U$ and every input, including inputs entangled with a reference.
A \emph{clean} circuit also restores all auxiliary registers to their initial pure state, up to a global phase.

\begin{theorem}[Exact query complexity]\label{intro:thm:main}
Let $\nmin(d)$ denote the minimum query count for deterministic exact sequential inversion of $U\in\U(d)$ and $\nclean(d)$ the minimum for a clean circuit.
Then
\begin{equation}\label{intro:query-complexity}
\boxed{\nmin(2)=4,\qquad \nmin(d)=d^2+1\quad(d\geq3),\qquad
       \nclean(d)=d^2+d-1\quad(d\geq2).}
\end{equation}
For every $d\geq2$, a single circuit releases the inverted state after $\nmin(d)$ queries and resets all auxiliary registers after $\nclean(d)$ queries in total, without acting again on the released state.
\end{theorem}

For $d\geq3$, we give two optimal constructions for exact inversion.
The construction in \cref{app:perfect-flow} is simpler, while the one in \cref{con:sec} also achieves optimal clean inversion.

\Needspace{5\baselineskip}
For a qutrit the circuit of \cref{con:sec} releases the inverted state after ten queries.
One more query resets the memory, giving eleven queries in total compared with fourteen for the earlier circuit (\cref{intro:tab:queries}).
In general, the reset takes $d-2$ further queries for $d\geq3$ and one for $d=2$.
The key is to leave the memory in an antisymmetric subspace so that the remaining queries complete a totally antisymmetric state (\cref{end:subsec:clean}).

\begin{figure}[htbp]
\centering
\begin{minipage}[c]{0.47\textwidth}
\centering
\small
\begin{tabular}{@{}l@{\ \ }c@{\ \ }c@{\ \ }c@{\ \ }c@{\ \ }c@{}}
\toprule
Dimension $d$ & $3$ & $4$ & $5$ & $10$ & General $d\geq3$\\
\midrule
Chen et al.~\cite{CMLZW2024qura} & $14$ & $27$ & $39$ & $159$ & $\sim\frac\pi2d^2$\\
Optimal clean & $11$ & $19$ & $29$ & $109$ & $d^2+d-1$\\
\midrule
Optimal & $10$ & $17$ & $26$ & $101$ & $d^2+1$\\
\bottomrule
\end{tabular}
\captionof{table}{Forward queries for exact inversion.
The first two rows include a memory reset.}
\label{intro:tab:queries}
\end{minipage}\hfill
\begin{minipage}[c]{0.50\textwidth}
\centering
\begin{tikzpicture}[inv figure,x=.605cm,y=2.86cm,font=\scriptsize,
  inv linear/.style={circle,fill=invAccent,inner sep=1.5pt},
  inv optimal/.style={rectangle,rotate=45,draw=invAccent,fill=white,line width=.85pt,inner sep=1.65pt},
  inv upper/.style={invMuted,line width=.52pt,dash pattern=on 2.4pt off 1.65pt}]
  \draw[inv arrow] (0,0) -- (11.62,0) node[right] {$n$};
  \draw[inv arrow] (0,0) -- (0,1.15) node[above] {$\Fopt_{n,3}$};
  \foreach \x in {0,...,11} \draw[black] (\x,0) -- (\x,-.022) node[below] {$\x$};
  \foreach \y/\value in {0/0,.33333/\frac13,.66667/\frac23,1/1}
    \draw[black] (0,\y) -- (-.11,\y) node[left] {$\value$};
  \foreach \x/\lab in {6/{d^2-3},10/{d^2+1}}{
    \draw[invGrid,densely dotted,line width=.62pt] (\x,.02) -- (\x,1.052);
    \node[anchor=south] at (\x,1.05) {$n=\lab$};
  }
  \draw[inv upper] (0,{1/9}) -- (8,1) -- (11.35,1);
  \foreach \x in {0,...,6}
    \node[inv linear] at (\x,{(\x+1)/9}) {};
  \foreach \x/\y in {7/.887137,8/.967585,9/.999786,10/1,11/1}
    \node[inv optimal] at (\x,\y) {};
  \node[inner sep=1pt] (nine) at (8.05,.64) {$0.999786$};
  \draw[-{Stealth[length=2.8pt]},black,line width=.45pt] (nine.north) -- (8.94,.945);
  \node[inv linear] at (.71,1) {};
  \node[inv optimal] at (.71,.85) {};
  \draw[inv upper] (.34,.70) -- (1.08,.70);
  \foreach \y/\txt in {1/{optimal value $\tfrac{n+1}{d^2}$},.85/{optimal value},.70/{$\min\bigl(1,\tfrac{n+1}{d^2}\bigr)$}}
    \node[anchor=west,inner sep=1pt] at (1.23,\y) {\txt};
\end{tikzpicture}%
\caption{Optimal qutrit fidelity.
At nine queries it is strictly below one (\cref{ex:subsec:certificates}).}
\label{intro:fig:fidelity}
\end{minipage}
\end{figure}

To test an $n$-query inverter, we apply $U$ to half of a maximally entangled pair and pass that half through the circuit.
The probability of recovering the pair is the entanglement fidelity to the inverse channel.
Let $\Fopt_{n,d}$ be its largest Haar average over all such inverters (\cref{sdp:fidelity}).
The minimum worst-case error in half the diamond norm is then $1-\Fopt_{n,d}$ (\cref{diamond:sec}).
Chen, Yu and Zhang proved $\Fopt_{n,d}\leq(n+1)/d^2$~\cite[Theorem~3.7]{CYZ2025approximation}.
For $n\leq d-1$, estimating $U$ and inverting the estimate attains this bound~\cite[Theorem~5]{YKSQM2026correspondence}.
We determine how long the bound remains tight.

\begin{theorem}[Sharp range of the linear fidelity bound]\label{intro:thm:fidelity}
For every $d\geq3$,
\begin{equation}\label{intro:fidelity}
\Fopt_{n,d}=\frac{n+1}{d^2}\quad(0\leq n\leq d^2-3),
\qquad
\Fopt_{d^2-2,d}<\frac{d^2-1}{d^2}.
\end{equation}
\end{theorem}

For qutrits the fidelity reaches $7/9$ at six queries and one at ten (\cref{intro:fig:fidelity}).
For the three intervening query counts, rational certificates give $0.887137$, $0.967585$ and $0.999786$ to six decimal places (\cref{ex:subsec:certificates}).

Our results and a variant of our explicit protocol also yield the following optimal query counts for repeated inversion.

\begin{theorem}[Optimal repeated inversion]\label{intro:thm:repeated}
Let $d\geq3$ and $r\geq2$.
Suppose a sequential circuit must invert the same unknown $U\in\U(d)$ exactly on $r$ successive inputs, releasing each output before the next input arrives.
With a fixed query schedule, the minimum query counts without and with a final memory reset are, respectively,
\begin{equation}\label{intro:repeated}
 \nmin(d,r)=2+r(d^2-1),\qquad
 \nclean(d,r)=\nmin(d,r)+
 \begin{cases}
  4 & d=3,\\
  d-2 & d\geq4 .
 \end{cases}
\end{equation}
A single circuit attains both minima.
It prepares the memory with two queries and uses $d^2-1$ queries per input.
After each output it can either reuse the memory or reset it.
\end{theorem}

We prove the first formula just after \cref{choi:thm} and the second in \cref{choi:thm:reset}.

Our starting point is a semidefinite program (SDP) for the optimal fidelity with $n$ queries.
We use the symmetry under independent changes of the input and output bases of $U$ to reduce the SDP to small matrices indexed by Young diagrams (\cref{sdp:sec}).
This reduction gives a formula for $\Fopt_{n,d}$ valid for every $n$ (\cref{flow:thm:fidelity}).
For $d\geq3$, the constraints of the reduced SDP rule out fidelity one at $n=d^2$ and equality in the linear bound at $n=d^2-2$ (\cref{lb:sec}).
We construct optimal solutions for exact inversion in \cref{con:sec} and for the entire linear fidelity range in \cref{fid:sec}.
\Cref{circ:sec} shows how to turn these solutions into sequential circuits.

In \cref{app:models} we give a common flow formulation for the three query models studied by Quintino and Ebler~\cite{QE2022deterministic}.
Parallel circuits ($\mathrm{PAR}$) prepare all query inputs in advance.
Sequential circuits ($\mathrm{SEQ}$) make the queries in a fixed order and can use earlier outputs to prepare later inputs.
General processes ($\mathrm{GEN}$) also allow indefinite causal order.
All three models use the same formula for the fidelity in terms of the final distribution of the flow.
We characterize which distributions each model can reach.

\subsection{Related work}\label{intro:subsec:related}

The query complexity changes if the circuit may report failure.
With $d-1$ parallel queries one can implement $\overline U$ up to a phase on the antisymmetric subspace~\cite{MSM2019conjugation}.
Gate teleportation then gives its transpose $U^\dagger$ for one measurement outcome.
Even a nonzero success probability requires $d-1$ queries~\cite{QDSSM2019inversion,QDSSM2019probabilistic}.
For deterministic approximate inversion one can instead learn $U$ and invert the estimate~\cite{BCDFP2010learning,YKSQM2026correspondence}.
Achieving a small constant error still requires $\Omega(d^2)$ queries~\cite{CYZ2025approximation}.

Other ways to reverse dynamics include dynamical decoupling~\cite{VKL1999decoupling}, refocusing~\cite{SCHL2016refocusing}, probabilistic resetting~\cite{Navascues2018resetting,TDN2020translating} and Hamiltonian simulation~\cite{OKSM2024hamiltonian}.
Quintino and Ebler compared parallel and sequential circuits using quantum combs~\cite{CDP2008architecture,CDP2009framework,QE2022deterministic}.
Our gates use the representation-theoretic decomposition of symmetric combs in~\cite{GYMO2025sequential}.

\section{Notation and representation theory}\label{pre:sec}
\suppressfloats[t]

Register $\reg X$ has finite-dimensional Hilbert space $\mathcal X$.
The defining representation of $\U(d)$ acts on $\mathcal{W}_\square\coloneqq \CC^d$, where $\square\coloneqq (1)$ is the one-box diagram.
We use normalized Haar measure on $\U(d)$ and the computational basis for conjugates and transposes.
We write $X\succeq0$ for positivity.
Kets may be unnormalized.
For an operator $Z$ on $\mathcal{W}_\square$ and a channel $\Phi$ our conventions are
\begin{equation}\label{pre:choi}
 \dket{Z}\coloneqq \sum_a\ket a\otimes Z\ket a,\qquad
 \dbraket{Z}{Z'}=\Tr(Z^\dagger Z'),\qquad
 \operatorname{Choi}(\Phi)\coloneqq \sum_{a,a'}\ket a\!\bra{a'}\otimes\Phi(\ket a\!\bra{a'}).
\end{equation}
For Kraus operators $K_e$ this gives $\operatorname{Choi}(\Phi)=\sum_e\dproj{K_e}$.
We suppress permutations of labelled factors in tensor formulas.

To decompose the action of $U$ on several wires, we label the irreducible representations by Young diagrams.
We identify a partition $\lambda\vdash i$ with a Young diagram with $i$ cells and weakly decreasing row lengths $\lambda_1,\lambda_2,\ldots$ from top to bottom.
We write $\lambda\vdash_d i$ for at most $d$ rows, $(3^2,1)$ for $(3,3,1)$ and $\varnothing$ for the empty diagram.
Cell $b=(r,c)$ in row $r$ and column $c$ has \emph{content} $c_b\coloneqq c-r$.
The total content of $\lambda$ is $C(\lambda)\coloneqq \sum_{b\in\lambda}c_b$.

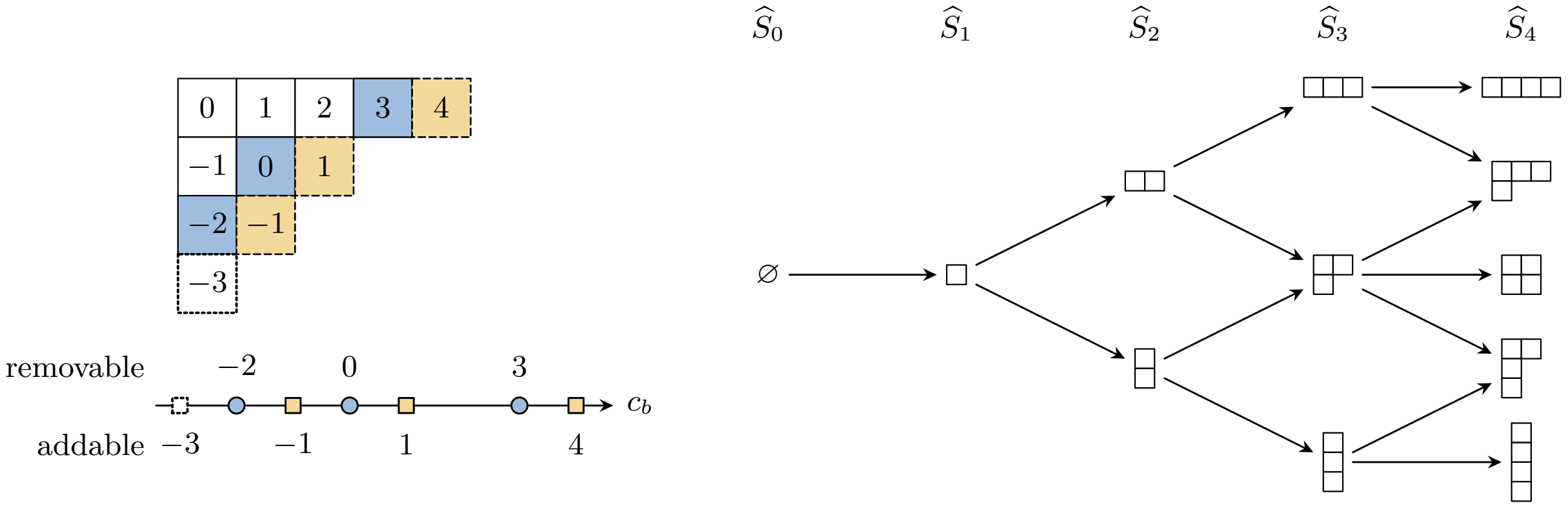
\begin{figure}[htbp]
\centering
\begin{tikzpicture}[inv figure,x=1cm,y=1cm]
  \begin{scope}[shift={(2.14,2.01)},x=.60cm,y=.60cm]
    \InvDiagram{4,2,1}
    \foreach \r/\c/\content in {1/1/0,1/2/1,1/3/2,2/1/-1}
      \node at (\c-.5,.5-\r) {$\content$};
    \foreach \r/\c/\content in {1/4/3,2/2/0,3/1/-2}
      {\InvCell{inv marked}{\r}{\c}{$\content$}}
    \foreach \r/\c/\content in {1/5/4,2/3/1,3/2/-1}
      {\InvCell{inv open,fill=invContrast}{\r}{\c}{$\content$}}
    \InvCell{inv formal}{4}{1}{$-3$}
  \end{scope}
  \begin{scope}[shift={(2.16,-1.34)},x=.58cm,y=1cm]
    \draw[inv arrow] (-.42,0) -- (7.66,0) node[right] {$c_b$};
    \node[inv label,anchor=east] at (-.52,.40) {removable};
    \node[inv label,anchor=east] at (-.52,-.40) {addable};
    \foreach \v in {-2,0,3}{
      \filldraw[inv marked,line width=.56pt] (\v+3,0) circle (2.35pt);
      \node at (\v+3,.40) {$\v$};
    }
    \draw[inv formal] (0,0) ++(-2.2pt,-2.2pt) rectangle ++(4.4pt,4.4pt);
    \node at (0,-.40) {$-3$};
    \foreach \v in {-1,1,4}{
      \draw[inv secondary,line width=.56pt] (\v+3,0) ++(-2.2pt,-2.2pt) rectangle ++(4.4pt,4.4pt);
      \node at (\v+3,-.40) {$\v$};
    }
  \end{scope}
  \begin{scope}[shift={(8.19,0)},x=1.93cm,y=.96cm,
    branch/.style={inner sep=2.5pt}]
    \foreach \i in {0,...,4}
      \node at (\i,2.68) {$\widehat S_{\i}$};
    \newcommand{\InvBranchVertex}[3]{%
      \node[branch] (#1) at (#2) {\tikz[x=.2cm,y=.2cm]{\InvDiagram{#3}}};}
    \node[branch] (root) at (0,0) {$\varnothing$};
    \InvBranchVertex{one}{1,0}{1}
    \InvBranchVertex{two}{2,1}{2}
    \InvBranchVertex{eleven}{2,-1}{1,1}
    \InvBranchVertex{three}{3,2}{3}
    \InvBranchVertex{hook}{3,0}{2,1}
    \InvBranchVertex{column}{3,-2}{1,1,1}
    \InvBranchVertex{four}{4,2}{4}
    \InvBranchVertex{trione}{4,1}{3,1}
    \InvBranchVertex{square}{4,0}{2,2}
    \InvBranchVertex{leg}{4,-1}{2,1,1}
    \InvBranchVertex{longleg}{4,-2}{1,1,1,1}
    \foreach \from/\toNode in {root/one,one/two,one/eleven,
                                two/three,two/hook,eleven/hook,eleven/column,three/four,three/trione,
                                hook/trione,hook/square,hook/leg,column/leg,column/longleg}
      \draw[inv arrow] (\from) -- (\toNode);
  \end{scope}
\end{tikzpicture}%
\caption{On the left, circles and squares mark the contents of removable and addable cells of $(4,2,1)$, respectively.
The dotted cell $(4,1)$ is formal for $d=3$.
In the Bratteli diagram for $S_4$ on the right, one path to $(2,1)$ passes through $(2)$ and the other through $(1,1)$.}
\label{pre:fig:young}
\end{figure}

The \emph{corners} of $\lambda$ are the cells we can add or remove to obtain another diagram.
The addable cells $\AC(\lambda)$ and removable cells $\RC(\lambda)$ interlace in content, starting and ending with an addable cell (\cref{pre:fig:young}).
Thus $r$ removable cells give $r+1$ addable cells, with $|c_b-c_y|\geq2$ for distinct addable $b,y$.
We write $\AC_d(\lambda)$ for the addable cells in the \emph{physical} rows $1,\ldots,d$.
A diagram with $d$ rows also admits the \emph{formal cell} $(d+1,1)$ of content $-d$.

The \emph{Bratteli diagram} for $S_0\hookrightarrow S_1\hookrightarrow\cdots\hookrightarrow S_N$ records successive restrictions~\cite{OV1996symmetric}.
Level $i$ lists the irreducible representations of $S_i$, denoted collectively by $\widehat S_i$.
For $\lambda\vdash i$, we write $\varphi_\lambda\colon S_i\to\U(\mathcal S_\lambda)$ for the irreducible representation on the \emph{Specht module} $\mathcal S_\lambda$.

Let $\lambda-\square$ be the set of diagrams obtained by removing one cell from $\lambda$.
For $i\geq1$ the branching rule gives
\[
 \left.\varphi_\lambda\right|_{S_{i-1}}
 \cong\bigoplus_{\beta\in\lambda-\square}\varphi_\beta .
\]
Starting at the root $\varnothing$, we draw an \emph{edge} $\beta\to\lambda$ for each summand, so each step to the right adds one cell.
The resulting graph is Young's lattice through level $N$ (\cref{pre:fig:young}).
The level of the edge $\beta\to\lambda$ is $i\coloneqq |\lambda|$.

On $d$-dimensional systems we retain only diagrams with at most $d$ rows.
For example, at $d=3$ this removes just the vertex $(1^4)$ and its incoming edge from \cref{pre:fig:young}.
An edge $\lambda\to\mu$ in this restricted diagram adds a cell $a\in\AC_d(\lambda)$, so $\mu=\lambda+a$ and $\lambda=\mu-a$.
We write $\mu\in\lambda+_d\square$ for a child of $\lambda$ and $\lambda\in\mu-\square$ for a parent of $\mu$.
Distinct diagrams of equal size have at most one common parent, their intersection.

For $\lambda\vdash_d i$, let $\mathcal{W}_\lambda$ be the \emph{Weyl module} of highest weight $\lambda$.
We denote the corresponding irreducible unitary representation by
\[
 \rho_\lambda\colon\U(d)\longrightarrow\U(\mathcal{W}_\lambda),\qquad U\longmapsto\rho_\lambda(U).
\]
In particular, $\rho_\square(U)=U$.
The hook-content and Weyl dimension formulas give~\cite{FH1991representation}
\begin{equation}\label{pre:dimensions}
s(\lambda)\coloneqq \dim\mathcal W_\lambda
=\prod_{b\in\lambda}\frac{d+c_b}{\hook_\lambda(b)}
=\prod_{1\leq j<k\leq d}\frac{\ell_j-\ell_k}{k-j},
\qquad \ell_j\coloneqq \lambda_j-j ,
\end{equation}
where the hook length $\hook_\lambda(b)$ counts $b$, the cells to its right in the same row and the cells below it in the same column.
For the empty diagram, $\mathcal{W}_\varnothing=\CC$, $\rho_\varnothing(U)=1$ and $s(\varnothing)=1$.

The Clebsch--Gordan block $\CG_{\lambda,\nu}^\mu\colon \mathcal{W}_\lambda\otimes \mathcal{W}_\nu\to \mathcal{W}_\mu$ selects a copy of $\mathcal{W}_\mu$.
For $\nu=\square$ we write $\CG_\lambda^\mu$.
By the Pieri rule each child occurs once in the unitary
\begin{equation}\label{pre:pieri}
 \CG_\lambda\colon \mathcal{W}_\lambda\otimes \mathcal{W}_\square
 \longrightarrow\bigoplus_{\mu\in\lambda+_d\square}\mathcal{W}_\mu .
\end{equation}
Each block intertwines the two actions, so $\CG_\lambda^\mu(\rho_\lambda(U)\otimes U)=\rho_\mu(U)\CG_\lambda^\mu$ for every $U\in\U(d)$.
For the edge $\lambda\to\mu$, the \emph{Clebsch--Gordan coefficients} are
\begin{equation}\label{pre:cg}
 \CG_\lambda^\mu(q;p,y)\coloneqq \bra q\CG_\lambda^\mu(\ket p\otimes\ket y),\qquad
 1\leq p\leq s(\lambda),\quad 1\leq y\leq d,\quad 1\leq q\leq s(\mu).
\end{equation}
The adjoint $(\CG_\lambda^\mu)^\dagger$ embeds $\mathcal{W}_\mu$ isometrically into $\mathcal{W}_\lambda\otimes \mathcal{W}_\square$.

Applying the Pieri rule one wire at a time records a path in Young's lattice.
A standard tableau $T$ of shape $\lambda\vdash i$ is such a path $\varnothing\to\cdots\to\lambda$.
Iterating the branching rule gives an orthonormal basis of the Specht module $\mathcal{S}_\lambda$ indexed by the set $\SYT(\lambda)$ of these tableaux.
The hook length formula gives $d_\lambda\coloneqq \dim\mathcal{S}_\lambda=|\SYT(\lambda)|=i!/\prod_{b\in\lambda}\hook_\lambda(b)$~\cite{FH1991representation}.
Schur--Weyl duality gives~\cite{FH1991representation}
\begin{equation}\label{pre:schur-weyl}
 (\CC^d)^{\otimes i}\cong\bigoplus_{\lambda\vdash_d i}\mathcal{W}_\lambda\otimes\mathcal{S}_\lambda .
\end{equation}
In the \emph{Schur basis} $\ket{\lambda,p,T}$, $U^{\otimes i}$ acts on $p$ by $\rho_\lambda(U)$ and a wire permutation $\sigma\in S_i$ acts on $T$ by $\varphi_\lambda(\sigma)$.
Each new wire extends the path $T$ by one edge via the coefficients~\eqref{pre:cg}.

Suppose that the last two cells of a path $T$ are $a$ and then $b$.
Let $\tau$ exchange the last two wires.
In Young's orthogonal form~\cite{OV1996symmetric},
\begin{equation}\label{pre:swap}
 \tau\ket T=\frac{1}{c_b-c_a}\,\ket T
 +\sqrt{1-\frac{1}{(c_b-c_a)^2}}\;\ket{\tau T},
\end{equation}
where the path $\tau T$ adds $b$ and then $a$.
If only one order is possible, then $|c_b-c_a|=1$, and the second term is absent.
In \cref{pre:fig:young}, the last two contents on the way to $(2,1)$ are $1,-1$ on the upper path and $-1,1$ on the lower path.
With the upper path first, the matrix of $\tau$ is
\[
 \begin{pmatrix}-1/2&\sqrt3/2\\ \sqrt3/2&1/2\end{pmatrix}.
\]

\section{From sequential circuits to probability flows on Young's lattice}\label{sdp:sec}

We first derive a semidefinite program (SDP) for the optimal fidelity of sequential unitary inversion with a fixed number of queries.
Using symmetry, we reformulate the SDP as an optimization over probability flows on Young's lattice.
We then characterize the final distributions that give exact inversion and introduce the polynomials used to construct a perfect flow in \cref{con:sec}.

\subsection{The Gram semidefinite program}\label{sdp:subsec:setup}

\begin{figure}[t]
\centering
\scalebox{0.91}{\input{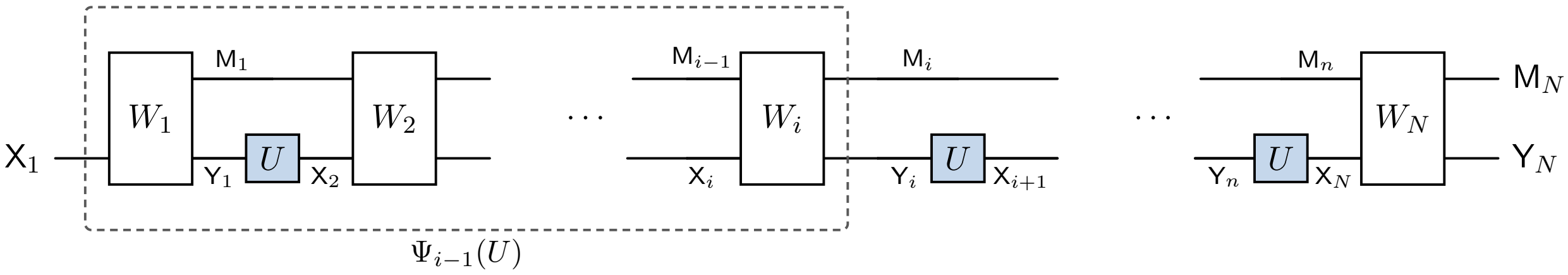}}
\caption{A sequential circuit with $n$ queries to $U$.
The dashed frame marks the prefix $\Psi_{i-1}(U)$ through gate $W_i$, corresponding to level $i$ of the Gram SDP.}
\label{sdp:fig:circuit}
\end{figure}

Fix $d\geq2$, $n\geq0$ and $N\coloneqq n+1$.
An $n$-query circuit alternates $N$ fixed isometries $W_i\colon\mathcal X_i\otimes\mathcal M_{i-1}\to\mathcal Y_i\otimes\mathcal M_i$ with calls to $U\colon\mathcal Y_i\to\mathcal X_{i+1}$ (\cref{sdp:fig:circuit}),
\begin{equation}\label{sdp:circuit}
 W(U)\coloneqq W_N(U\otimes I)W_{N-1}\cdots W_2(U\otimes I)W_1 .
\end{equation}
For $n=0$ we take $W(U)\coloneqq W_1$.
The spaces $\mathcal X_i,\mathcal Y_i$ are copies of $\mathcal X=\mathcal Y=\mathcal W_\square$, and the memory has arbitrary finite dimension with $\mathcal M_0\coloneqq\CC$.
By Stinespring dilation we may keep all measurement records and discarded registers in memory~\cite{CDP2009framework}.
Clean inversion requires resetting the entire memory.

The circuit inverts $U$ exactly if
\begin{equation}\label{sdp:exactness}
 \Tr_{\mathcal M_N}\bigl[W(U)\sigma W(U)^\dagger\bigr]=U^\dagger\sigma U
 \qquad\text{for all states }\sigma .
\end{equation}
For an orthonormal basis $\{\ket e\}$ of $\mathcal M_N$, the Kraus operators $K_e(U)\coloneqq(I\otimes\bra e)W(U)$ give the entanglement fidelity to the inverse channel and its Haar average,
\begin{equation}\label{sdp:fidelity}
 f_U(W)\coloneqq \frac1{d^2}\sum_e\bigl|\Tr\bigl(UK_e(U)\bigr)\bigr|^2,
 \qquad f(W)\coloneqq \int_{\U(d)}f_U(W)\,\mathrm dU,
 \qquad \Fopt_{n,d}\coloneqq\sup_W f(W).
\end{equation}
Since the target Choi state is pure, $f_U(W)=1$ precisely when every $K_e(U)$ is proportional to $U^\dagger$.
By continuity, $f(W)=1$ is therefore equivalent to~\eqref{sdp:exactness} for every $U$.

To eliminate the gates from the optimization, we collect the coefficients of each circuit prefix.
Replacing $U$ by a linear map $Z\colon\mathcal Y\to\mathcal X$, define the prefix through gate $W_{t+1}$ by
\begin{equation}\label{sdp:prefixes}
 \Psi_0(Z)\coloneqq W_1,\qquad
 \Psi_t(Z)\coloneqq W_{t+1}(Z\otimes I)\Psi_{t-1}(Z)\quad(1\leq t\leq n),\qquad
 \Psi_n(U)=W(U).
\end{equation}
The entries of $\Psi_t(Z)$ are homogeneous polynomials of degree $t$ in the entries of $Z$.
The tensors $\dket Z^{\otimes t}$ span $\mathcal Q_t\coloneqq\Sym^t(\mathcal Y\otimes\mathcal X)$.
Hence there is a unique \emph{coefficient operator} $\widehat{\Psi}_t\colon\mathcal X_1\otimes\mathcal Q_t\otimes\mathcal Y_{t+1}\to\mathcal M_{t+1}$ satisfying
\begin{equation}\label{sdp:coefficient}
 \widehat{\Psi}_t\bigl(\ket\psi\otimes\dket Z^{\otimes t}\otimes\ket y\bigr)
 =(\bra y\otimes I)\Psi_t(Z)\ket\psi
 \qquad\text{for all }\ket\psi,\ Z\text{ and basis vectors }\ket y.
\end{equation}
Its Gram matrix $X_t\coloneqq\widehat{\Psi}_t^\dagger\widehat{\Psi}_t$ has order $d^2\binom{t+d^2-1}{d^2-1}$, polynomial in $t$ for fixed $d$.

To express the fidelity as a linear function of $X_n$, define
\begin{equation}\label{sdp:payoff}
 \ket{\omega_n(U)}
 \coloneqq \sum_{a,b=1}^d U_{ab}\,\ket a_{\reg X_1}\otimes\dket U^{\otimes n}\otimes\ket b_{\reg Y_N},
 \qquad
 \Omega_n\coloneqq \frac1{d^2}\int_{\U(d)}\proj{\omega_n(U)}\,\mathrm dU .
\end{equation}
By~\eqref{sdp:coefficient}, $\bra e\widehat{\Psi}_n\ket{\omega_n(U)}=\sum_{a,b}U_{ab}\bra b K_e(U)\ket a=\Tr(UK_e(U))$, so
\begin{equation}\label{sdp:score}
 f_U(W)=\frac1{d^2}\bra{\omega_n(U)}X_n\ket{\omega_n(U)},\qquad
 f(W)=\Tr(\Omega_nX_n).
\end{equation}
Each fixed isometry $W_i$ preserves the inner product between the states in two runs of the circuit, even when the inputs and oracles differ.
The trace constraints below encode these equalities.

\begin{theorem}[Gram SDP]\label{sdp:thm:gram}
The optimal fidelity satisfies
\begin{equation}\label{sdp:gram}
\boxed{\begin{aligned}
 \Fopt_{n,d}=\max\ & \Tr\bigl(\Omega_n X_n\bigr)\\
 \text{s.t.}\ & X_t\succeq0\quad\text{on }\mathcal X_1\otimes\mathcal{Q}_t\otimes\mathcal Y_{t+1}\qquad(0\leq t\leq n),\\
 & \Tr_{\mathcal Y_1}X_0=I_{\mathcal X_1},\qquad
   \Tr_{\mathcal Y_{t+1}}X_t=X_{t-1}\otimes I_{\mathcal X_{t+1}}\qquad(1\leq t\leq n).
\end{aligned}}
\end{equation}
The last constraint equates quadratic forms on $\mathcal X_1\otimes\mathcal Q_t$.
Each feasible family gives a sequential circuit.
\end{theorem}

We prove \cref{sdp:thm:gram} in \cref{gauge:subsec:gram}.

Set $i\coloneqq t+1$.
Independent basis changes $U\mapsto AUB^\dagger$ act on $\dket U$ by $\overline B\otimes A$ and on the domain of $X_t$ by
\begin{equation}\label{red:action}
 R_t(A,B)\coloneqq A_{\mathcal X_1}\otimes
 \left.(\overline B\otimes A)^{\otimes t}\right|_{\mathcal{Q}_t}
 \otimes\overline B_{\mathcal Y_i},
 \qquad A,B\in\U(d).
\end{equation}
Conjugation by $R_t(A,B)$ and complex conjugation preserve~\eqref{sdp:gram} (\cref{gauge:subsec:last-query}).
Averaging over both symmetries lets us take $X_t$ real with $[X_t,R_t(A,B)]=0$ for all $A,B$.

Permuting the $t$ query pairs fixes $\mathcal Q_t$ pointwise, and $\dim\bigl((\mathcal S_\alpha\otimes\mathcal S_\beta)^{S_t}\bigr)=\delta_{\alpha\beta}$.
In the real Schur basis of \cref{gauge:lem:real}, taking invariants in~\eqref{pre:schur-weyl} and applying the Pieri rule twice gives
\begin{align}
 \mathcal Q_t
 &\cong\bigoplus_{\beta\vdash_d t}\mathcal W_\beta\otimes\overline{\mathcal W_\beta},\notag\\
 \mathcal X_1\otimes\mathcal Q_t
 &\cong\bigoplus_{\substack{\beta\vdash_d t\\\lambda\in\beta+_d\square}}
 \mathcal W_\lambda\otimes\overline{\mathcal W_\beta},\label{red:unique}\\
 \mathcal X_1\otimes\mathcal Q_t\otimes\mathcal Y_i
 &\cong\bigoplus_{\lambda,\mu\vdash_d i}
 \mathcal W_\lambda\otimes\overline{\mathcal W_\mu}\otimes\CC^{(\lambda-\square)\cap(\mu-\square)}.
 \label{red:pairs}
\end{align}
Since~\eqref{red:unique} is multiplicity-free, Schur's lemma gives one scalar equation per edge $\beta\to\lambda$.
In~\eqref{red:pairs}, it leaves a matrix $M_i^{\lambda\mu}$ on the common parents of $\lambda,\mu$.
We rescale its entries by the corresponding dimensions,
\begin{equation}\label{red:normalization}
 X_t=\bigoplus_{\lambda,\mu} I_{\mathcal W_\lambda}\otimes I_{\overline{\mathcal W_\mu}}\otimes M_i^{\lambda\mu},
 \qquad
 G_i^{\lambda\mu}[\beta,\beta']
 \coloneqq s(\mu)\sqrt{d_\beta d_{\beta'}}\,M_i^{\lambda\mu}[\beta,\beta'].
\end{equation}
This diagonal congruence preserves rank and positivity.
We call $G_i^{\lambda\lambda}$ the \emph{block} on $\lambda$.
For $\lambda\ne\mu$ the only possible common parent is $\lambda\cap\mu$, so $G_i^{\lambda\mu}$ and $G_i^{\mu\lambda}$ are separate \emph{scalars} when present.

To compare levels $i-1$ and $i$ in~\eqref{sdp:gram}, we exchange $\reg X_1$ and $\reg X_i$.
For $\alpha,\beta\vdash_d i-1$, the rows of $S^{\alpha\beta}$ index their common children $\lambda$ and the columns their common parents $\gamma$.
The entry $S^{\alpha\beta}_{\lambda\gamma}$ is the swap amplitude from $\gamma\to\beta\to\lambda$ to $\gamma\to\alpha\to\lambda$ in~\eqref{pre:swap},
\begin{equation}\label{red:swap}
 S^{\alpha\beta}_{\lambda\gamma}\coloneqq
 \begin{cases}
 (c_b-c_a)^{-1},&\alpha=\beta,\\[1mm]
 \sqrt{1-(c_b-c_a)^{-2}},&\alpha\ne\beta,
 \end{cases}
 \qquad \beta=\gamma+a,\quad\lambda=\beta+b .
\end{equation}
Thus $S^{\beta\beta}$ can be rectangular, while for $\alpha\ne\beta$ the only possible entry has $\gamma=\alpha\cap\beta$ and $\lambda=\alpha\cup\beta$.

For each block $G$, choose Gram vectors $\ket{g_\beta}$ with $G[\beta,\beta']=\braket{g_\beta}{g_{\beta'}}$.
Define the \emph{block energy} and \emph{level energy} by
\[
 \Energy(G)\coloneqq\sum_{\beta,\beta'}G[\beta,\beta']
 =\Bigl\|\sum_\beta\ket{g_\beta}\Bigr\|^2,\qquad
 \Energy_i\coloneqq\sum_{\lambda\vdash_d i}\Energy(G_i^{\lambda\lambda}).
\]

\Needspace{12\baselineskip}
\begin{lemma}[Symmetry reduced Gram SDP]\label{red:lem:program}
For $d\geq2$ and $N=n+1$, let $G_i^{\lambda\mu}$ be real symmetric matrices indexed by the common parents of $\lambda,\mu\vdash_d i$.
With $S^{\alpha\beta}$ as in~\eqref{red:swap}, the optimal fidelity is
\begin{equation}\label{eq:edge}
\boxed{\begin{aligned}
 \Fopt_{n,d}&=\max_G\ \frac{\Energy_N}{d^2}\\
 \text{s.t.}\quad
 &G_1^{\square,\square}=[1],\qquad G_i^{\lambda\mu}\succeq0
 &&(1\leq i\leq N,\ \lambda,\mu\vdash_d i),\\
 &\sum_{\mu\in\beta+_d\square}G_i^{\lambda\mu}[\beta,\beta]
 =\sum_{\alpha\in\lambda-\square}
 \bigl(S^{\alpha\beta}G_{i-1}^{\alpha\beta}(S^{\alpha\beta})^{\mathsf T}\bigr)[\lambda,\lambda]
 &&(2\leq i\leq N,\ \beta\to\lambda,\ |\lambda|=i).
\end{aligned}}
\end{equation}
Averaging any sequential circuit's Gram matrices gives a feasible family with $f(W)=\Energy_N/d^2$.
Conversely, each feasible family yields a sequential circuit with $f_U(W)=\Energy_N/d^2$ for all $U$.
\end{lemma}

\begin{proof}
The initial trace constraint gives $X_0=I/d$ by symmetry.
On each edge $\beta\to\lambda$, tracing out $\reg Y_i$ sums the $\beta$-diagonal entries of $G_i^{\lambda\mu}$ over $\mu$ by~\eqref{red:out}.
Exchanging $\reg X_1$ and $\reg X_i$ gives the sum on the right by~\eqref{red:in}.
Substituting~\eqref{red:payoff} and~\eqref{red:normalization} into~\eqref{sdp:score} gives
\[
 d^2 f_U(W)=\bra{\omega_n(U)}X_n\ket{\omega_n(U)}
 =\sum_{\lambda\vdash_d N}\frac{\Tr(\rho_\lambda(U)^\dagger\rho_\lambda(U))}{s(\lambda)}
 \Energy(G_N^{\lambda\lambda})=\Energy_N .
\]
Averaging preserves $f(W)$.
Conversely, undoing~\eqref{red:normalization} recovers a feasible family in~\eqref{sdp:gram}, which \cref{sdp:thm:gram} realizes by a circuit (\cref{circ:sec}).
\end{proof}

In particular, the optimal Haar-average fidelity is attainable uniformly in $U$.

A \emph{feasible family} satisfies~\eqref{eq:edge}.
For the edge $\beta\to\lambda$ with $\lambda=\beta+b$, we call the parent $\beta$ the \emph{background} and the added cell $b$ the \emph{pending cell}.
Level $i$ describes gate $W_i$ after $i-1$ queries.
We call the blocks between the first and final levels \emph{inner blocks}.
A \emph{final diagram} carries a nonzero final block.

\begin{example}[Zero or one query]\label{red:ex:small}
For $n=0$ the only block is $G_1^{\square,\square}=[1]$, and $\Fopt_{0,d}=1/d^2$.
For $n=1$ and $d\geq2$ the variables are four numbers $G_2^{\lambda\mu}\geq0$ on the diagrams $(2),(1,1)$ with the parent $\square$.
The single column of $S^{\square,\square}$ has entries $1$ and $-1$, so the two edge constraints are
\begin{equation}\label{red:one-query}
G_2^{(2),(2)}+G_2^{(2),(1,1)}=1,
\qquad
G_2^{(1,1),(2)}+G_2^{(1,1),(1,1)}=1 .
\end{equation}
Only the blocks enter $\Energy_2=G_2^{(2),(2)}+G_2^{(1,1),(1,1)}$, and the maximum $\Energy_2=2$ gives $\Fopt_{1,d}=2/d^2$.
\end{example}

\subsection{Probability flows and optimal fidelity}\label{prob:sec}

A flow distributes one unit of probability among the edges at each level of Young's lattice.
A scalar moves probability to a new background while keeping the pending cell fixed.
A block combines amplitudes from several incoming edges and can change the pending cell.
For each edge $\beta\to\lambda$, define the weights for adding and removing a cell by
\begin{equation}\label{prob:weights}
 w^+_{\beta\to\lambda}\coloneqq \frac{s(\lambda)}{d\,s(\beta)},\qquad
 w^-_{\lambda\to\beta}\coloneqq \frac{s(\beta)}{d\,s(\lambda)} .
\end{equation}
The forward weight $w^+_{\beta\to\lambda}$ is the relative dimension of $\mathcal W_\lambda$ in $\mathcal W_\beta\otimes\mathcal W_\square$.
The reverse weight $w^-_{\lambda\to\beta}$ is the relative dimension of $\mathcal W_\beta$ in $\mathcal W_\lambda\otimes\overline{\mathcal W_\square}$.
For $\overline{\mathcal W_\square}\cong\det^{-1}\otimes\bigwedge^{d-1}\mathcal W_\square$, Pieri adds a cell to $d-1$ distinct rows and the inverse determinant subtracts one from every row~\cite{FH1991representation}.
Thus
\begin{equation}\label{lb:cs}
 \sum_{\lambda\in\beta+_d\square}w^+_{\beta\to\lambda}=1,\qquad
 \sum_{\beta\in\lambda-\square}w^-_{\lambda\to\beta}\leq1,
 \quad\text{with equality in the second sum exactly when }\lambda_d>0 .
\end{equation}

Let $\lambda$ be a nonempty diagram with at most $d$ rows and $\overline{\square}$ the dual fundamental representation.
The Racah matrix $\Racah^{\overline{\square},\,\lambda,\,\square}_\lambda$ changes the coupling order of $\overline{\square}\otimes\lambda\otimes\square$ at fixed total representation $\lambda$.
For brevity, we write $\Racah_\lambda$ for the \emph{Racah recoupling isometry} obtained by restricting to Young's lattice.\footnote{%
Tensoring the first and total representations with $\det$ gives the equivalent notation $\Racah^{(1^{d-1}),\,\lambda,\,\square}_{\lambda+(1^d)}$.
The full Racah matrix is unitary and coincides with $\Racah_\lambda$ when $\lambda_d>0$.
When $\lambda_d=0$, the extra column of $\Racah^{\overline{\square},\,\lambda,\,\square}_\lambda$ has highest weight $(\lambda_1,\ldots,\lambda_{d-1},-1)$, which lies outside Young's lattice and has zero incoming amplitude.
The relative dimension of the omitted summand is $1-\sum_{\beta\in\lambda-\square}w^-_{\lambda\to\beta}$ in~\eqref{lb:cs}.}
Its~columns correspond to incoming edges $\lambda-a\to\lambda$ and its rows to outgoing edges $\lambda\to\lambda+y$.
With $s(\lambda)=\dim\mathcal W_\lambda$ and $c_b$ the content of $b$, we have
\begin{equation}\label{flow:local-map}
 \Racah_\lambda\colon\CC^{\RC(\lambda)}\longrightarrow\CC^{\AC_d(\lambda)},
 \qquad
 \Racah_\lambda[y,a]
 \coloneqq \bigl[\Racah^{\overline{\square},\,\lambda,\,\square}_\lambda\bigr]_{\lambda+y,\,\lambda-a}
 =\frac{\sqrt{s(\lambda+y)s(\lambda-a)}}{s(\lambda)(c_y-c_a)} .
\end{equation}
These matrix elements are the \emph{$F$-symbols}.
\Cref{gauge:lem:racah} derives this formula and proves $\Racah_\lambda^{\mathsf T}\Racah_\lambda=I$.

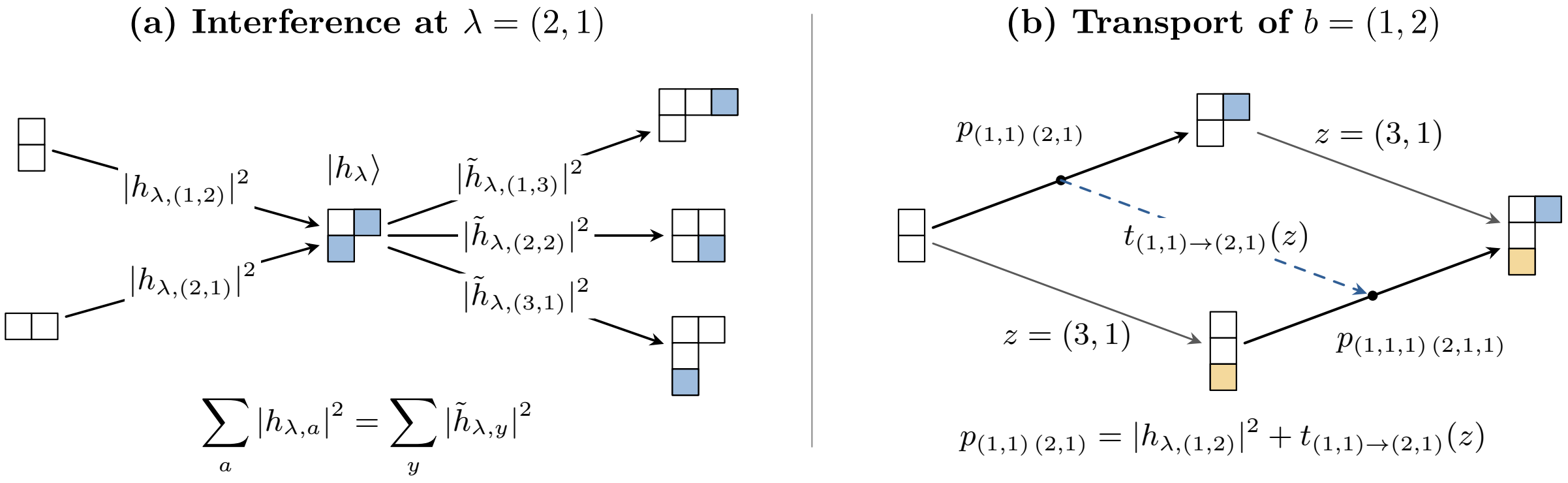
\begin{figure}[htbp]
\centering
\begin{tikzpicture}[inv figure,x=1cm,y=1cm,
  flow vertex/.style={inner sep=2pt},
  flow heading/.style={font=\small\bfseries,inner sep=1pt},
  flow label/.style={inv label,fill=white,inner sep=1pt},
  flow part/.style={inv arrow,line width=.7pt},
  flow pair/.style={inv arrow,line width=.76pt}]
  \newcommand{\flowvertex}[4]{%
    \node[flow vertex] (#1) at (#2) {\tikz[x=.265cm,y=.265cm]{\InvDiagram{#3}#4}};}
  \node[flow heading] at (3.68,2.14) {(a) Interference at $\lambda=(2,1)$};
  \node[flow heading] at (12.36,2.14) {(b) Transport of $b=(1,2)$};
  \draw[invGrid,line width=.45pt] (8.19,2.24) -- (8.19,-2.14);

  \flowvertex{col}{.28,.92}{1,1}{}
  \flowvertex{row}{.28,-.92}{2}{}
  \flowvertex{hook}{3.55,0}{2,1}{\InvCell{inv marked}{1}{2}{}\InvCell{inv marked}{2}{1}{}}
  \flowvertex{wide}{7.04,1.22}{3,1}{\InvCell{inv marked}{1}{3}{}}
  \flowvertex{square}{7.04,0}{2,2}{\InvCell{inv marked}{2}{2}{}}
  \flowvertex{tall}{7.04,-1.22}{2,1,1}{\InvCell{inv marked}{3}{1}{}}
  \draw[flow part] (col) -- node[midway,flow label] {$|h_{\lambda,(1,2)}|^2$} (hook);
  \draw[flow part] (row) -- node[midway,flow label] {$|h_{\lambda,(2,1)}|^2$} (hook);
  \foreach \out/\r/\c in {wide/1/3,square/2/2,tall/3/1}
    \draw[flow part] (hook) -- node[midway,flow label] {$|\tilde{h}_{\lambda,(\r,\c)}|^2$} (\out);
  \node[inv label] at (3.55,.67) {$\ket{h_\lambda}$};
  \node at (3.68,-2.04) {$\displaystyle\sum_a|h_{\lambda,a}|^2
    =\sum_y|\tilde{h}_{\lambda,y}|^2$};

  \flowvertex{beta}{9.20,0}{1,1}{}
  \flowvertex{lambda}{12.36,1.17}{2,1}{\InvCell{inv marked}{1}{2}{}}
  \flowvertex{other}{12.36,-1.17}{1,1,1}{\InvCell{inv secondary}{3}{1}{}}
  \flowvertex{both}{15.52,0}{2,1,1}{\InvCell{inv marked}{1}{2}{}
    \InvCell{inv secondary}{3}{1}{}}
  \draw[flow pair] (beta) -- coordinate[midway] (start)
    node[midway,above=8pt,xshift=-4mm,inv label] {$p_{(1,1)\,(2,1)}$} (lambda);
  \draw[flow pair] (other) -- coordinate[midway] (end)
    node[midway,below=9pt,xshift=5mm,inv label] {$p_{(1,1,1)\,(2,1,1)}$} (both);
  \draw[inv secondary arrow] (beta) --
    node[midway,below=6pt,inv label] {$z=(3,1)$} (other);
  \draw[inv secondary arrow] (lambda) --
    node[midway,above=6pt,inv label] {$z=(3,1)$} (both);
  \fill[black] (start) circle (1.45pt);
  \fill[black] (end) circle (1.45pt);
  \draw[flow part,draw=invAccent,dashed,shorten >=1.7pt] (start) --
    node[midway,flow label] {$t_{(1,1)\to(2,1)}(z)$} (end);
  \node at (12.36,-2.04) {$p_{(1,1)\,(2,1)}=|h_{\lambda,(1,2)}|^2+t_{(1,1)\to(2,1)}(z)$};
\end{tikzpicture}%
\caption{Probability balance for $d=3$, with $h_{\lambda,a}\coloneqq \braket{a}{h_\lambda}$ and $\tilde{h}_{\lambda,y}\coloneqq \bra y\Racah_\lambda\ket{h_\lambda}$.
After interference, the scalar move carries the remaining probability from $(1,1)\to(2,1)$ to $(1,1,1)\to(2,1,1)$.}
\label{prob:fig:balance}
\end{figure}

\Needspace{14\baselineskip}
\begin{definition}[Probability flow]\label{flow:def}
Fix $d\geq2$, $n\geq0$ and $N=n+1$.
A \emph{scalar move} adds the same cell $z$ to both ends of an edge, keeping the pending cell $b$ fixed (\cref{prob:fig:balance}b),
\begin{equation}\label{prob:move}
 (\beta\to\lambda)\leadsto(\beta+z\to\lambda+z),
 \qquad \lambda=\beta+b,\quad 1\leq|\lambda|<N,\quad z\in\AC_d(\beta)\setminus\{b\}.
\end{equation}
A \emph{flow} $(p,h,t)$ assigns $p_{\beta\lambda}\geq0$ to each edge $\beta\to\lambda$ through level $N$, a ket $\ket{h_\lambda}\in\CC^{\RC(\lambda)}$ to each vertex with $1\leq|\lambda|<N$, and $t_{\beta\to\lambda}(z)\geq0$ to the move~\eqref{prob:move} from $\beta\to\lambda$ by $z$.
The initial probability is $p_{\varnothing\square}=1$.
For every $\lambda$ with $1\leq|\lambda|<N$ and all $a\in\RC(\lambda)$ and $y\in\AC_d(\lambda)$, we require
\begin{equation}\label{prob:interference}
\begin{aligned}
 p_{\lambda-a,\lambda}&=\bigl|\braket{a}{h_\lambda}\bigr|^2
  +\sum_{z\in\AC_d(\lambda-a)\setminus\{a\}}
    t_{\lambda-a\to\lambda}(z),\\
 p_{\lambda,\lambda+y}&=\bigl|\bra y\Racah_\lambda\ket{h_\lambda}\bigr|^2
  +\sum_{z\in\RC(\lambda+y)\setminus\{y\}}
    t_{\lambda-z\to\lambda+y-z}(z).
\end{aligned}
\end{equation}
\end{definition}

The block at $\lambda$ withdraws probability from the incoming edges and emits it on the outgoing edges (\cref{prob:fig:balance}a).
These totals agree because $\Racah_\lambda$ is an isometry.
Summing~\eqref{prob:interference} over a level also counts each scalar move once in each row.
Thus at each level $p_{\beta\lambda}$ is the joint probability of the parent $\beta$ and the child $\lambda$.
At any chosen level $i\geq2$, it is the probability of reading $(\lambda,\beta)$ on the two controls in \cref{circ:fig:gate} (\cref{circ:prop:readout}).

\begin{example}[Interference at $\lambda=(2,1)$]\label{flow:ex:interference}
No scalar move is possible from the initial edge, so the first query fixes the distribution.
The only column of $\Racah_\square$ puts probabilities $(d+1)/(2d)$ and $(d-1)/(2d)$ at the cells $(1,2)$ and $(2,1)$, respectively.

For $d=3$ and $N\geq4$, use scalar moves to carry both probabilities to $\lambda=(2,1)$.
The two incoming edges in \cref{prob:fig:balance}a then carry, from top to bottom,
\[
 p_{(1,1)\,(2,1)}=t_{\square\to(2)}\bigl((2,1)\bigr)=\frac23,
 \qquad
 p_{(2)\,(2,1)}=t_{\square\to(1,1)}\bigl((1,2)\bigr)=\frac13 .
\]
Suppose the block at $\lambda$ withdraws both amounts in full.
This leaves no probability for scalar moves from level three to level four, so all $t$-terms at this step vanish.

Conservation alone would allow any three nonnegative outgoing probabilities summing to one.
For example, $(0,1,0)$ would send all the probability to $(2,2)$.
By~\eqref{prob:interference}, however, the outgoing probabilities are the squared moduli of the entries of $\Racah_\lambda\ket{h_\lambda}$.
The two incoming probabilities fix the moduli in $\ket{h_\lambda}$, leaving only the relative phase $\theta$ free.
In top-to-bottom order we have
\begin{equation}\label{prob:qutrit}
 \ket{h_\lambda}=\sqrt{\tfrac23}\ket{(1,2)}+\mathrm e^{\mathrm i\theta}\sqrt{\tfrac13}\ket{(2,1)},
 \qquad \Racah_\lambda=\frac18\begin{pmatrix}
 3\sqrt5&\sqrt{10}\\-3\sqrt2&6\\-1&-3\sqrt2
 \end{pmatrix}.
\end{equation}
For the middle edge $(2,1)\to(2,2)$ the sum over scalar moves is always empty, since the only removable cell of $(2,2)$ is the newly added cell $y=(2,2)$.
The middle row of $\Racah_\lambda$ therefore gives
\[
 p_{(2,1)\,(2,2)}
 =\bigl|\bra{(2,2)}\Racah_\lambda\ket{h_\lambda}\bigr|^2
 =\left|\frac{\sqrt3}{4}\bigl(\mathrm e^{\mathrm i\theta}-1\bigr)\right|^2
 =\frac38(1-\cos\theta)\leq\frac34 .
\]
Even at $\theta=\pi$, when interference is maximally constructive, the other two edges share $1/4$.
\end{example}

At the final level $N=n+1$, only edges entering the same diagram can interfere.
In the orthonormal basis $\ket{\beta\to\lambda}$ of final edges, define the unit vector $\ket{\sqrt p}$ and the \emph{fidelity matrix} $K_{n,d}$ by
\[
 \ket{\sqrt p}\coloneqq
 \sum_{\lambda\vdash_d N}\sum_{\beta\in\lambda-\square}
 \sqrt{p_{\beta\lambda}}\,\ket{\beta\to\lambda},
 \quad
 K_{n,d}\coloneqq\sum_{\lambda\vdash_d N}\proj{w^-_\lambda},
 \quad
 \ket{w^-_\lambda}\coloneqq\sum_{\beta\in\lambda-\square}
 \sqrt{w^-_{\lambda\to\beta}}\,\ket{\beta\to\lambda}.
\]
The vectors $\ket{w^-_\lambda}$ have disjoint supports, so each final diagram contributes one rank-one block.

\begin{theorem}[Equivalent characterisation of optimal fidelity]\label{flow:thm:fidelity}
Let $\mathcal F_{n,d}$ be the set of flows in \cref{flow:def}.
For $d\geq2$ and $n\geq0$, the optimal fidelity is the maximum of the Rayleigh quotient of $K_{n,d}$ over the unit vectors reachable by a flow,
\begin{equation}\label{flow:fidelity}
 \boxed{\begin{aligned}
 \Fopt_{n,d}
 &=\max_{(p,h,t)\in\mathcal F_{n,d}}\bra{\sqrt p}K_{n,d}\ket{\sqrt p}\\
 &=\max_{(p,h,t)\in\mathcal F_{n,d}}\sum_{\lambda\vdash_d N}
 \left(\sum_{\beta\in\lambda-\square}\sqrt{w^-_{\lambda\to\beta}p_{\beta\lambda}}\right)^2 .
 \end{aligned}}
\end{equation}
Each flow gives a circuit attaining its score for every $U$.
The score is one exactly when every occupied final diagram $\lambda$ has $d$ rows and the conditional distribution of its parent satisfies
\begin{equation}\label{prob:perfect}
 \frac{p_{\beta\lambda}}{\sum_{\gamma\in\lambda-\square}p_{\gamma\lambda}}
 =w^-_{\lambda\to\beta}
 \qquad(\beta\in\lambda-\square).
\end{equation}
\end{theorem}

\begin{proof}
For each edge $\beta\to\lambda=\beta+b$ at level $i$, define its probability and the amounts carried by its scalar moves by
\[
 p_{\beta\lambda}\coloneqq w^+_{\beta\to\lambda}
 \sum_{\mu\in\beta+_d\square}G_i^{\lambda\mu}[\beta,\beta],
 \qquad t_{\beta\to\lambda}(z)\coloneqq w^+_{\beta\to\lambda}G_i^{\lambda,\beta+z}.
\]
Then $p_{\varnothing\square}=1$ and, for $i\geq2$, $p_{\beta\lambda}$ is $w^+_{\beta\to\lambda}$ times either side of the edge constraint in~\eqref{eq:edge}.
By~\eqref{pre:dimensions}, \eqref{red:swap} and~\eqref{flow:local-map},
\begin{equation}\label{prob:diamond}
 w^+_{\beta+z\to\lambda+z}\bigl(S^{\lambda,\,\beta+z}_{\lambda+z,\,\beta}\bigr)^2=w^+_{\beta\to\lambda},
 \qquad
 \sqrt{w^+_{\lambda\to\lambda+y}}\,S^{\lambda\lambda}_{\lambda+y,\,\lambda-a}
 =\Racah_\lambda[y,a]\sqrt{w^+_{\lambda-a\to\lambda}} .
\end{equation}
In the first identity only the Weyl dimension factor for the rows of $b$ and $z$ survives cancellation.
For $i<N$, \cref{flow:prop:block} lets us assume $\operatorname{rank}G_i^{\lambda\lambda}\leq2$ while preserving $p$ and the energy.
Thus for some complex $\ket{h_\lambda}$,
\begin{equation}\label{prob:normalized}
 B_\lambda[a,a']\coloneqq \sqrt{w^+_{\lambda-a\to\lambda}w^+_{\lambda-a'\to\lambda}}\,
 G_i^{\lambda\lambda}[\lambda-a,\lambda-a'],
 \qquad B_\lambda=\operatorname{Re}(\proj{h_\lambda}).
\end{equation}
Indeed, $\proj u+\proj v=\operatorname{Re}(\proj{u+\mathrm i v})$ for real $u,v$.
By~\eqref{prob:diamond},
\[
\begin{aligned}
 w^+_{\lambda-a\to\lambda}\,G_i^{\lambda\lambda}[\lambda-a,\lambda-a]
 &=\bra a B_\lambda\ket a
 =|\braket{a}{h_\lambda}|^2,\\
 w^+_{\lambda\to\lambda+y}\bigl(S^{\lambda\lambda}G_i^{\lambda\lambda}(S^{\lambda\lambda})^{\mathsf T}\bigr)[\lambda+y,\lambda+y]
 &=\bra y\Racah_\lambda B_\lambda\Racah_\lambda^{\mathsf T}\ket y
 =|\bra y\Racah_\lambda\ket{h_\lambda}|^2 .
\end{aligned}
\]
Thus multiplying~\eqref{eq:edge} by $w^+_{\beta\to\lambda}$ gives~\eqref{prob:interference}.
Conversely, undoing the positive rescalings of $B_\lambda$ and $t_{\beta\to\lambda}(z)$ recovers the Gram matrices through level $N-1$.

At level $N$, the Gram vectors $\ket{g_\beta}$ of each block $G_N^{\lambda\lambda}$ satisfy
\begin{align}
 G_N^{\lambda\lambda}[\beta,\beta]&\leq\frac{p_{\beta\lambda}}{w^+_{\beta\to\lambda}}
 =d^2w^-_{\lambda\to\beta}p_{\beta\lambda},\label{fid:cs}\\
 \Energy(G_N^{\lambda\lambda})&=\Bigl\|\sum_\beta\ket{g_\beta}\Bigr\|^2
 \leq\Bigl(\sum_\beta\sqrt{G_N^{\lambda\lambda}[\beta,\beta]}\Bigr)^2
 \leq d^2|\braket{w^-_\lambda}{\sqrt p}|^2 .\label{lb:weighted}
\end{align}
Equality holds throughout exactly when the final scalars vanish and
\[
 G_N^{\lambda\lambda}[\beta,\gamma]=d^2\sqrt{w^-_{\lambda\to\beta}p_{\beta\lambda}}\,
                       \sqrt{w^-_{\lambda\to\gamma}p_{\gamma\lambda}} .
\]
This rank-one completion gives~\eqref{flow:fidelity} by \cref{red:lem:program}.
Finally, Cauchy--Schwarz and~\eqref{lb:cs} give
\[
 |\braket{w^-_\lambda}{\sqrt p}|^2
 \leq\Bigl(\sum_\beta w^-_{\lambda\to\beta}\Bigr)\Bigl(\sum_\beta p_{\beta\lambda}\Bigr)
 \leq\sum_\beta p_{\beta\lambda},
\]
with equality for each occupied $\lambda$ exactly when $\lambda_d>0$ and~\eqref{prob:perfect} holds.
\end{proof}

\begin{remark}[Relation to the port-based teleportation matrix]\label{flow:rem:teleportation}
Ishizaka and Hiroshima introduced port-based teleportation~\cite{IH2008asymptotic,IH2009ports}.
Grinko, Burchardt and Ozols gave efficient circuits for both its deterministic and probabilistic variants~\cite{GBO2023circuits}.
More recently, Anshu and Nguyen constructed a circuit of polylogarithmic depth for deterministic port-based teleportation with maximally entangled pairs~\cite{AN2026parallelization}.

Suppose that each parent $\beta$ distributes its probability according to the forward weights.
For a nonnegative unit vector $\ket v$ on level $n$, this gives
\[
 p_{\beta\lambda}=|\braket{\beta}{v}|^2w^+_{\beta\to\lambda},
 \qquad \ket{\sqrt p}=J\ket v,\qquad
 J\ket\beta\coloneqq\sum_{\lambda\in\beta+_d\square}
 \sqrt{w^+_{\beta\to\lambda}}\,\ket{\beta\to\lambda}.
\]
By~\eqref{lb:cs}, $J$ is an isometry.
Let $A$ be the incidence matrix between the last two levels of the Bratteli diagram, with entries $A_{\lambda\beta}\coloneqq\one_{\beta\to\lambda}$ for $\beta\vdash_d n$ and $\lambda\vdash_d N$.
Since $w^+_{\beta\to\lambda}w^-_{\lambda\to\beta}=1/d^2$, each common child of $\beta$ and $\gamma$ contributes $1/d^2$ to $\bra\beta J^\dagger K_{n,d}J\ket\gamma$.
Thus
\[
 J^\dagger K_{n,d}J=\frac{A^{\mathsf T}A}{d^2},
 \qquad
 \max_{\ket v\geq0,\,\|v\|=1}\bra v J^\dagger K_{n,d}J\ket v
 =\frac{\lambda_{\max}(AA^{\mathsf T})}{d^2}.
\]
Here $A^{\mathsf T}A$ has a nonnegative top eigenvector and the same nonzero spectrum as the $N$-port teleportation matrix $AA^{\mathsf T}$~\cite{MSSH2018optimal}.
This maximum is also the optimal fidelity of $n$-query parallel inversion~\cite{YKSQM2026correspondence}.

For $n=d=2$, we have $A=\bigl(\begin{smallmatrix}1&0\\1&1\end{smallmatrix}\bigr)$ and the $(2,1)$-block of $K_{2,2}$ has eigenvalue one by~\eqref{lb:cs}.
Including the optimum over general processes (\cref{models:example}) gives
\[
 \underbrace{\frac{\lambda_{\max}(AA^{\mathsf T})}{4}}_{\text{parallel}}
 =\frac{3+\sqrt5}{8}
 <\underbrace{\Fopt_{2,2}}_{\text{sequential}}=\frac34
 <\underbrace{\frac{(1+\sqrt{2/3})^2}{4}}_{\text{general}}
 <\underbrace{\lambda_{\max}(K_{2,2})}_{\text{unconstrained}}=1 .
\]
\end{remark}

To see how soon the flow can reach the distribution~\eqref{prob:perfect}, we track the content of the pending cell.
Its mean can increase from one level to the next even though the total probability stays one.

\Needspace{12\baselineskip}
\begin{lemma}[Change of mean content]\label{prob:drift}
For a flow as in \cref{flow:def}, let $\mu_i$ and $\nu_i$ be the first two moments of the content at level $i$ under the edge probabilities $p_{\beta\lambda}$,
\[
 \mu_i\coloneqq \sum_{\lambda\vdash_d i}\sum_{a\in\RC(\lambda)} c_a\,p_{\lambda-a,\lambda},
 \qquad
 \nu_i\coloneqq \sum_{\lambda\vdash_d i}\sum_{a\in\RC(\lambda)} c_a^2\,p_{\lambda-a,\lambda}.
\]
Recall the amplitudes $\ket{h_\lambda}$ in~\eqref{prob:interference} and the reverse weights $w^-_{\lambda\to\lambda-a}$ in~\eqref{prob:weights}.
For $1\leq i<N$, the mean and the level energy $\Energy_i=\sum_{\lambda\vdash_d i}\Energy(G_i^{\lambda\lambda})$ satisfy
\begin{equation}\label{prob:drift-eq}
 \mu_{i+1}-\mu_i
 =d\sum_{\lambda\vdash_d i}
 \left|\sum_{a\in\RC(\lambda)}\sqrt{w^-_{\lambda\to\lambda-a}}\,\braket{a}{h_\lambda}\right|^2
 =\frac{\Energy_i}{d}.
\end{equation}
If the mean stays fixed, then $\nu_{i+1}=\nu_i$ as well.
\end{lemma}

\begin{proof}
Scalar moves preserve the cell.
At a diagram $\lambda$, let $C_-$ and $C_+$ be the diagonal matrices of removable and physical addable contents.
In the cell bases of~\eqref{flow:local-map}, the incoming and outgoing weight vectors at any level have entries $\braket{a}{w^-_\lambda}=\sqrt{w^-_{\lambda\to\lambda-a}}$ and $\braket{y}{w^+_\lambda}\coloneqq\sqrt{w^+_{\lambda\to\lambda+y}}$.
Cancelling $c_y-c_a$ in~\eqref{flow:local-map} and using \cref{gauge:lem:racah} gives
\[
 C_+\Racah_\lambda-\Racah_\lambda C_-=d\ket{w^+_\lambda}\bra{w^-_\lambda},
 \qquad \Racah_\lambda^{\mathsf T}\ket{w^+_\lambda}=\ket{w^-_\lambda}.
\]
Multiplying the first identity on the left by $\Racah_\lambda^{\mathsf T}$ yields
\[
 \Racah_\lambda^{\mathsf T}C_+\Racah_\lambda-C_-=d\proj{w^-_\lambda}.
\]
Taking the expectation in $\ket{h_\lambda}$ gives the contribution of $\lambda$ to $\mu_{i+1}-\mu_i$, namely $d|\braket{w^-_\lambda}{h_\lambda}|^2=\Energy(G_i^{\lambda\lambda})/d$ by~\eqref{prob:normalized}.
If the mean stays fixed, then $\braket{w^-_\lambda}{h_\lambda}=0$ for every $\lambda$, so $C_+\Racah_\lambda\ket{h_\lambda}=\Racah_\lambda C_-\ket{h_\lambda}$.
Taking squared norms proves the second assertion.
\end{proof}

We can now rule out perfect inversion with fewer than $d^2$ queries.
With no queries the score is $1/d^2$, and for $n\geq1$ the first query forces $\mu_2=1/d$ and $\nu_2=1$.
To attain fidelity one, every occupied final diagram must have the parent law~\eqref{prob:perfect}, whose mean content is $(N-d^2)/d$ by \cref{lb:lem:moments}.
Telescoping~\eqref{prob:drift-eq} from the second level gives the \emph{energy budget} for the inner blocks of a perfect flow,
\begin{equation}\label{lb:budget}
 \boxed{\displaystyle\sum_{i=2}^{n}\Energy_i=d(\mu_N-\mu_2)=n-d^2.}
\end{equation}
The sum excludes the fixed first block of energy $1$ and the final level of energy $d^2$.
For $n<d^2$ the required mean is already too low after the first query.
For $n=d^2$ it is exactly right, so every later step must preserve both moments.
These moments cannot distinguish two cells of the same content.

\subsection{Cell balance and block polynomials}\label{flow:sec}

To construct a flow, it helps to track the pending cell $b$ across all backgrounds.
We rescale the probability on each edge $\beta\to\lambda$ with $\lambda=\beta+b$ by a factor that depends only on the content of $b$.
We call the rescaled probability the \emph{mass} of the edge and the rescaled forward weight its \emph{Plancherel weight},
\begin{equation}\label{flow:probability}
 \pend_{\lambda\beta}\coloneqq \frac{d}{d+c_b}\,p_{\beta\lambda},
 \qquad
 \pi_\beta(b)\coloneqq \frac{d}{d+c_b}\,w^+_{\beta\to\lambda}
 =\frac{d_{\beta+b}}{(|\beta|+1)d_\beta}.
\end{equation}
The hook formulas give the last expression~\cite{Kerov1993transition}.
Thus $\pi_\beta(b)$ is independent of $d$, whereas $\pend_{\lambda\beta}$ depends on the flow.
For example, the first query assigns probabilities $(d+1)/(2d)$ and $(d-1)/(2d)$ to $(1,2)$ and $(2,1)$, respectively, but both cells have mass $1/2$.

The same rescaling applies to each part of the flow.
The move from $\beta\to\lambda$ to $\beta+z\to\lambda+z$ carries mass $d\,t_{\beta\to\lambda}(z)/(d+c_b)=\pi_\beta(b)G_i^{\lambda,\beta+z}$ at $b$.
By~\eqref{prob:interference}, the block at $\lambda$ withdraws mass $\frac{d}{d+c_a}\bigl|\braket{a}{h_\lambda}\bigr|^2$ at each removable cell $a$ and emits mass $\frac{d}{d+c_y}\bigl|\bra y\Racah_\lambda\ket{h_\lambda}\bigr|^2$ at each physical addable cell $y$.
Only a block can redistribute mass among different cells.

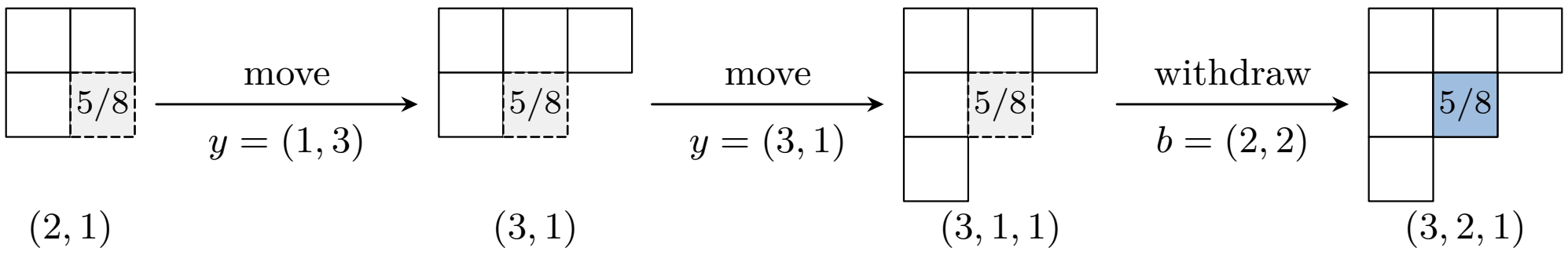
\begin{figure}[htbp]
\centering
\begin{tikzpicture}[inv figure,scale=.86]
  \foreach \x/\shape/\lengths/\width in {
    0/{(2,1)}/{2,1}/2,
    4.55/{(3,1)}/{3,1}/3,
    9.10/{(3,1,1)}/{3,1,1}/3,
    13.65/{(3,2,1)}/{3,2,1}/3}{
    \begin{scope}[shift={(\x,0)}]
      \begin{scope}[shift={(-.315*\width,0)},x=.63cm,y=.63cm]
        \expandafter\InvDiagram\expandafter{\lengths}
        \ifdim\x pt<13pt
          \InvCell{inv open}{2}{2}{\scriptsize$5/8$}
        \else
          \InvCell{inv marked}{2}{2}{\scriptsize$5/8$}
        \fi
      \end{scope}
      \node[inv label] at (0,-2.16) {$\shape$};
    \end{scope}
  }
  \foreach \left/\right/\cell in {.84/3.40/{(1,3)},5.69/7.96/{(3,1)}}{
    \draw[inv arrow] (\left,-.94) -- (\right,-.94)
      node[midway,above=3pt,inv label] {move}
      node[midway,below=3pt,inv label] {$y=\cell$};
  }
  \draw[inv arrow] (10.24,-.94) -- (12.51,-.94)
    node[midway,above=3pt,inv label] {withdraw}
    node[midway,below=3pt,inv label] {$b=(2,2)$};
  \path ([yshift=4pt]current bounding box.north) ([yshift=-4pt]current bounding box.south);
\end{tikzpicture}%
\caption{The block on $(2,1)$ emits mass $5/8$ at $b=(2,2)$ in the exact qutrit construction.
Two scalar moves change the background while keeping $b$ (dashed) and its mass fixed.
The block on $(3,2,1)$ then withdraws this mass at $b$ (shaded).}
\label{flow:fig:node}
\end{figure}

We can read off all the masses that a block withdraws and emits from a single polynomial.
Let $\beta\vdash_d i$ be a nonempty diagram with $r_\beta\coloneqq |\RC(\beta)|$ removable cells.
Its \emph{corner polynomials} are
\begin{equation}\label{flow:corner-polys}
P_\beta(z)\coloneqq \prod_{a\in\RC(\beta)}(z-c_a),\qquad
A_\beta(z)\coloneqq \prod_{b\in\AC(\beta)}(z-c_b),\qquad
Q_\beta(z)\coloneqq P_\beta(z)\,A_\beta(z) .
\end{equation}
The $r_\beta+1$ addable contents interlace the $r_\beta$ removable ones~\cite{Kerov1993transition,Kerov2003asymptotic}.
Thus $Q_\beta'$ is positive at the former and negative at the latter.
For $d$ rows, $A_\beta$ includes the factor $z+d$ of the formal cell.

Write $\bra{u_\beta(c_b)}$ for the $(\beta+b)$-row of $S^{\beta\beta}$ in~\eqref{red:swap}.
Replacing $c_b$ by a real variable $z$ and clearing denominators gives the \emph{block polynomial} of $G_i^{\beta\beta}$,
\begin{equation}\label{flow:block-poly}
 \ket{u_\beta(z)}\coloneqq\sum_{a\in\RC(\beta)}\frac{\ket{\beta-a}}{z-c_a},
 \qquad \ket{L_\beta(z)}\coloneqq P_\beta(z)\ket{u_\beta(z)},
 \qquad q_\beta(z)\coloneqq \bra{L_\beta(z)}G_i^{\beta\beta}\ket{L_\beta(z)} .
\end{equation}
At $z=c_a$ we cancel the common factor, giving $\ket{L_\beta(c_a)}=P_\beta'(c_a)\ket{\beta-a}$.
We use $\deg 0\coloneqq -\infty$.

\begin{proposition}[Mass and energy of a block]\label{flow:prop:block}
Let $\beta\vdash_d i$ have $r_\beta$ removable cells and let $q_\beta$ be the block polynomial of $G_i^{\beta\beta}\succeq0$ from~\eqref{flow:block-poly}.
\begin{enumerate}[label=(\alph*),leftmargin=*,itemsep=1pt,topsep=2pt]
\item The polynomial $q_\beta$ is nonnegative on $\RR$, and $\deg q_\beta\leq2r_\beta-2$.
The block energy is $\Energy(G_i^{\beta\beta})=[z^{2r_\beta-2}]q_\beta$.
It vanishes if and only if $\deg q_\beta\leq2r_\beta-4$.
Also, $G_i^{\beta\beta}=0$ if and only if $q_\beta=0$.
\item The residues of $q_\beta/Q_\beta$ give the mass withdrawn at removable cells and, for $i<N$, the mass emitted at addable cells,
\begin{equation}\label{flow:block-masses}
\begin{aligned}
\pi_{\beta-b}(b)\,G_i^{\beta\beta}[\beta-b,\beta-b]&=-\frac{q_\beta(c_b)}{Q_\beta'(c_b)}&&(b\in\RC(\beta)),\\
\pi_\beta(b)\,\bra{u_\beta(c_b)}G_i^{\beta\beta}\ket{u_\beta(c_b)}&=\frac{q_\beta(c_b)}{Q_\beta'(c_b)}&&(b\in\AC_d(\beta)).
\end{aligned}
\end{equation}
If $\beta$ has $d$ rows and $i<N$, we define the \emph{formal mass} emitted at $(d+1,1)$ to be the remaining residue $q_\beta(-d)/Q_\beta'(-d)$.
\item Conversely, let $p_1,\ldots,p_k$ be real polynomials of degree at most $r_\beta-1$.
Then the matrix
\begin{equation}\label{flow:block-entry}
G_i^{\beta\beta}[\beta-a,\beta-b]\coloneqq \frac{\sum_\ell p_\ell(c_a)\,p_\ell(c_b)}{P_\beta'(c_a)\,P_\beta'(c_b)}\qquad(a,b\in\RC(\beta))
\end{equation}
is positive semidefinite, and its block polynomial is $\sum_\ell p_\ell^2$.
Each real polynomial of degree at most $2r_\beta-2$ that is nonnegative on $\RR$ is the block polynomial of a block of rank at most two.
\end{enumerate}
\end{proposition}

\Cref{app:flow-dim} proves the proposition by interpolation and writes $q_\beta$ as a sum of two squares by pairing conjugate roots.
Preserving $q_\beta$ preserves the energy and all withdrawals and emissions, hence also the probabilities in \cref{flow:thm:fidelity}.
We call a rank-one block with constant polynomial $q_\beta=h>0$ a \emph{ray} of weight $h$.

Let $\pend_i(b)$ be the sum of the masses of all edges at level $i$ with pending cell $b$.
At the formal cell $(d+1,1)$ there is no edge, so we take $\pend_i((d+1,1))$ to be the total formal mass emitted before level $i$.
It stays there and carries zero probability because $d+c_b=0$.

Scalar moves leave the cell masses unchanged.
For a block, the signed change at each corner is the corresponding residue of $q_\beta/Q_\beta$.
The coefficients of $z^{-1},z^{-2},z^{-3}$ at infinity are the changes in total mass and in its first two content moments.
Since $Q_\beta$ is monic of degree $2r_\beta+1$, \cref{flow:prop:block} gives these coefficients as $0,0,\Energy(G_i^{\beta\beta})$.
Starting with unit mass at $(1,1)$ and using $p_{\beta\lambda}=(1+c_b/d)\pend_{\lambda\beta}$, we obtain
\begin{equation}\label{flow:conversion}
 \sum_b\pend_i(b)=1,\qquad \sum_b c_b\,\pend_i(b)=0,\qquad
 M_2(i)\coloneqq \sum_b c_b^2\,\pend_i(b)=d\mu_i .
\end{equation}
Thus the energy $\Energy_i=M_2(i+1)-M_2(i)$ for $i<N$ measures how much the second moment increases as mass moves between cells (\cref{app:flow-balance}).

\begin{example}[The first choice of a Gram matrix]\label{flow:ex:first}
Take $d\geq3$ and $N>3$.
Let the block on $\beta=(2,1)$ withdraw mass $1/2$ at each of its two removable cells.
As $\pi_{\beta-a}(a)=2/3$ for each removable cell, both diagonal entries are $3/4$.
In row order, with $|x|\leq3/4$ for positivity,
\[
 G_3^{\beta\beta}=\begin{pmatrix}3/4&x\\x&3/4\end{pmatrix},\qquad
 \ket{L_\beta(z)}=(z+1)\ket{(1,1)}+(z-1)\ket{(2)},\qquad
 q_\beta(z)=\bigl(\tfrac32+2x\bigr)z^2+\tfrac32-2x .
\]
Here $Q_\beta(z)=z(z^2-1)(z^2-4)$.
At $x=-3/4$ the block is a ray of weight $3$ and energy zero.
Its residues give masses $1/8,3/4,1/8$ at contents $2,0,-2$, respectively.
All the mass changes cells, yet its second moment stays at $1$.

For qutrits, $x=-1/2$ corresponds to $\cos\theta=-2/3$ in~\eqref{prob:qutrit}.
Now $q_\beta(z)=(z^2+5)/2$ gives masses $3/16,5/8,3/16$ at the same three contents and hence probabilities $5/16,5/8,1/16$.
The second moment of the mass increases from $1$ to $3/2$, in agreement with $\Energy(G_3^{\beta\beta})=1/2$.
\end{example}

For $d\geq3$ and $n=d^2+1$, the energy budget~\eqref{lb:budget} leaves one unit of energy for the inner levels of a perfect flow.
The two constructions in \cref{intro:tab:constructions} choose different values of $x$ in \cref{flow:ex:first} and hence different energies $t\coloneqq\Energy_3=\tfrac32+2x$.
Both end with a $d\times d$ square and two extra cells in one column ($\Lambda_-$) or one row ($\Lambda_+$).
If the widest final diagram has $w$ columns, resetting the memory takes $dw-N$ additional queries (\cref{circ:prop:reset}).

\begin{table}[!ht]
\centering
\small
\renewcommand{\arraystretch}{1.2}
\begin{tabular}{@{}l>{\raggedright\arraybackslash}p{.303\linewidth}>{\raggedright\arraybackslash}p{.32\linewidth}@{}}
\toprule
 & \Cref{con:sec} & \Cref{app:perfect-flow}\\
\midrule
Formulation & Gram matrices & Direct probability flow\\
Energy $t$ at level three & $(d-1)/(d+1)$ & $1$\\
Final diagrams & $\Lambda_-$ only & Equal split between $\Lambda_-$ and $\Lambda_+$\\
Extra queries to reset memory & $d-2$ & $2d-2$\\
Optimal clean inversion & Yes & No\\
\midrule
\textbf{Advantage} & The same circuit also achieves optimal clean inversion. & The direct flow makes exact inversion easier to understand.\\
\bottomrule
\end{tabular}
\caption{Two optimal constructions for exact inversion in dimension $d\geq3$.}
\label{intro:tab:constructions}
\end{table}

\begin{lemma}[At least three outputs]\label{flow:three}
A nonzero block of zero energy below the final level emits positive mass at three or more distinct cells, counting the formal cell.
Consequently, if $2\leq j\leq N$, $\Energy_i=0$ for $2\leq i<j$ and $\pend_j$ is supported on at most two cells, then $\pend_j=\pend_2$.
\end{lemma}

\begin{proof}
With $r$ removable cells there are $r+1$ addable cells.
By \cref{flow:prop:block} the block polynomial is nonzero, nonnegative and of degree at most $2r-4$.
Each missing output requires a distinct root of multiplicity at least two, so at most $r-2$ outputs can be missing.
If a nonzero block occurred between levels $2$ and $j-1$, take one at the last such level.
All its outputs would survive to level $j$, since subsequent scalar moves preserve the cell.
\end{proof}

\section{Optimal solution for exact unitary inversion}\label{con:sec}

For a perfect flow with $n=d^2$ queries, the budget~\eqref{lb:budget} forces $\Energy_i=0$ at every inner level $2\leq i\leq n$.
The mass can still move between cells, but its second moment stays at $1$.
With two queries left, a perfect flow would need mass $1/2$ at each of $(d-1,d)$ and $(d,d-1)$, as we prove in \cref{lb:sec}.
By \cref{flow:three} the only possible two-cell distribution is the initial split between $(1,2)$ and $(2,1)$.
The pairs coincide only for qubits, where \cref{lb:prop:qubit} gives a four-query circuit.
We now show that one extra query suffices for every $d\geq3$.

\subsection{Construction of optimal Gram matrices}\label{con:subsec:chain}

For $n=d^2+1$ the inner level energies must sum to one.
We choose $\Energy_3=t$ and $\Energy_{d^2}=1-t$, with zero energy at all other inner levels.
The block at level $3$ puts mass on the outer corners of a square and raises the second moment from $1$ to $1+t$.
We redistribute the mass as the square grows, keeping this moment fixed until level $d^2$.
The last step will determine $t$.

\begin{theorem}[Exact Gram family]\label{con:thm}
Let $d\geq3$ and $N=d^2+2$.
There is a feasible family for~\eqref{eq:edge} with $\Energy_N=d^2$ whose $\binom d2$ nonzero inner blocks form a single chain.
Each nonzero block has order at most four and rank at most two.
The family has $O(d^2)$ nonzero entries, all rational, and gives exact inversion in $d^2+1$ queries.
\end{theorem}

\begin{proof}
For $2\leq k\leq d$, write $\Sq_k\coloneqq (k^k)$ for the $k\times k$ square and $\kappa_k\coloneqq \Sq_k-(k,k)$ for the diagram obtained by removing its bottom right cell.
Its removable cells have contents $\pm1$ and its addable cells have contents $0,\pm k$.
We seek a distribution $\sigma_k$ on these corners that is symmetric under transposition and assigns no mass to the cell of content $0$.
Its total mass is one and its second moment must be $1+t$ by~\eqref{flow:moments}.
These two conditions determine the mass at each cell and hence the Cauchy transform, with $x\coloneqq z^2$,
\begin{equation}\label{con:four}
\begin{array}{c|cc}
 b &(k-1,k),\ (k,k-1)&(1,k+1),\ (k+1,1)\\ \hline
 c_b & 1,\ -1 & k,\ -k\\[2pt]
 \sigma_k(b) & \dfrac{k^2-1-t}{2(k^2-1)}& \dfrac{t}{2(k^2-1)}
\end{array}
\qquad
 \widehat\sigma_k(z)\coloneqq \frac{z}{x-1}\left(1+\frac{t}{x-k^2}\right).
\end{equation}
Write $S_i(z)\coloneqq \sum_b\pend_i(b)/(z-c_b)$ for the Cauchy transform of the mass at level $i$.
By~\eqref{flow:stieltjes}, a block on $\beta$ adds $q_\beta(z)/Q_\beta(z)$ to this transform.
The first block $[1]$ leaves $S_2(z)=z/(x-1)$.
Adding $tz^2/Q_{\kappa_2}(z)$ gives $\widehat\sigma_2(z)$.
We include the term $tz^2$ in the block on $\kappa_2$ below.

Fix $2\leq k<d$ and put $K\coloneqq k+1$.
To enlarge the square, we add cells in column $K$ together with their transposes in row $K$.
For $1\leq j<k$ define
\begin{equation}\label{con:diagrams}
 \Gamma_j^\circ\coloneqq \kappa_k\cup\{(i,K),(K,i):1\leq i\leq k-j\},\qquad
 \Gamma_j\coloneqq \Gamma_j^\circ+(k,k).
\end{equation}
We use the chain $\kappa_k,\Gamma_{k-1}^\circ,\ldots,\Gamma_2^\circ,\Gamma_1$, called \emph{shell $K$}.
For $k=2$ it consists of just $(2,1)$ and $(3,2,1)$.

\begin{figure}[htbp]
\centering
\begin{tikzpicture}[inv figure,x=.273cm,y=.273cm]
  \foreach \x/\rows/\prev/\lv in {
    0/{1}/{0}/1,7/{2,1}/{1}/3,14/{3,2,1}/{2,1}/6,21/{3,3,2}/{3,2,1}/8,
    28/{4,3,2,1}/{3,3,2}/10,35/{4,4,3,2}/{4,3,2,1}/13,42/{5,4,4,3}/{4,4,3,2}/16,49/{5,5,4,4}/{5,4,4,3}/18}{
    \pgfmathtruncatemacro{\cols}{{\rows}[0]}
    \pgfmathtruncatemacro{\nrows}{dim({\rows})}
    \begin{scope}[shift={(\x-.5*\cols,.5*\nrows)}]
      \foreach \w [count=\r] in \rows {
        \foreach \c in {1,...,\w} \draw[inv marked] (\c-1,1-\r) rectangle ++(1,-1);}
      \foreach \w [count=\r] in \prev {
        \ifnum\w>0
          \foreach \c in {1,...,\w} \draw[inv cell] (\c-1,1-\r) rectangle ++(1,-1);
        \fi}
    \end{scope}
    \node[inv label] at (\x,-3.25) {$\lv$};
  }
  \foreach \start/\stop in {.95/5.55,8.45/12.05,15.95/19.05,22.95/25.55,30.45/32.55,37.45/39.05,44.95/46.05}
    \draw[inv arrow] (\start,0) -- (\stop,0);
  \node[inv label] at (-3.15,-3.25) {$i$};
\end{tikzpicture}%
\caption{The chain of nonzero blocks for $d=4$.
Shading marks the cells added since the preceding block.
The level $i$ is the number of cells.
Shells $3$ and $4$ occupy levels $3,6$ and $8,10,13$, respectively.
The last two diagrams are $E=(5,4,4,3)$ and $\Lambda_-=(5,5,4,4)$.}
\label{con:fig:chain}
\end{figure}
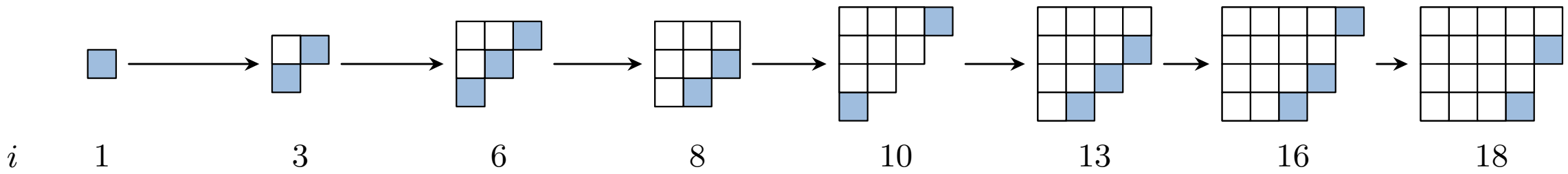

For $\Gamma_j^\circ$ with $j\geq2$, the removable contents are $\pm1,\pm(j+1)$ and the addable contents are $0,\pm j,\pm K$.
For $\Gamma_1$ the removable contents are $0,\pm2$ and the addable contents are $\pm1,\pm K$.

With $D\coloneqq z(x-1)(x-K^2)$, the corner polynomials are
\begin{equation}\label{con:corners}
 Q_{\kappa_k}=z(x-1)(x-k^2),\quad
 Q_{\Gamma_j^\circ}=D(x-j^2)(x-(j+1)^2)\quad(j\geq2),\quad
 Q_{\Gamma_1}=D(x-4).
\end{equation}
The two consecutive squares in $Q_{\Gamma_j^\circ}$ suggest using their difference $2j+1$ as a coefficient.
For any even polynomial $V_k$ of degree at most two, the sum after $\kappa_k$ is
\begin{equation}\label{con:telescope}
\begin{aligned}
 \frac{V_k}{Q_{\Gamma_1}}+\sum_{j=2}^{k-1}\frac{(2j+1)V_k}{Q_{\Gamma_j^\circ}}
 &\overset{\mathrm{(i)}}{=}
 \frac{V_k}{D}\left[\frac1{x-4}+
 \sum_{j=2}^{k-1}\left(\frac1{x-(j+1)^2}-\frac1{x-j^2}\right)\right]\\
 &\overset{\mathrm{(ii)}}{=}\frac{V_k}{D(x-k^2)} .
\end{aligned}
\end{equation}
In (i) we use partial fractions in $x$ and $(j+1)^2-j^2=2j+1$.
In (ii) the negative terms cancel all positive terms except the one at $k^2$.
For $k=2$ the sum is empty and $k^2=4$.

We now choose $V_k$ and a constant contribution $a_k$ on $\kappa_k$ so that the enlargement takes $\sigma_k$ to $\sigma_K$.
By~\eqref{con:four} and~\eqref{con:telescope} we need
\[
 \frac{a_k}{Q_{\kappa_k}}+\frac{V_k}{D(x-k^2)}
 =\frac{a_k(x-K^2)+V_k}{D(x-k^2)}
 =\widehat\sigma_K-\widehat\sigma_k
 =\frac{(2k+1)tx}{D(x-k^2)} .
\]
This fixes $V_k$ up to $a_k$.
To fix $a_k$ we must distinguish the two cells of content $1$, the old cell $(k-1,k)$ and the new cell $(k,K)$.
Only $\Gamma_1$ emits at the new cell, so its residue must be
\begin{equation}\label{con:one}
 \frac{V_k(1)}{Q'_{\Gamma_1}(1)}
 =\frac{V_k(1)}{6(K^2-1)}
 =\sigma_K((k,K))=\frac{K^2-1-t}{2(K^2-1)} .
\end{equation}
Solving the two equations gives
\begin{equation}\label{con:V}
 a_k=3-\frac{2t}{k},\qquad b_k\coloneqq (2k+1)t-a_k,\qquad V_k(z)=a_k K^2+b_k z^2 .
\end{equation}
The entire mass at content $1$ is now at the new cell.
Transposition gives the same conclusion at $-1$.
All other contents in this enlargement occur at a single cell each, so the residues determine every mass (\cref{ex:fig:four}).

Including the initial term $tz^2$, the block polynomials and their Gram matrices are
\begin{align}
 q_{\kappa_k}&\coloneqq a_k+\delta_{k,2}\,t z^2,\qquad
 q_{\Gamma_j^\circ}\coloneqq (2j+1)V_k\quad(2\leq j<k),\qquad q_{\Gamma_1}\coloneqq V_k,\label{con:shell}\\
 G_{|\eta|}^{\eta\eta}[\eta-a,\eta-b]&\coloneqq \frac{A+B c_a c_b}{P_\eta'(c_a)P_\eta'(c_b)}
 \qquad\text{for }q_\eta(z)=A+Bz^2,\quad a,b\in\RC(\eta).\label{con:matrix}
\end{align}
For $1/2\leq t<1$, $a_k>0$ and $b_k\geq(k-2)(2k-1)/(2k)\geq0$.
Thus~\eqref{con:matrix} is a sum of two positive semidefinite matrices of rank at most one by~\eqref{flow:block-entry}.
The diagrams $\kappa_k,\Gamma_j^\circ$ for $j\geq2$ and $\Gamma_1$ have $2,4,3$ removable cells, respectively.
Among the blocks in~\eqref{con:shell}, only the block on $\kappa_2$ has positive energy, equal to $t$.

After the last enlargement the mass is distributed according to $\sigma_d$.
To finish the construction we choose a final diagram with two extra cells in distinct rows, so the memory reset will use the antisymmetric square of $U$.
Add $e\coloneqq (1,d+1)$ to $\kappa_d$ to obtain $E\coloneqq \kappa_d+e$.
We then fill the missing corner $f\coloneqq (d,d)$ and add $g\coloneqq (2,d+1)$ below $e$, giving
\begin{equation}\label{con:final}
 \Lambda_-\coloneqq E+f+g=(d+1,d+1,d^{d-2}),\qquad
 G_N^{\Lambda_-\Lambda_-}\coloneqq \proj v,\quad
 \ket v\coloneqq \frac{2\ket{E+f}+(d+1)(d-2)\ket{E+g}}{d-1}.
\end{equation}
Indeed, $s(\Lambda_-)=d(d-1)/2$, $s(E+f)=d$ and the two parent dimensions sum to $d\,s(\Lambda_-)$ by~\eqref{pre:dimensions} and~\eqref{lb:cs}.
Thus $\braket{\beta}{v}=s(\beta)/s(\Lambda_-)$, so the entries of $\ket v$ sum to $d$ and the block has energy $d^2$.
By~\eqref{lb:final-measure} this block withdraws $\braket{\Lambda_--b}{v}/(d+c_b)$ at $b=f,g$.
The transform of these withdrawals, with the remaining mass at the formal cell, is
\[
 T(z)\coloneqq \frac1z+\frac{2}{z(z+d)(z-d+1)} .
\]
The only block still to choose is on $E$.
Its corners include all four cells of $\sigma_d$ and both $f,g$, with distinct contents.
Since $Q_E=z(x-1)(x-d^2)((z-d)^2-1)$, cell balance requires
\begin{equation}\label{con:factor}
 q_E=Q_E(T-\widehat\sigma_d)
 =(z-d-1)\bigl[(d^2-(1+t)x)(z-d+1)+2(x-1)(z-d)\bigr].
\end{equation}
The unused cell $(1,d+2)$ forces the root $d+1$.
Nonnegativity forces a second copy of this root, so the bracket must vanish there.
Its value is $2(d^2-1-t(d+1)^2)$, which fixes $t$.
Factoring gives
\begin{equation}\label{con:end}
 \boxed{t=\frac{d-1}{d+1},\qquad
 q_E(z)=(z-d-1)^2\bigl[\alpha+(1-t)(z-u)^2\bigr],}
 \quad u\coloneqq \frac{d-1}{2},\quad\alpha\coloneqq d(d-2)-(1-t)u^2 .
\end{equation}
Here $1/2\leq t<1$ and $\alpha>0$.
Use~\eqref{flow:block-entry} with $\sqrt\alpha\,(z-d-1)$ and $\sqrt{1-t}\,(z-d-1)(z-u)$.
This gives a block of order three and energy $1-t$.

To obtain the scalars, fill each gap in the chain from the top row down, from left to right within a row.
Every physical cell balances, so the path rule~\eqref{flow:path-rule} gives all scalars.
Set all unspecified entries to zero.
The sole final block gives $\Energy_N=d^2$.
The shells and $E$ give $1+\sum_{k=2}^{d-1}k=\binom d2$ nonzero inner blocks.
Consecutive blocks are at most three steps apart and each step adds at most one removable corner.
Thus every diagram along the path has at most six removable cells.
Only corners carry mass, so each step uses $O(1)$ scalars.
All entries are rational because the square roots occur in pairs.
\end{proof}

Together with \cref{lb:prop:impossible,lb:prop:qubit}, this proves the unrestricted case of \cref{intro:thm:main}.
\Cref{circ:sec} turns these matrices into gates, and \cref{app:examples} lists the matrices for $d=3,4$.
For exact inversion alone, \cref{app:perfect-flow} gives a simpler flow that splits the final probability equally between two diagrams.
The advantage of concentrating it on $\Lambda_-$ is that we can also reset the memory at the optimal query count.

\subsection{Clean version of the protocol}\label{end:subsec:clean}

Recall that a clean circuit returns its entire memory to its initial pure state.

\begin{proposition}[Clean inversion]\label{con:prop:clean}
Let $d\geq2$.
The minimum number of forward queries for clean inversion is $\nclean(d)=d^2+d-1$.
The optimal inverters of \cref{lb:prop:qubit,con:thm} attain this minimum by continuing with $\nclean(d)-\nmin(d)$ queries on the memory alone.
Every clean $n$-query circuit satisfies $d\mid n+1$ and acts as
\begin{equation}\label{end:clean}
 W(U)\ket\psi=p(U)\,U^\dagger\ket\psi\otimes\ket0,\qquad
 p(U)=p(I)\det(U)^{(n+1)/d},
\end{equation}
where $\ket0$ includes every auxiliary register.
\end{proposition}

\begin{proof}
We give a polynomial proof of the divisibility condition~\cite[Lemma~1]{GST2024topological}.
Linearity makes the phase $p(U)$ independent of $\ket\psi$.
Since $W(U)U\ket\psi=p(U)\ket\psi\otimes\ket0$, equation~\eqref{sdp:circuit} makes $p$ a homogeneous polynomial of degree $n+1$.

Fix $B\in\U(d)$ and write $p(B\diag(z_1,\ldots,z_d)B^\dagger)=\sum_\gamma a_\gamma z^\gamma$ for $|z_i|=1$.
Let $\alpha$ and $\beta$ be the lexicographically largest and smallest exponents with nonzero coefficients.
Addition preserves lexicographic order, so only this pair has difference $\alpha-\beta$.
The Fourier coefficient of $|p|^2$ there is $a_\alpha\overline{a_\beta}\ne0$.
Since $|p|^2=1$, we have $\alpha=\beta$ and just one monomial remains.

The coefficients vary continuously with $B$, and the nonzero coefficient always equals $p(I)$.
Since $\U(d)$ is connected, the exponent vector is independent of $B$.
Permutation matrices then force all exponents to coincide.
Thus $p(U)=p(I)\det(U)^w$ and $n+1=dw$ for an integer $w$.
The bound $n\geq d^2$ from~\eqref{lb:budget} now gives $w\geq d+1$, hence $n\geq d^2+d-1$.

To attain the bound, put $k\coloneqq 1$ for $d=2$ and $k\coloneqq 2$ otherwise.
The circuits of \cref{lb:prop:qubit,con:thm} use $d^2-1+k$ queries.
Their sole final diagram is $\Sq_d$ with one extra cell in each of the first $k$ rows, so its representation is $\det(U)^d\bigwedge^k U$.
Write $\ket S$ for the normalized antisymmetrization of the elements of $S\subseteq\{1,\ldots,d\}$ in increasing order.
By \cref{end:lem:memory}, in a fixed encoding the final memory is
\[
 \ket{m_U}=\frac{\det(U)^d}{\sqrt{\binom dk}}\sum_{|S|=k}\ket S\otimes U^{\otimes k}\ket S .
\]
Send the first factor $\ket S$ to $\varepsilon_S\ket{S^c}$, where $\varepsilon_S$ is the sign of listing $S$ then $S^c$, each in increasing order.
This isometry extends to the whole memory with extra registers fixed at $\ket0$ on the reached subspace.
Exchanging the two factors gives
\begin{equation}\label{end:exterior-memory}
 \det(U)^d\,(U^{\otimes k}\otimes I^{\otimes(d-k)})\ket{A_d},\qquad
 \ket{A_d}\coloneqq \frac{1}{\sqrt{\binom dk}}\sum_{|S|=k}\varepsilon_S\ket S\otimes\ket{S^c}.
\end{equation}
Grouping permutations by their first $k$ symbols shows that $\ket{A_d}$ is totally antisymmetric.
Apply $U$ to the last $d-k$ registers.
Since $U^{\otimes d}\ket{A_d}=\det(U)\ket{A_d}$, undoing the preparation of $\ket{A_d}$ resets the memory after $d^2+d-1$ queries.
The overall phase is $\det(U)^{d+1}$.
\end{proof}

\section*{Acknowledgements}
\addcontentsline{toc}{section}{Acknowledgements}

We thank Yu-Ao Chen for his observations on optimal repeated inversion and on reusing the antisymmetric memory, which we incorporated in version~2 of this paper (\cref{app:choi}).

D.G.\ and M.O.\ were supported by the Dutch Research Council (NWO) through National Growth Fund grant NGF.1623.23.025, ``Qudits in theory and experiment''.
D.G.\ would like to thank the Isaac Newton Institute for Mathematical Sciences, Cambridge, for support and hospitality during the programme \emph{Mathematics of many-body entanglement}, where work on this paper was undertaken.
This work was supported by EPSRC grant EP/Z000580/1.

S.A.\ received support from MEXT Q-LEAP (\mbox{JPMXS0120319794}) and JST CREST (\mbox{JPMJCR2113}).
M.S.\ acknowledges support from the National Science Centre, Poland, under the SONATA BIS 14 grant No.~UMO-2024/54/E/ST2/00316.
S.Y.\ was supported by JSPS KAKENHI Grant No.~26K25550.
The work of S.Y.\ and M.M.\ was supported by MEXT Q-LEAP (\mbox{JPMXS0118069605}), JST CREST (\mbox{JPMJCR25I5}), JST ASPIRE (\mbox{JPMJAP25A3}), JST NEXUS (\mbox{JPMJNX26C9}), and IBM Quantum.

\paragraph*{Use of AI.}
The solution builds on our work on unitary inversion over the past year.
On September~20, 2026, we obtained our initial solution with GPT-6 Astra in ChatGPT after extensive human guidance.
We used later OpenAI and Anthropic models to simplify the solution and its exposition.
Most of the text in the appendices was written by AI, and we intend to improve the presentation in future revisions.

\paragraph*{Concurrent work.}
Chen, Tang, Zhang, Cao and Wang~\cite{CTZCW2026reset} independently determined the minimum number of queries for exact unitary inversion with and without a memory reset.
Their \href{https://hexagonmath.org/2612.09869}{Hexagon submission} lists Codex version~6.3, which we understand to refer to the later GPT-6.3 Astra model.

\phantomsection
\addcontentsline{toc}{section}{\refname}
\bibliographystyle{unsrturl}
\begingroup
\footnotesize
\bibliography{references}

@article{CDP2008architecture,
  author  = {Chiribella, Giulio and D'Ariano, Giacomo Mauro and Perinotti, Paolo},
  title   = {Quantum Circuit Architecture},
  journal = {Physical Review Letters},
  volume  = {101},
  pages   = {060401},
  year    = {2008},
  doi     = {10.1103/PhysRevLett.101.060401},
  eprint  = {0712.1325},
  archivePrefix = {arXiv}
}

@article{CDP2008supermaps,
  author  = {Chiribella, Giulio and D'Ariano, Giacomo Mauro and Perinotti, Paolo},
  title   = {Transforming quantum operations: quantum supermaps},
  journal = {EPL},
  volume  = {83},
  pages   = {30004},
  year    = {2008},
  doi     = {10.1209/0295-5075/83/30004},
  eprint  = {0804.0180},
  archivePrefix = {arXiv}
}

@article{CDP2009framework,
  author  = {Chiribella, Giulio and D'Ariano, Giacomo Mauro and Perinotti, Paolo},
  title   = {Theoretical framework for quantum networks},
  journal = {Physical Review A},
  volume  = {80},
  pages   = {022339},
  year    = {2009},
  doi     = {10.1103/PhysRevA.80.022339},
  eprint  = {0904.4483},
  archivePrefix = {arXiv}
}

@article{BCDFP2010learning,
  author  = {Bisio, Alessandro and Chiribella, Giulio and D'Ariano, Giacomo Mauro and Facchini, Stefano and Perinotti, Paolo},
  title   = {Optimal quantum learning of a unitary transformation},
  journal = {Physical Review A},
  volume  = {81},
  pages   = {032324},
  year    = {2010},
  doi     = {10.1103/PhysRevA.81.032324},
  eprint  = {0903.0543},
  archivePrefix = {arXiv}
}

@misc{SCHL2016refocusing,
  author  = {Sardharwalla, Imdad S. B. and Cubitt, Toby S. and Harrow, Aram W. and Linden, Noah},
  title   = {Universal refocusing of systematic quantum noise},
  year    = {2016},
  eprint  = {1602.07963},
  archivePrefix = {arXiv}
}

@article{Navascues2018resetting,
  author  = {Navascu{\'e}s, Miguel},
  title   = {Resetting uncontrolled quantum systems},
  journal = {Physical Review X},
  volume  = {8},
  pages   = {031008},
  year    = {2018},
  doi     = {10.1103/PhysRevX.8.031008},
  eprint  = {1710.02470},
  archivePrefix = {arXiv}
}

@article{TDN2020translating,
  author  = {Trillo, David and Dive, Benjamin and Navascu{\'e}s, Miguel},
  title   = {Translating uncontrolled systems in time},
  journal = {Quantum},
  volume  = {4},
  pages   = {374},
  year    = {2020},
  doi     = {10.22331/q-2020-12-15-374},
  eprint  = {1903.10568},
  archivePrefix = {arXiv}
}

@article{MSM2019conjugation,
  author  = {Miyazaki, Jisho and Soeda, Akihito and Murao, Mio},
  title   = {Complex conjugation supermap of unitary quantum maps and its universal implementation protocol},
  journal = {Physical Review Research},
  volume  = {1},
  pages   = {013007},
  year    = {2019},
  doi     = {10.1103/PhysRevResearch.1.013007},
  eprint  = {1706.03481},
  archivePrefix = {arXiv}
}

@article{QDSSM2019inversion,
  author  = {Quintino, Marco T{\'u}lio and Dong, Qingxiuxiong and Shimbo, Atsushi and Soeda, Akihito and Murao, Mio},
  title   = {Reversing unknown quantum transformations: universal quantum circuit for inverting general unitary operations},
  journal = {Physical Review Letters},
  volume  = {123},
  pages   = {210502},
  year    = {2019},
  doi     = {10.1103/PhysRevLett.123.210502},
  eprint  = {1810.06944},
  archivePrefix = {arXiv}
}

@article{YSM2023qubit,
  author  = {Yoshida, Satoshi and Soeda, Akihito and Murao, Mio},
  title   = {Reversing unknown qubit-unitary operation, deterministically and exactly},
  journal = {Physical Review Letters},
  volume  = {131},
  pages   = {120602},
  year    = {2023},
  doi     = {10.1103/PhysRevLett.131.120602},
  eprint  = {2209.02907},
  archivePrefix = {arXiv}
}

@article{MZCLLW2025pqcomb,
  author  = {Mo, Yin and Zhang, Lei and Chen, Yu-Ao and Liu, Yingjian and Lin, Tengxiang and Wang, Xin},
  title   = {Parameterized quantum comb and simpler circuits for reversing unknown qubit-unitary operations},
  journal = {npj Quantum Information},
  volume  = {11},
  pages   = {32},
  year    = {2025},
  doi     = {10.1038/s41534-025-00979-1},
  eprint  = {2403.03761},
  archivePrefix = {arXiv}
}

@misc{CMLZW2024qura,
  author  = {Chen, Yu-Ao and Mo, Yin and Liu, Yingjian and Zhang, Lei and Wang, Xin},
  title   = {Quantum algorithm for reversing unknown unitary evolutions},
  year    = {2025},
  eprint  = {2403.04704v3},
  archivePrefix = {arXiv}
}

@article{OYM2025lower,
  author  = {Odake, Tatsuki and Yoshida, Satoshi and Murao, Mio},
  title   = {Analytical lower bound on query complexity for transformations of unknown unitary operations},
  journal = {Physical Review Letters},
  volume  = {135},
  pages   = {230603},
  year    = {2025},
  doi     = {10.1103/drp2-rzzw},
  eprint  = {2405.07625},
  archivePrefix = {arXiv}
}

@misc{GYMO2025sequential,
  author  = {Grinko, Dmitry and Yoshida, Satoshi and Murao, Mio and Ozols, Maris},
  title   = {Sequential quantum processes with group symmetries},
  year    = {2026},
  eprint  = {2510.07100v2},
  archivePrefix = {arXiv}
}

@inproceedings{CYZ2025approximation,
  author    = {Chen, Kean and Yu, Nengkun and Zhang, Zhicheng},
  title     = {Approximation does not help in quantum unitary time-reversal},
  booktitle = {Proceedings of the 58th Annual ACM Symposium on Theory of Computing (STOC 2026)},
  pages     = {1376--1387},
  year      = {2026},
  doi       = {10.1145/3798129.3800847},
  eprint    = {2507.05736},
  archivePrefix = {arXiv}
}

@article{OCB2012correlations,
  author  = {Oreshkov, Ognyan and Costa, Fabio and Brukner, {\v C}aslav},
  title   = {Quantum correlations with no causal order},
  journal = {Nature Communications},
  volume  = {3},
  pages   = {1092},
  year    = {2012},
  doi     = {10.1038/ncomms2076},
  eprint  = {1105.4464},
  archivePrefix = {arXiv}
}

@article{CDPV2013causal,
  author  = {Chiribella, Giulio and D'Ariano, Giacomo Mauro and Perinotti, Paolo and Valiron, Beno{\^i}t},
  title   = {Quantum computations without definite causal structure},
  journal = {Physical Review A},
  volume  = {88},
  pages   = {022318},
  year    = {2013},
  doi     = {10.1103/PhysRevA.88.022318},
  eprint  = {0912.0195},
  archivePrefix = {arXiv}
}

@article{QE2022deterministic,
  author  = {Quintino, Marco T{\'u}lio and Ebler, Daniel},
  title   = {Deterministic transformations between unitary operations: exponential advantage with adaptive quantum circuits and the power of indefinite causality},
  journal = {Quantum},
  volume  = {6},
  pages   = {679},
  year    = {2022},
  doi     = {10.22331/q-2022-03-31-679},
  eprint  = {2109.08202},
  archivePrefix = {arXiv}
}

@article{MGE2012benchmarking,
  author  = {Magesan, Easwar and Gambetta, Jay M. and Emerson, Joseph},
  title   = {Characterizing quantum gates via randomized benchmarking},
  journal = {Physical Review A},
  volume  = {85},
  pages   = {042311},
  year    = {2012},
  doi     = {10.1103/PhysRevA.85.042311},
  eprint  = {1109.6887},
  archivePrefix = {arXiv}
}

@article{YRC2020programming,
  author  = {Yang, Yuxiang and Renner, Renato and Chiribella, Giulio},
  title   = {Optimal universal programming of unitary gates},
  journal = {Physical Review Letters},
  volume  = {125},
  pages   = {210501},
  year    = {2020},
  doi     = {10.1103/PhysRevLett.125.210501},
  eprint  = {2007.10363},
  archivePrefix = {arXiv}
}

@article{QDSSM2019probabilistic,
  author  = {Quintino, Marco T{\'u}lio and Dong, Qingxiuxiong and Shimbo, Atsushi and Soeda, Akihito and Murao, Mio},
  title   = {Probabilistic exact universal quantum circuits for transforming unitary operations},
  journal = {Physical Review A},
  volume  = {100},
  pages   = {062339},
  year    = {2019},
  doi     = {10.1103/PhysRevA.100.062339},
  eprint  = {1909.01366},
  archivePrefix = {arXiv}
}

@article{OV1996symmetric,
  author  = {Okounkov, Andrei and Vershik, Anatoly},
  title   = {A new approach to representation theory of symmetric groups},
  journal = {Selecta Mathematica (New Series)},
  volume  = {2},
  number  = {4},
  pages   = {581--605},
  year    = {1996},
  doi     = {10.1007/BF02433451}
}

@book{FH1991representation,
  author    = {Fulton, William and Harris, Joe},
  title     = {Representation Theory: A First Course},
  series    = {Graduate Texts in Mathematics},
  volume    = {129},
  publisher = {Springer},
  year      = {1991}
}

@article{Kerov1993transition,
  author  = {Kerov, Sergei V.},
  title   = {Transition probabilities of continual {Y}oung diagrams and the {M}arkov moment problem},
  journal = {Functional Analysis and Its Applications},
  volume  = {27},
  number  = {2},
  pages   = {104--117},
  year    = {1993},
  doi     = {10.1007/BF01085981}
}

@book{Kerov2003asymptotic,
  author    = {Kerov, Sergei V.},
  title     = {Asymptotic Representation Theory of the Symmetric Group and its Applications in Analysis},
  series    = {Translations of Mathematical Monographs},
  volume    = {219},
  publisher = {American Mathematical Society},
  year      = {2003},
  note      = {Translated from the Russian by N. V. Tsilevich}
}

@article{Biane1998free,
  author  = {Biane, Philippe},
  title   = {Representations of symmetric groups and free probability},
  journal = {Advances in Mathematics},
  volume  = {138},
  number  = {1},
  pages   = {126--181},
  year    = {1998},
  doi     = {10.1006/aima.1998.1745}
}

@book{Molev2007yangians,
  author    = {Molev, Alexander},
  title     = {Yangians and Classical {L}ie Algebras},
  series    = {Mathematical Surveys and Monographs},
  volume    = {143},
  publisher = {American Mathematical Society},
  year      = {2007}
}

@inproceedings{GSLW2019qsvt,
  author    = {Gily{\'e}n, Andr{\'a}s and Su, Yuan and Low, Guang Hao and Wiebe, Nathan},
  title     = {Quantum singular value transformation and beyond: exponential improvements for quantum matrix arithmetics},
  booktitle = {Proceedings of the 51st Annual ACM SIGACT Symposium on Theory of Computing (STOC 2019)},
  pages     = {193--204},
  year      = {2019},
  doi       = {10.1145/3313276.3316366},
  eprint    = {1806.01838},
  archivePrefix = {arXiv}
}

@article{VKL1999decoupling,
  author  = {Viola, Lorenza and Knill, Emanuel and Lloyd, Seth},
  title   = {Dynamical decoupling of open quantum systems},
  journal = {Physical Review Letters},
  volume  = {82},
  pages   = {2417--2421},
  year    = {1999},
  doi     = {10.1103/PhysRevLett.82.2417},
  eprint  = {quant-ph/9809071},
  archivePrefix = {arXiv}
}

@article{OKSM2024hamiltonian,
  author  = {Odake, Tatsuki and Kristj{\'a}nsson, Hl{\'e}r and Soeda, Akihito and Murao, Mio},
  title   = {Higher-order quantum transformations of {H}amiltonian dynamics},
  journal = {Physical Review Research},
  volume  = {6},
  pages   = {L012063},
  year    = {2024},
  doi     = {10.1103/PhysRevResearch.6.L012063},
  eprint  = {2303.09788},
  archivePrefix = {arXiv}
}

@article{IH2008asymptotic,
  author  = {Ishizaka, Satoshi and Hiroshima, Tohya},
  title   = {Asymptotic teleportation scheme as a universal programmable quantum processor},
  journal = {Physical Review Letters},
  volume  = {101},
  pages   = {240501},
  year    = {2008},
  doi     = {10.1103/PhysRevLett.101.240501},
  eprint  = {0807.4568},
  archivePrefix = {arXiv}
}

@article{IH2009ports,
  author  = {Ishizaka, Satoshi and Hiroshima, Tohya},
  title   = {Quantum teleportation scheme by selecting one of multiple output ports},
  journal = {Physical Review A},
  volume  = {79},
  pages   = {042306},
  year    = {2009},
  doi     = {10.1103/PhysRevA.79.042306},
  eprint  = {0901.2975},
  archivePrefix = {arXiv}
}

@misc{GBO2023circuits,
  author  = {Grinko, Dmitry and Burchardt, Adam and Ozols, Maris},
  title   = {Efficient quantum circuits for port-based teleportation},
  year    = {2023},
  eprint  = {2312.03188},
  archivePrefix = {arXiv}
}

@misc{AN2026parallelization,
  author  = {Anshu, Anurag and Nguyen, Quynh T.},
  title   = {A simple proof of unitary parallelization via port-based teleportation},
  year    = {2026},
  eprint  = {2610.30761},
  archivePrefix = {arXiv}
}

@article{MSSH2018optimal,
  author  = {Mozrzymas, Marek and Studzi{\'n}ski, Micha{\l} and Strelchuk, Sergii and Horodecki, Micha{\l}},
  title   = {Optimal port-based teleportation},
  journal = {New Journal of Physics},
  volume  = {20},
  number  = {5},
  pages   = {053006},
  year    = {2018},
  doi     = {10.1088/1367-2630/aab8e7}
}

@article{YKSQM2026correspondence,
  author  = {Yoshida, Satoshi and Koizumi, Yuki and Studzi{\'n}ski, Micha{\l} and Quintino, Marco T{\'u}lio and Murao, Mio},
  title   = {One-to-One Correspondence between Deterministic Port-Based Teleportation and Unitary Estimation},
  journal = {IEEE Transactions on Information Theory},
  volume  = {72},
  number  = {4},
  pages   = {2358--2377},
  year    = {2026},
  doi     = {10.1109/TIT.2026.3658543}
}

@article{AKM2019discrimination,
  author  = {Akibue, Seiseki and Kato, Go and Marumo, Naoki},
  title   = {Perfect discrimination of non-orthogonal quantum states with posterior classical partial information},
  journal = {Physical Review A},
  volume  = {99},
  pages   = {020102(R)},
  year    = {2019},
  doi     = {10.1103/PhysRevA.99.020102},
  eprint  = {1811.08089},
  archivePrefix = {arXiv}
}

@misc{CJW2004transformations,
  author  = {Chefles, Anthony and Jozsa, Richard and Winter, Andreas},
  title   = {On the existence of physical transformations between sets of quantum states},
  year    = {2003},
  eprint  = {quant-ph/0307227},
  archivePrefix = {arXiv}
}

@misc{CTZCW2026reset,
  author = {Chen, Ranyiliu and Tang, Ziao and Zhang, Lei and Cao, Yimeng and Wang, Xin},
  title = {Exact Cost of Reversing an Unknown Unitary and Resetting the Memory},
  year = {2026},
  eprint = {2612.44117v1},
  archivePrefix = {arXiv}
}

@misc{Chen2026catalytic,
  author = {Chen, Yu-Ao},
  title = {A Catalytic Algorithm for Transposing Unknown Qutrit Unitaries with Tight Query Bounds},
  year = {2026},
  eprint = {2610.12664v1},
  archivePrefix = {arXiv}
}

@article{GST2024topological,
  author = {Gavorov{\'a}, Zuzana and Seidel, Matan and Touati, Yonathan},
  title = {Topological obstructions to quantum computation with unitary oracles},
  journal = {Physical Review A},
  volume = {109},
  pages = {032625},
  year = {2024},
  doi = {10.1103/PhysRevA.109.032625},
  eprint = {2011.10031},
  archivePrefix = {arXiv}
}
\endgroup

\appendix
\addtocontents{toc}{\protect\setcounter{tocdepth}{1}}
\setlength{\abovedisplayskip}{6pt plus 2pt minus 2pt}
\setlength{\belowdisplayskip}{6pt plus 2pt minus 2pt}
\crefalias{section}{appendix}
\crefalias{subsection}{subappendix}
\Needspace{23\baselineskip}
\section*{Guide to the appendices}\label{app:guide}

Appendices~\ref{app:gauge}--\ref{circ:sec} connect sequential circuits with probability flows on Young's lattice.

\begin{center}
\small
\begin{tabular}{@{}l@{\quad}l@{}}
\toprule
\Cref{app:gauge} & How does symmetry simplify the search for an optimal inverter?\\
\Cref{app:transport} & How can we build a flow and check whether it attains the fidelity bound?\\
\Cref{circ:sec} & How do we turn a flow into a circuit, and what does a memory reset cost?\\
\midrule
\Cref{lb:sec} & Why do $d^2$ queries suffice for exact inversion only for qubits?\\
\Cref{app:examples} & What does the optimal construction look like for $d=3$ and $d=4$?\\
\midrule
\Cref{fid:sec} & How do we attain the linear fidelity bound for $n\leq d^2-3$?\\
\Cref{app:qubit} & What fidelity can we achieve just below the threshold for exact inversion?\\
\midrule
\Cref{app:final} & Which Young diagrams can an exact inverter reach after $d^2+1$ queries?\\
\Cref{app:choi} & How many queries are needed to invert the same unitary on successive inputs?\\
\Cref{app:perfect-flow} & How can we simplify the construction if we skip the memory reset?\\
\Cref{diamond:sec} & How are optimal Haar-average fidelity and worst-case diamond-norm error related?\\
\Cref{app:models} & How do the flow constraints differ for parallel, sequential and general strategies?\\
\bottomrule
\end{tabular}
\end{center}

\noindent
The proofs of \cref{intro:thm:main,intro:thm:fidelity} use only Appendices~\ref{app:gauge}--\ref{app:qubit}.
\Cref{app:choi} proves \cref{intro:thm:repeated}.

\section{The Gram SDP and its symmetry reduction}\label{app:gauge}

We derive the Gram SDP from sequential circuits, then use a real Schur basis to reduce its trace constraints to one equation per edge of Young's lattice.

\subsection{Equivalence with sequential circuits}\label{gauge:subsec:gram}

\begin{proof}[Proof of \cref{sdp:thm:gram}]
Choose factors $X_t=\widehat{\Psi}_t^\dagger \widehat{\Psi}_t$ with $\widehat{\Psi}_t$ taking values in $\mathcal M_{t+1}$.
On $\mathcal X_1\otimes\mathcal Q_t$, with $\mathcal Q_t=\Sym^t(\mathcal Y\otimes\mathcal X)$, define the maps before and after gate $W_{t+1}$ by
\begin{equation}\label{sdp:before-after}
 L_0\coloneqq I,\qquad L_t\coloneqq \widehat{\Psi}_{t-1}\otimes I_{\mathcal X_{t+1}}\quad(t\geq1),\qquad
 H_t\ket v\coloneqq \sum_y\ket y\otimes \widehat{\Psi}_t(\ket v\otimes\ket y).
\end{equation}
On the spanning vectors $\ket{v_t}\coloneqq \ket\psi\otimes\dket Z^{\otimes t}$, separating the last query gives
\begin{equation}\label{sdp:kernel}
 L_t\ket{v_t}=(Z\otimes I)H_{t-1}\ket{v_{t-1}}\qquad(t\geq1).
\end{equation}
For a circuit take the factors~\eqref{sdp:coefficient}, so $H_t\ket{v_t}=\Psi_t(Z)\ket\psi$.
The prefix recursion~\eqref{sdp:prefixes} on this spanning set becomes
\begin{equation}\label{sdp:gate}
 W_{t+1}L_t=H_t\qquad(0\leq t\leq n).
\end{equation}
For $t\geq1$ and $\ket v\in\mathcal X_1\otimes\mathcal Q_t$, we sum over the output basis in~\eqref{sdp:before-after} and use $W_{t+1}^\dagger W_{t+1}=I$ to obtain
\[
 \bra v\Tr_{\mathcal Y_{t+1}}(X_t)\ket v
 =\|H_t\ket v\|^2
 =\|L_t\ket v\|^2
 =\bra v(X_{t-1}\otimes I_{\mathcal X_{t+1}})\ket v .
\]
At $t=0$ the same argument gives $\Tr_{\mathcal Y_1}X_0=H_0^\dagger H_0=I$.

Conversely, the constraints give $L_t^\dagger L_t=H_t^\dagger H_t$.
Thus $L_t\ket v\mapsto H_t\ket v$ defines an isometry on the range of $L_t$~\cite{CJW2004transformations,AKM2019discrimination}.
Pad each memory $\mathcal M_{t+1}$ to dimension $\max_{0\leq s\leq t}\operatorname{rank}X_s$ so that this map extends to an isometry $W_{t+1}$ on the entire input.
Starting from $W_1=H_0$, equations~\eqref{sdp:kernel} and~\eqref{sdp:gate} now give $H_t\ket{v_t}=\Psi_t(Z)\ket\psi$ by induction.
The resulting circuit realizes the prescribed $X_t$ and attains~\eqref{sdp:score}.
Summing the last constraint over an orthonormal basis of $\mathcal X_1\otimes\mathcal Q_t$ gives $\Tr X_t\leq d\Tr X_{t-1}\leq d^{t+1}$ by positivity, so the feasible set is compact.
\end{proof}

\subsection{A real Schur basis}\label{gauge:subsec:schur}

For $\sigma\in S_i$, the operator $P_\sigma\ket{y_1\cdots y_i}\coloneqq \ket{y_{\sigma^{-1}(1)}\cdots y_{\sigma^{-1}(i)}}$ permutes the wires of $(\CC^d)^{\otimes i}$.
The Specht module $\mathcal S_\lambda$ has the orthonormal basis $\ket T$ of tableaux $T\in\SYT(\lambda)$, which are the paths from $\varnothing$ to $\lambda$.
For $Q\in\SYT(\beta)$ and an edge $\beta\to\lambda$, the path $Q\mathord{\rightarrow}\lambda$ is $Q$ followed by this edge.

We take $\varphi_\lambda$ in Young's orthogonal form~\cite{OV1996symmetric}.
The exchange of the wires $j$ and $j+1$ then changes only the steps $j$ and $j+1$ of a path, as in~\eqref{pre:swap}.
In particular, the matrices $\varphi_\lambda(\sigma)$ are real, and a permutation of the first $i-1$ wires fixes the last step.

Let $\tau$ exchange the last two wires.
For $Q\in\SYT(\gamma)$ and $\gamma\to\beta\to\lambda$, Young's orthogonal form~\eqref{pre:swap} gives the coefficients of~\eqref{red:swap},
\begin{equation}\label{gauge:diamond-coefficient}
 \varphi_\lambda(\tau)\ket{Q\mathord{\rightarrow}\beta\mathord{\rightarrow}\lambda}
 =\sum_{\substack{\alpha\in\lambda-\square\\\gamma\in\alpha-\square}}
 S^{\alpha\beta}_{\lambda\gamma}\ket{Q\mathord{\rightarrow}\alpha\mathord{\rightarrow}\lambda}.
\end{equation}
The swap fixes $\gamma,\lambda$ and mixes at most two intermediate diagrams.
Collecting its coefficients for fixed intermediate diagrams $\alpha,\beta$ and varying endpoints $\gamma,\lambda$ gives $S^{\alpha\beta}$.

\begin{lemma}[Real Schur gauge]\label{gauge:lem:real}
There are orthonormal bases of the Weyl modules $\mathcal W_\lambda$ and phases of the Clebsch--Gordan blocks with the following properties.
The coefficients $\CG_\beta^\lambda(q;p,y)$ in~\eqref{pre:cg} are real for every edge $\beta\to\lambda$.
Put $\ket{\square,q,T}\coloneqq \ket q$ for the only tableau $T$ of $\square$, and
\begin{equation}\label{gauge:schur-recursion}
 \ket{\lambda,q,Q\mathord{\rightarrow}\lambda}\coloneqq \sum_{p,y}\CG_\beta^\lambda(q;p,y)\,\ket{\beta,p,Q}\otimes\ket y
 \qquad(Q\in\SYT(\beta),\ \beta\to\lambda).
\end{equation}
The vectors $\ket{\lambda,q,T}$ with $\lambda\vdash_di$ are a real orthonormal basis of $(\CC^d)^{\otimes i}$.
For $U\in\U(d)$ and $\sigma\in S_i$ they satisfy
\begin{equation}\label{gauge:schur-action}
 U^{\otimes i}\ket{\lambda,q,T}=\sum_{q'}\rho_\lambda(U)_{q'q}\,\ket{\lambda,q',T},\qquad
 P_\sigma\ket{\lambda,q,T}=\sum_{T'}\varphi_\lambda(\sigma)_{T'T}\,\ket{\lambda,q,T'} .
\end{equation}
\end{lemma}

\begin{proof}
Let $\mathcal T_\lambda$ be the space of linear maps $w\colon\mathcal S_\lambda\to(\CC^d)^{\otimes i}$ with $P_\sigma w=w\,\varphi_\lambda(\sigma)$ for all $\sigma\in S_i$.
By Schur--Weyl duality~\eqref{pre:schur-weyl}, the action $w\mapsto U^{\otimes i}w$ makes $\mathcal T_\lambda$ a copy of the Weyl module, so we take $\mathcal W_\lambda\coloneqq \mathcal T_\lambda$.
For $w,w'\in\mathcal T_\lambda$ the operator $w^\dagger w'$ commutes with $\varphi_\lambda$.
Schur's lemma gives $w^\dagger w'=\braket w{w'}I$, and this defines an invariant inner product on $\mathcal T_\lambda$.

The equations $P_\sigma w=w\,\varphi_\lambda(\sigma)$ have real coefficients.
Hence $\mathcal T_\lambda$ has an orthonormal basis of real matrices $w^\lambda_1,\ldots,w^\lambda_{s(\lambda)}$, where we take $w^\square_q\coloneqq \ket q$.
The vectors $\ket{\lambda,q,T}\coloneqq w^\lambda_q\ket T$ are then real, and they satisfy~\eqref{gauge:schur-action} by construction.

For $w\in\mathcal T_\lambda$ and $w'\in\mathcal T_{\lambda'}$ with $\lambda\neq\lambda'$, Schur's lemma gives $w^\dagger w'=0$.
Thus the vectors $\ket{\lambda,q,T}$ are orthonormal, and by~\eqref{pre:schur-weyl} they span $(\CC^d)^{\otimes i}$.

It remains to prove the recursion.
For an edge $\beta\to\lambda$, let $\iota\ket Q\coloneqq \ket{Q\mathord{\rightarrow}\lambda}$ include $\mathcal S_\beta$ in $\mathcal S_\lambda$.
This inclusion commutes with the permutations of the first $i-1$ wires.
For each $y$, the real map $(I\otimes\bra y)\,w^\lambda_q\,\iota$ thus belongs to $\mathcal T_\beta$.
We expand it in the real basis of $\mathcal T_\beta$ and get real numbers $C(q;p,y)$ with
\[
 w^\lambda_q\,\iota=\sum_{p,y}C(q;p,y)\;w^\beta_p\otimes\ket y .
\]
Consider the map $\ket q\mapsto\sum_{p,y}C(q;p,y)\ket p\otimes\ket y$ from $\mathcal W_\lambda$ to $\mathcal W_\beta\otimes\mathcal W_\square$.
It commutes with the actions of $\U(d)$, and it is an isometry since $(w^\lambda_q\iota)^\dagger w^\lambda_{q'}\iota=\delta_{qq'}I$.
By the Pieri rule there is only one such map up to a phase.
We choose the phase of $\CG_\beta^\lambda$ such that this map is $(\CG_\beta^\lambda)^\dagger$.
Then $C=\CG_\beta^\lambda$, and the displayed equation applied to $\ket Q$ is~\eqref{gauge:schur-recursion}.
\end{proof}

From now on we use these bases.
Recall that $s(\lambda)=\dim\mathcal W_\lambda$, and that $\lambda+_d\square$ and $\lambda-\square$ are the children and the parents of $\lambda$.

\begin{lemma}[Orthogonality relations]\label{gauge:lem:cg}
For $\mu,\mu'\in\beta+_d\square$ and for $\alpha,\alpha'\in\lambda-\square$,
\begin{align}
\sum_{p,y}\CG_\beta^\mu(q;p,y)\,\CG_\beta^{\mu'}(q';p,y)
&=\delta_{\mu\mu'}\delta_{qq'},\label{gauge:orthogonality}\\
\sum_{q,y}\CG_\alpha^\lambda(q;p,y)\,\CG_{\alpha'}^\lambda(q;p',y)
&=\delta_{\alpha\alpha'}\delta_{pp'}\,\frac{s(\lambda)}{s(\alpha)}.\label{gauge:trace}
\end{align}
\end{lemma}

\begin{proof}
The first identity states that $\CG_\beta$ in~\eqref{pre:pieri} is unitary.
The left side of the second identity is the $(p',p)$ entry of $K\coloneqq \Tr_{\mathcal W_\square}\bigl[(\CG_{\alpha'}^\lambda)^\dagger\CG_\alpha^\lambda\bigr]$.
This map from $\mathcal W_\alpha$ to $\mathcal W_{\alpha'}$ commutes with the action of $\U(d)$.
By Schur's lemma it vanishes for $\alpha\neq\alpha'$, and $K=cI$ for $\alpha=\alpha'$ with $c\,s(\alpha)=\Tr\bigl[\CG_\alpha^\lambda(\CG_\alpha^\lambda)^\dagger\bigr]=s(\lambda)$.
\end{proof}

\subsection{The recoupling isometry}\label{gauge:subsec:racah}

The $F$-symbols~\eqref{flow:local-map} compare two ways to couple a third system to $\mathcal W_\lambda$.
An outgoing edge $\lambda\to\lambda+y$ corresponds to a summand of $\mathcal W_\lambda\otimes\mathcal W_\square$, and an incoming edge $\lambda-a\to\lambda$ to a summand of $\mathcal W_\lambda\otimes\overline{\mathcal W_\square}$.
Recall the weights $w^+_{\beta\to\lambda}=s(\lambda)/(d\,s(\beta))$ and $w^-_{\lambda\to\beta}=s(\beta)/(d\,s(\lambda))$ from~\eqref{prob:weights}.

\begin{lemma}[Recoupling isometry]\label{gauge:lem:racah}
Let $\lambda$ be a nonempty diagram with at most $d$ rows.
For $y\in\AC_d(\lambda)$ and $a\in\RC(\lambda)$, let $P_y$ and $Q_a$ be the orthogonal projectors onto $\mathcal W_{\lambda+y}\subset\mathcal W_\lambda\otimes\mathcal W_\square$ and $\mathcal W_{\lambda-a}\subset\mathcal W_\lambda\otimes\overline{\mathcal W_\square}$.
With the partial transpose $\Gamma$ on the last factor,
\begin{equation}\label{gauge:racah-overlap}
 \Racah_\lambda[y,a]=\frac{\Tr(P_y\,Q_a^\Gamma)}{\sqrt{s(\lambda+y)\,s(\lambda-a)}}
 =\frac{\sqrt{s(\lambda+y)\,s(\lambda-a)}}{s(\lambda)\,(c_y-c_a)} .
\end{equation}
Moreover $\Racah_\lambda^{\mathsf T}\Racah_\lambda=I$.
The weight vectors with entries $\braket{y}{w^+_\lambda}=\sqrt{w^+_{\lambda\to\lambda+y}}$ and $\braket{a}{w^-_\lambda}=\sqrt{w^-_{\lambda\to\lambda-a}}$ satisfy $\Racah_\lambda^{\mathsf T}\ket{w^+_\lambda}=\ket{w^-_\lambda}$.
\end{lemma}

\begin{proof}
\emph{Isometry.}
The summands $\mathcal W_{\lambda+y}$ are irreducible and distinct.
The operators $P_y/\sqrt{s(\lambda+y)}$ are thus an orthonormal basis, for the Hilbert--Schmidt inner product, of the operators that commute with $\rho_\lambda(U)\otimes U$ for all $U$.
Partial transposition preserves this inner product, and it maps the operators that commute with $\rho_\lambda(U)\otimes\overline U$ to these operators.
The orthonormal operators $Q_a/\sqrt{s(\lambda-a)}$ are thus mapped to orthonormal combinations of the $P_y/\sqrt{s(\lambda+y)}$.
The first expression in~\eqref{gauge:racah-overlap} gives the coefficients, so its columns are orthonormal.

\emph{Weights.}
In the same basis, the unit vector $I/\sqrt{d\,s(\lambda)}$ has the coefficients $\Tr(P_y)/\sqrt{d\,s(\lambda)\,s(\lambda+y)}=\sqrt{w^+_{\lambda\to\lambda+y}}$.
Its overlap with $Q_a^\Gamma/\sqrt{s(\lambda-a)}$ is $\sqrt{w^-_{\lambda\to\lambda-a}}$, since $\Tr Q_a^\Gamma=\Tr Q_a=s(\lambda-a)$.
This proves the last claim.

\emph{Matrix elements.}
Put $\beta\coloneqq \lambda-a$ and $\mu\coloneqq \lambda+y$.
The vector $\dket I=\sum_j\ket j\otimes\ket j$ in $\mathcal W_\square\otimes\overline{\mathcal W_\square}$ is invariant under $U\otimes\overline U$.
The map $J\coloneqq (\CG_\beta^\lambda\otimes I)(I\otimes\dket I)$ from $\mathcal W_\beta$ to $\mathcal W_\lambda\otimes\overline{\mathcal W_\square}$ thus commutes with the actions of $\U(d)$.
By~\eqref{gauge:trace}, $J^\dagger J=\Tr_{\mathcal W_\square}\bigl[(\CG_\beta^\lambda)^\dagger\CG_\beta^\lambda\bigr]=\frac{s(\lambda)}{s(\beta)}I$, so $Q_a=\frac{s(\beta)}{s(\lambda)}JJ^\dagger$.
The partial transpose of $\dproj I$ is the exchange $\tau$ of the two factors, and we obtain
\[
 Q_a^\Gamma=\frac{s(\beta)}{s(\lambda)}\,(\CG_\beta^\lambda\otimes I)(I\otimes\tau)\bigl((\CG_\beta^\lambda)^\dagger\otimes I\bigr) .
\]
Fix a tableau $Q\in\SYT(\beta)$ and identify $\mathcal W_\beta$ with the span of the vectors $\ket{\beta,p,Q}$.
By~\eqref{gauge:schur-recursion}, the isometry $\bigl((\CG_\beta^\lambda)^\dagger\otimes I\bigr)(\CG_\lambda^\mu)^\dagger$ embeds $\mathcal W_\mu$ along the path $Q\mathord{\rightarrow}\lambda\mathord{\rightarrow}\mu$.
By~\eqref{gauge:schur-action} and~\eqref{gauge:diamond-coefficient}, the compression of $\tau$ to this copy of $\mathcal W_\mu$ is $(c_y-c_a)^{-1}I$.
Therefore $\Tr(P_yQ_a^\Gamma)=\frac{s(\beta)}{s(\lambda)}\cdot\frac{s(\mu)}{c_y-c_a}$, which gives the second expression in~\eqref{gauge:racah-overlap}.
\end{proof}

\subsection{One constraint per edge}\label{gauge:subsec:last-query}

We now give the details behind \cref{red:lem:program}.
Let $i\coloneqq t+1$, and recall that $X_t$ acts on $\mathcal X_1\otimes\mathcal Q_t\otimes\mathcal Y_i$ with $\mathcal Q_t\subset\mathcal Y^{\otimes t}\otimes\mathcal X^{\otimes t}$.
We put the external wires last.
Thus $\mathcal Y^{\otimes i}$ consists of the $t$ query inputs followed by $\reg Y_i$, and $\mathcal X^{\otimes i}$ consists of the $t$ query outputs followed by $\reg X_1$.

\paragraph{Symmetry.}
On $\mathcal X_1\otimes\mathcal Q_t$ the first two factors of $R_t(A,B)$ in~\eqref{red:action} agree with $R_{t-1}(A,B)\otimes A_{\mathcal X_{t+1}}$.
Conjugation by $R_t(A,B)$ therefore preserves the trace constraints.
Entrywise complex conjugation also preserves them, since their coefficients are real.
The test vector~\eqref{sdp:payoff} is $\ket{\omega_n(U)}=\dket U^{\otimes N}$ with the external pair in the last position.
Hence $R_n(A,B)\ket{\omega_n(U)}=\ket{\omega_n(AUB^\dagger)}$, and complex conjugation maps $\ket{\omega_n(U)}$ to $\ket{\omega_n(\overline U)}$.
Haar measure is invariant under both changes of $U$, so the objective is also preserved.

\paragraph{Bases.}
For $\beta\vdash_dt$ and $\lambda,\mu\in\beta+_d\square$ we pair equal tableaux and define
\begin{align}
 \ket{e_{\beta;v,u}}
 &\coloneqq \frac1{\sqrt{d_\beta}}\sum_{T\in\SYT(\beta)}
       \ket{\beta,v,T}_{\mathcal Y^{\otimes t}}\otimes
       \ket{\beta,u,T}_{\mathcal X^{\otimes t}},\label{red:pair}\\
 \ket{E_t^{\lambda|\beta}(p,v)}
 &\coloneqq \frac1{\sqrt{d_\beta}}\sum_{T\in\SYT(\beta)}
       \ket{\beta,v,T}_{\mathcal Y^{\otimes t}}\otimes
       \ket{\lambda,p,T\mathord{\rightarrow}\lambda}_{\mathcal X^{\otimes i}},\label{red:edge}\\
 \ket{B_i^{\lambda\mu;\beta}(p,q)}
 &\coloneqq \frac1{\sqrt{d_\beta}}\sum_{T\in\SYT(\beta)}
       \ket{\mu,q,T\mathord{\rightarrow}\mu}_{\mathcal Y^{\otimes i}}\otimes
       \ket{\lambda,p,T\mathord{\rightarrow}\lambda}_{\mathcal X^{\otimes i}} .
 \label{red:basis}
\end{align}
The vectors~\eqref{red:pair} are an orthonormal basis of $\mathcal Q_t$.
By~\eqref{gauge:schur-recursion},
\begin{equation}\label{red:extend}
 \ket{E_t^{\lambda|\beta}(p,v)}=\sum_{u,a}\CG_\beta^\lambda(p;u,a)\,\ket{e_{\beta;v,u}}\otimes\ket a_{\reg X_1},\qquad
 \ket{B_i^{\lambda\mu;\beta}(p,q)}=\sum_{v,y}\CG_\beta^\mu(q;v,y)\,\ket{E_t^{\lambda|\beta}(p,v)}\otimes\ket y_{\reg Y_i} .
\end{equation}
Hence~\eqref{red:edge} and~\eqref{red:basis} are orthonormal bases adapted to~\eqref{red:unique} and~\eqref{red:pairs}.

\paragraph{Objective.}
The Schur basis is real, so $\dket I^{\otimes t}=\sum_{\beta,v,T}\ket{\beta,v,T}\otimes\ket{\beta,v,T}$.
Applying $U^{\otimes t}$ to the second factor gives
\begin{equation}\label{red:query}
 \dket U^{\otimes t}
 =\sum_{\beta\vdash_d t}\sqrt{d_\beta}\sum_{u,v=1}^{s(\beta)}
          \rho_\beta(U)_{uv}\,\ket{e_{\beta;v,u}} .
\end{equation}
For $N$ copies, split the tableaux of each $\lambda\vdash_dN$ according to their parents $\beta$.
By~\eqref{red:pair} and~\eqref{red:basis} we obtain
\begin{equation}\label{red:payoff}
 \ket{\omega_n(U)}=\sum_{\lambda\vdash_dN}\ \sum_{\beta\in\lambda-\square}\sqrt{d_\beta}
 \sum_{p,q=1}^{s(\lambda)}\rho_\lambda(U)_{pq}\,\ket{B_N^{\lambda\lambda;\beta}(p,q)} .
\end{equation}

\paragraph{The two sides of a constraint.}
Fix $t\geq1$ and an edge $\beta\to\lambda=\beta+b$ in~\eqref{red:edge}.
On the left of~\eqref{sdp:gram} we trace out $\reg Y_i$.
By~\eqref{red:extend} and~\eqref{red:normalization}, the result is a sum over the children $\mu$ of $\beta$ with the coefficients $\sum_{q,y}\CG_\beta^\mu(q;v,y)^2=s(\mu)/s(\beta)$ from~\eqref{gauge:trace}.
Hence
\begin{equation}\label{red:out}
 s(\beta)d_\beta\,\bra{E_t^{\lambda|\beta}(p,v)}\Tr_{\mathcal Y_i}(X_t)\ket{E_t^{\lambda|\beta}(p,v)}
 =\sum_{\mu\in\beta+_d\square}G_i^{\lambda\mu}[\beta,\beta].
\end{equation}

On the right, $X_{t-1}$ has the external wire $\reg X_1$ in the last position, and the output $\reg X_{t+1}$ of the last query stands apart.
We thus exchange the last two wires of $\mathcal X^{\otimes i}$ in~\eqref{red:edge}.
Write each $T\in\SYT(\beta)$ as $Q\mathord{\rightarrow}\beta$ with $Q\in\SYT(\gamma)$ and $\gamma\in\beta-\square$.
By~\eqref{gauge:schur-action} and~\eqref{gauge:diamond-coefficient}, the exchange turns $\ket{\lambda,p,Q\mathord{\rightarrow}\beta\mathord{\rightarrow}\lambda}$ into $\sum_\alpha S^{\alpha\beta}_{\lambda\gamma}\ket{\lambda,p,Q\mathord{\rightarrow}\alpha\mathord{\rightarrow}\lambda}$.
We split off the last wire by~\eqref{gauge:schur-recursion} and collect the sum over $Q$ by~\eqref{red:basis} at level $i-1$, which gives
\begin{equation}\label{red:inclusion}
 \ket{E_t^{\lambda|\beta}(p,v)}
 =\sum_{\alpha\in\lambda-\square}\
   \sum_{\gamma\in(\alpha-\square)\cap(\beta-\square)}\sqrt{\frac{d_\gamma}{d_\beta}}\,
   S^{\alpha\beta}_{\lambda\gamma}
   \sum_{p_0,x}\CG_\alpha^\lambda(p;p_0,x)\,
   \ket{B_{i-1}^{\alpha\beta;\gamma}(p_0,v)}\otimes\ket x_{\reg X_{t+1}} .
\end{equation}
By~\eqref{gauge:orthogonality}, the vectors given by the last sum are orthonormal for different pairs $(\alpha,\gamma)$.
Distinct values of $\alpha$ give different summands in~\eqref{red:pairs}.
Within each summand, the factors $\sqrt{d_\gamma d_{\gamma'}}/d_\beta$ from~\eqref{red:inclusion} combine with $s(\beta)d_\beta$ to give the normalization~\eqref{red:normalization}.
Contracting the two parent indices with the $\lambda$-row of $S^{\alpha\beta}$ gives
\begin{equation}\label{red:in}
 s(\beta)d_\beta\,\bra{E_t^{\lambda|\beta}(p,v)}(X_{t-1}\otimes I)\ket{E_t^{\lambda|\beta}(p,v)}
 =\sum_{\alpha\in\lambda-\square}
 \bigl(S^{\alpha\beta}G_{i-1}^{\alpha\beta}(S^{\alpha\beta})^{\mathsf T}\bigr)[\lambda,\lambda].
\end{equation}

\section{Block polynomials and cell balance}\label{app:transport}

This appendix proves the statements of \cref{flow:sec} on block polynomials and masses.
It then finds scalars that complete given blocks, and it determines the optimal final blocks.

\subsection{Plancherel weights and parent moments}\label{flow:subsec:plancherel}

Recall from~\eqref{flow:corner-polys} that $P_\beta$ and $A_\beta$ are the monic polynomials whose roots are the removable and the addable contents of $\beta$, respectively, and $Q_\beta=P_\beta A_\beta$.
By~\eqref{prob:weights} and~\eqref{flow:probability}, the Plancherel weight of adding a cell $b$ is
\begin{equation}\label{flow:weight-weyl}
 \pi_\beta(b)=\frac{d_{\beta+b}}{(|\beta|+1)\,d_\beta}=\frac{s(\beta+b)}{(d+c_b)\,s(\beta)}
 \qquad(b\in\AC_d(\beta)),
\end{equation}
where $d_\beta=\dim\mathcal S_\beta$ and $s(\beta)=\dim\mathcal W_\beta$.

\begin{lemma}[Plancherel weights~\cite{Kerov1993transition,Biane1998free,Kerov2003asymptotic,Molev2007yangians}]\label{flow:lem:plancherel}
Let $\beta\vdash_d i$ with $i\geq1$, and let $\ell_j\coloneqq \beta_j-j$ for $1\leq j\leq d$.
Then
\begin{equation}\label{flow:weyl-product}
(z+d)\frac{P_\beta(z)}{A_\beta(z)}
=\prod_{j=1}^d\frac{z-\ell_j}{z-\ell_j-1}
=\frac{z+d}{z}\prod_{b\in\beta}\Bigl(1-\frac{1}{(z-c_b)^2}\Bigr)^{-1} .
\end{equation}
The weights satisfy the following identities.
\begin{enumerate}[label=(\alph*),leftmargin=*,itemsep=0pt,topsep=2pt]
\item $\pi_\beta(b)=\dfrac{P_\beta(c_b)}{A_\beta'(c_b)}>0$ for $b\in\AC_d(\beta)$, and $\pi_{\beta-b}(b)=-\dfrac{P_\beta'(c_b)}{A_\beta(c_b)}$ for $b\in\RC(\beta)$.
\item For a diagram $\gamma$ and different cells $b,y\in\AC_d(\gamma)$, we have the \emph{diamond identity}
\begin{equation}\label{flow:diamond}
\pi_{\gamma+y}(b)\Bigl(1-\frac{1}{(c_b-c_y)^2}\Bigr)=\pi_\gamma(b) .
\end{equation}
\end{enumerate}
\end{lemma}

\begin{proof}
In~\eqref{flow:weyl-product}, a pair of equal adjacent rows gives $\ell_{j-1}=\ell_j+1$.
After these factors cancel, the product is $(z+d)P_\beta(z)/A_\beta(z)$.
If $\beta_d=0$, the factor $z+d$ is the numerator $z-\ell_d$ of the last row.
If $\beta_d>0$, this factor removes the formal cell from $A_\beta$, since the product contains only physical cells.
For the cell product, start at $\varnothing$ with $(z+d)/z$.
Adding $b$ changes one $\ell_j$ from $c_b-1$ to $c_b$, contributing the factor $(z-c_b)^2/((z-c_b)^2-1)$.

For an addable physical cell in row $r$, take residues at $c_b=\ell_r+1$.
The two sides give $(d+c_b)P_\beta(c_b)/A_\beta'(c_b)$ and $\prod_{j\ne r}(\ell_r+1-\ell_j)/(\ell_r-\ell_j)=s(\beta+b)/s(\beta)$ by~\eqref{pre:dimensions}.
For a removable cell, the reciprocal identity gives $-A_\beta(c_b)/((d+c_b)P_\beta'(c_b))=s(\beta-b)/s(\beta)$.
With~\eqref{flow:weight-weyl} this is~(a).
Finally, adding $y$ multiplies the residue at $c_b$ by $(1-(c_b-c_y)^{-2})^{-1}$, proving~\eqref{flow:diamond}.
\end{proof}

We use two ways of weighting the removable cells of a diagram $\lambda\vdash N$ with total content $C(\lambda)\coloneqq\sum_{b\in\lambda}c_b$.
First, in a uniformly random standard tableau of shape $\lambda$, the last cell is $b$ with probability $\tau_\lambda(b)\coloneqq d_{\lambda-b}/d_\lambda=1/(N\pi_{\lambda-b}(b))$.
By \cref{flow:lem:plancherel}(a) and~\eqref{flow:weyl-product}, the Cauchy transform of this distribution is~\cite{Kerov1993transition}
\begin{equation}\label{fid:cotransition}
 \sum_{b\in\RC(\lambda)}\frac{\tau_\lambda(b)}{z-c_b}
 =\frac1N\left(z-\frac{A_\lambda(z)}{P_\lambda(z)}\right)
 =\frac1z+\frac{2C(\lambda)}{Nz^2}+O(z^{-3}),
\end{equation}
so its mean content is $2C(\lambda)/N$.

For $\lambda\vdash_d N$, we now weight each removable cell $b$ by $s(\lambda-b)/s(\lambda)=d\,w^-_{\lambda\to\lambda-b}$.
For a function $f$ on cells define the \emph{parent sum}
\begin{equation}\label{lb:parent-sum}
\langle f\rangle_\lambda\coloneqq \sum_{b\in\RC(\lambda)}\frac{s(\lambda-b)}{s(\lambda)}\,f(b) .
\end{equation}

\begin{lemma}[Parent moments]\label{lb:lem:moments}
For each $\lambda\vdash_dN$ we have $\langle1\rangle_\lambda\leq d$, and equality holds if and only if $\lambda_d>0$.
If $\lambda_d>0$, then
\begin{equation}\label{lb:eq:moments}
\langle c\rangle_\lambda=N-d^2,
\qquad
\langle c^2\rangle_\lambda=2C(\lambda)+d^3-dN .
\end{equation}
\end{lemma}

\begin{proof}
By \cref{flow:lem:plancherel}(a) and~\eqref{flow:weight-weyl}, $1-A_\lambda(z)/((z+d)P_\lambda(z))$ has residue $s(\lambda-b)/s(\lambda)$ at each removable content $c_b$.
It vanishes at infinity, and the only other possible pole is $-d$.
By~\eqref{flow:weyl-product} the residue there is $\vartheta_\lambda\coloneqq d\prod_{b\in\lambda}(1-(d+c_b)^{-2})$.
This is nonnegative, vanishing exactly when $(d,1)\in\lambda$.
Partial fractions give
\begin{equation}\label{lb:downward}
\sum_{k\geq0}\langle c^k\rangle_\lambda\,z^{-k-1}
=1-\frac{z}{z+d}\prod_{b\in\lambda}\Bigl(1-\frac{1}{(z-c_b)^2}\Bigr)-\frac{\vartheta_\lambda}{z+d} .
\end{equation}
The coefficient of $z^{-1}$ is $\langle1\rangle_\lambda=d-\vartheta_\lambda$.
Let $\vartheta_\lambda=0$.
The expansions $\frac z{z+d}=1-\frac dz+\frac{d^2}{z^2}-\frac{d^3}{z^3}+\cdots$ and $\prod_b(1-(z-c_b)^{-2})=1-\frac N{z^2}-\frac{2C(\lambda)}{z^3}+\cdots$ then give~\eqref{lb:eq:moments}.
\end{proof}

\subsection{Mass and energy of a block}\label{app:flow-dim}

\begin{proof}[Proof of \cref{flow:prop:block}]
(a)~For $\beta\vdash_d i$ with $r_\beta$ removable cells, we have $q_\beta(z)=\bra{L_\beta(z)}G_i^{\beta\beta}\ket{L_\beta(z)}\geq0$ for real $z$ by~\eqref{flow:block-poly}.
Each coordinate of $\ket{L_\beta(z)}$ is monic of degree $r_\beta-1$, so every entry of $G_i^{\beta\beta}$ contributes once to $[z^{2r_\beta-2}]q_\beta$.
If this sum vanishes, the degree drops by at least two, since $q_\beta$ cannot have odd degree.
At a removable content $c_b$ we have $\ket{L_\beta(c_b)}=P_\beta'(c_b)\ket{\beta-b}$, so
\begin{equation}\label{flow:diagonal}
 q_\beta(c_b)=P_\beta'(c_b)^2\,G_i^{\beta\beta}[\beta-b,\beta-b] .
\end{equation}
Thus $q_\beta=0$ forces all diagonal entries to vanish, hence $G_i^{\beta\beta}=0$.

(b)~At removable contents, substitute~\eqref{flow:diagonal} and $Q_\beta'=P_\beta'A_\beta$ into~\eqref{flow:block-masses}.
At addable contents, use~\eqref{flow:block-poly} and $Q_\beta'=P_\beta A_\beta'$.
Both identities now follow from \cref{flow:lem:plancherel}(a).

(c)~Define $\ket{v_\ell}$ by $\braket{\beta-a}{v_\ell}\coloneqq p_\ell(c_a)/P_\beta'(c_a)$.
Then the matrix~\eqref{flow:block-entry} is $G_i^{\beta\beta}=\sum_\ell\proj{v_\ell}\succeq0$.
Lagrange interpolation gives $\braket{v_\ell}{L_\beta(z)}=p_\ell(z)$, so its block polynomial is $\sum_\ell p_\ell^2$.
For a nonzero polynomial nonnegative on $\RR$, every real root has even multiplicity.
Form $p$ with half of each real multiplicity, one root from each conjugate pair and the square root of the leading coefficient.
Then $q_\beta=|p|^2$ on $\RR$, and the real and imaginary parts of $p$ give the two squares.
\end{proof}

\subsection{Cell balance}\label{app:flow-balance}

On an edge $\beta\to\lambda=\beta+b$ at level $2\leq i\leq N$, the probability $p_{\beta\lambda}$ corresponds to mass $\pend_{\lambda\beta}=d\,p_{\beta\lambda}/(d+c_b)$.
Multiplying~\eqref{eq:edge} by $\pi_\beta(b)$ and using~\eqref{flow:diamond} gives the balance of mass on this edge,
\begin{equation}\label{flow:scaled-edge}
\underbrace{\pi_\beta(b)\,\bra{u_\beta(c_b)}G_{i-1}^{\beta\beta}\ket{u_\beta(c_b)}}_{\text{emitted}}
+\underbrace{\sum_{\substack{a\in\RC(\lambda)\\a\neq b}}\pi_{\beta-a}(b)\,G_{i-1}^{\lambda-a,\,\beta}}_{\text{moved in}}
=\underbrace{\pi_\beta(b)\,G_i^{\lambda\lambda}[\beta,\beta]}_{\text{withdrawn}}
+\underbrace{\sum_{\substack{y\in\AC_d(\beta)\\y\neq b}}\pi_\beta(b)\,G_i^{\lambda,\,\beta+y}}_{\text{moved out}} .
\end{equation}
Both sides equal $\pend_{\lambda\beta}$.
The block on $\beta$ emits mass at its addable cell $b$, and the block on $\lambda$ withdraws mass at the same cell, now removable.
For $i<N$, a scalar move carries mass $\pi_\beta(b)G_i^{\lambda,\beta+y}$ unchanged to $(\lambda+y,\beta+y)$ (\cref{flow:fig:node}).
At $i=N$ the flow stops, so the last sum records any mass left unused by the final block.

For a physical cell $b$, sum the arriving masses over the backgrounds,
\begin{equation}\label{flow:mu-def}
 \pend_i(b)\coloneqq \sum_{\substack{\beta\vdash_d i-1\\ b\in\AC_d(\beta)}}\pend_{\beta+b,\,\beta},
 \qquad
 \pend_1=\delta_{(1,1)} .
\end{equation}
At the formal cell $(d+1,1)$, $\pend_i((d+1,1))$ accumulates the residues $q_\beta(-d)/Q_\beta'(-d)$ from all earlier blocks on diagrams with $d$ rows.
This mass cannot be withdrawn and carries zero probability since $d+c_b=0$.
In the sums below we include the formal cell and write $\Energy_i$ for the sum of the block energies at level $i$.

\begin{proposition}[Conservation laws]\label{flow:prop:balance}
Consider a feasible family with $N=n+1$ levels, and let $1\leq i\leq n$.
\begin{enumerate}[label=(\alph*),leftmargin=*,itemsep=1pt,topsep=2pt]
\item \emph{Cell balance.}
For each cell $b$, only diagrams with $b$ as a corner contribute to the change
\begin{equation}\label{flow:cell-step}
\pend_{i+1}(b)-\pend_i(b)=\sum_{\substack{\beta\vdash_d i\\ b\in\AC(\beta)\cup\RC(\beta)}}\frac{q_\beta(c_b)}{Q_\beta'(c_b)} .
\end{equation}
\item \emph{Cauchy transform.}
The function $S_i(z)=\sum_b\pend_i(b)/(z-c_b)$ satisfies $S_1(z)=1/z$ and
\begin{equation}\label{flow:stieltjes}
S_{i+1}(z)-S_i(z)=\sum_{\beta\vdash_d i}\frac{q_\beta(z)}{Q_\beta(z)} .
\end{equation}
\item \emph{Moments.}
Let $M_j(i)\coloneqq \sum_b\pend_i(b)\,c_b^{\,j}$.
At every level $M_0(i)=1$, $M_1(i)=0$ and
\begin{equation}\label{flow:moments}
 M_2(i+1)-M_2(i)=\Energy_i,\qquad
 \Energy_i=0\ \Longrightarrow\ M_3(i+1)=M_3(i).
\end{equation}
\end{enumerate}
\end{proposition}

\begin{proof}
For fixed $b$, sum the arriving mass at level $i+1$ and subtract the departing mass at level $i$ in~\eqref{flow:scaled-edge}.
At $i=1$ the initial block $[1]$ withdraws the unit mass at $(1,1)$.
The scalar moves cancel, leaving~\eqref{flow:cell-step}, which holds at the formal cell by definition.
Each $Q_\beta$ has simple roots and $\deg q_\beta<\deg Q_\beta$, so partial fractions give~\eqref{flow:stieltjes}.
At infinity $S_i(z)=\sum_{j\geq0}M_j(i)z^{-j-1}$, and $q_\beta/Q_\beta$ starts with $\Energy(G_i^{\beta\beta})z^{-3}$.
For zero energy its order drops to $O(z^{-5})$ by \cref{flow:prop:block}(a), which also proves the last implication in~\eqref{flow:moments}.
\end{proof}

\subsection{From blocks to scalars}\label{flow:subsec:routing}

The scalars cancel in the cell balance~\eqref{flow:cell-step}.
For blocks on a chain of diagrams this balance is also sufficient, because suitable scalars always exist.
To find them, we move the mass of a single cell from one background to a larger one.
We write $G^{\lambda\mu}$ without its level, which is the number of cells of $\lambda$ and of $\mu$.

\begin{lemma}[Moving a cell]\label{flow:lem:routing}
Let $\eta\subseteq\gamma$ be diagrams with at most $d$ rows, and let the physical cell $b$ be addable to both.
Then $b$ is addable to every diagram between them.
For a path $\eta=\gamma_1\to\cdots\to\gamma_k=\gamma$ and $\pend\geq0$, the scalars
\begin{equation}\label{flow:route}
 G^{\gamma_j+b,\,\gamma_{j+1}}\coloneqq \frac{\pend}{\pi_{\gamma_j}(b)}\qquad(1\leq j<k)
\end{equation}
move the mass $\pend$ at $b$ from the background $\eta$ to the background $\gamma$.
\end{lemma}

\begin{proof}
The cell $b$ is not in $\gamma$, and its neighbours above and to the left are in $\eta$.
Thus $b$ is addable to every diagram between $\eta$ and $\gamma$.
On the edge $\gamma_j\to\gamma_j+b$, the scalar with index $j-1$ moves the mass $\pend$ in and the scalar with index $j$ moves it out, by~\eqref{flow:scaled-edge}.
\end{proof}

\begin{proposition}[Chain rule]\label{flow:cor:chain}
Take positive semidefinite blocks with $G_1^{\square,\square}=[1]$.
Suppose that the nonzero blocks at the levels $2,\ldots,N-1$ lie on a chain of diagrams, and that every final diagram contains this chain.
If the emitted mass equals the withdrawn mass at each physical cell $b\neq(1,1)$, then nonnegative scalars complete these blocks to a feasible family.
\end{proposition}

\begin{proof}
At each cell $b$, match the emitted mass with the withdrawn mass, and split the masses as needed.
Let the block on $\eta$ emit a mass at $b$ that the block on $\nu$ withdraws.
Then $\eta$ is $\square$ or an inner diagram, and $\nu$ is an inner diagram or a final diagram.
Every nonempty diagram contains $\square$, so $\eta$ and $\nu$ are comparable.
Since $b\notin\eta$ and $b\in\nu$, we get
\begin{equation}\label{flow:nested}
 \eta\subseteq\nu-b .
\end{equation}
By \cref{flow:lem:routing}, scalars move this mass from the background $\eta$ to the background $\nu-b$.
The sums of these scalars over all matched masses satisfy~\eqref{flow:scaled-edge} on every edge.
\end{proof}

The proof uses the chain only to obtain~\eqref{flow:nested}.
The conclusion thus holds whenever we can match the masses such that~\eqref{flow:nested} holds for every matched pair.
If a single path visits all blocks, one choice of scalars has a closed form.

\begin{corollary}[Path rule]\label{flow:cor:path}
Under the hypotheses of \cref{flow:cor:chain}, suppose a single path visits every nonzero block.
At a step $\eta\to\eta+y$, let $\pend(b)$ be the initial mass $\delta_{(1,1)}(b)$ plus the changes~\eqref{flow:cell-step} through $\eta$.
For every physical $b\ne y$ with $\pend(b)>0$, put
\begin{equation}\label{flow:path-rule}
 \gamma\coloneqq \eta\setminus\{b\},\qquad G^{\gamma+b,\,\gamma+y}\coloneqq \frac{\pend(b)}{\pi_\gamma(b)} .
\end{equation}
These scalars, with all others zero, complete the family.
\end{corollary}

\begin{proof}
Match the masses as in the proof of \cref{flow:cor:chain}, and consider a mass at $b$ that is emitted on $\eta_0$ and withdrawn on $\nu$.
The cell $b$ is removable from $\nu$ and hence from every smaller diagram of the path that contains it.
Delete $b$ from the diagrams of the path between $\eta_0$ and $\nu$.
The step that adds $b$ becomes trivial, and the other steps form a path from $\eta_0$ to $\nu-b$.
\Cref{flow:lem:routing} moves the mass along this path, and at the step $\eta\to\eta+y$ its background is $\eta\setminus\{b\}$.
All masses at $b$ that are in transit at this step sum to $\pend(b)$, which gives the scalar in~\eqref{flow:path-rule}.
The path adds the cell $y$ only once, so different steps have different scalars.
\end{proof}

\subsection{Optimal final blocks}\label{flow:subsec:final}

The fidelity of a feasible family is $\Energy_N/d^2$, where $\Energy_N$ is the sum of all entries of the final blocks.
We compare $\Energy_N$ with $N$ and with $d^2$, and we find the final blocks for equality.
On an edge $\beta\to\lambda=\beta+b$ into the final level, we can express the bound~\eqref{fid:cs} in terms of the mass $\pend_{\lambda\beta}$ as
\begin{equation}\label{lb:mass-and-c1}
 G_N^{\lambda\lambda}[\beta,\beta]\leq\frac{p_{\beta\lambda}}{w^+_{\beta\to\lambda}}
 =\frac{\pend_{\lambda\beta}}{\pi_\beta(b)}
 =N\tau_\lambda(b)\,\pend_{\lambda\beta},
\end{equation}
where $\tau_\lambda(b)=d_{\lambda-b}/d_\lambda$.

\begin{proposition}[Equality in the linear bound]\label{fid:prop:linear}
Every feasible family satisfies $\Energy_N\leq N$.
Equality holds exactly when the final scalars and the formal mass vanish and
\begin{equation}\label{fid:final-blocks}
 G_N^{\lambda\lambda}[\lambda-b,\lambda-b']
 =N\alpha_\lambda\,\tau_\lambda(b)\,\tau_\lambda(b')\qquad(b,b'\in\RC(\lambda))
\end{equation}
for a probability distribution $\alpha$ on the diagrams $\lambda\vdash_dN$.
In this case the block on $\lambda$ withdraws mass $\alpha_\lambda\tau_\lambda(b)$ at $b$, and $\sum_\lambda\alpha_\lambda C(\lambda)=0$.
\end{proposition}

\begin{proof}
Since $\sum_b\tau_\lambda(b)=1$, the bound~\eqref{lb:weighted} and Cauchy--Schwarz give
\begin{equation}\label{fid:linear-bound}
 \Energy(G_N^{\lambda\lambda})
 \leq N\Bigl(\sum_{b\in\RC(\lambda)}\sqrt{\tau_\lambda(b)\,\pend_{\lambda,\,\lambda-b}}\Bigr)^2
 \leq N\sum_{b\in\RC(\lambda)}\pend_{\lambda,\,\lambda-b} .
\end{equation}
The sum over $\lambda$ gives $\Energy_N\leq N\bigl(1-\pend_N((d+1,1))\bigr)\leq N$.
Equality requires zero formal mass and $\pend_{\lambda,\,\lambda-b}=\alpha_\lambda\tau_\lambda(b)$ with $\alpha_\lambda\coloneqq \sum_b\pend_{\lambda,\,\lambda-b}$.
The equality conditions of~\eqref{lb:weighted} then give~\eqref{fid:final-blocks} and zero final scalars.
Conversely, the entries of~\eqref{fid:final-blocks} sum to $N$ over all $\lambda$.
By~\eqref{fid:cotransition} the final masses have mean content $\sum_\lambda\alpha_\lambda\,2C(\lambda)/N$, and this mean is zero by~\eqref{flow:conversion}.
\end{proof}

Let $\omega_\lambda\coloneqq \sum_{\beta\in\lambda-\square}p_{\beta\lambda}$ be the probability of reaching the final diagram $\lambda$.

\begin{lemma}[Final blocks for exact inversion]\label{lb:lem:final}
If $\Energy_N=d^2$, all final scalars vanish and $\omega$ is supported on diagrams with $d$ rows.
The final blocks and the masses they withdraw at $b$ are
\begin{align}
 G_N^{\lambda\lambda}[\beta,\beta']&=\omega_\lambda\,\frac{s(\beta)s(\beta')}{s(\lambda)^2},\label{lb:final-block}\\
 \pi_{\lambda-b}(b)\,G_N^{\lambda\lambda}[\lambda-b,\lambda-b]
 &=\frac{\omega_\lambda\,s(\lambda-b)}{(d+c_b)\,s(\lambda)}
 =\frac{N\omega_\lambda\,\tau_\lambda(b)}{(d+c_b)^2}.\label{lb:final-measure}
\end{align}
Conversely, the blocks~\eqref{lb:final-block} for a probability distribution $\omega$ on these diagrams give $\Energy_N=d^2$.
\end{lemma}

\begin{proof}
Equality in~\eqref{lb:weighted} with the parent law~\eqref{prob:perfect} gives~\eqref{lb:final-block} and forces all final scalars to vanish.
The weights~\eqref{flow:weight-weyl} give~\eqref{lb:final-measure}.
By \cref{lb:lem:moments}, the entries of~\eqref{lb:final-block} sum to $\omega_\lambda d^2$, which proves the converse.
\end{proof}

\section{Circuit construction}\label{circ:sec}

Given a feasible family $G_i^{\lambda\mu}$ for~\eqref{eq:edge}, we construct the $N=n+1$ gates of the $n$-query circuit~\eqref{sdp:circuit}.
Each edge constraint equates two squared norms.
A controlled gate maps one vector to the other between two Clebsch--Gordan transforms~\cite[Fig.~4(b)]{GYMO2025sequential}.
We then read the probability flow from the control wires, identify the final memory of an exact inverter and count the ancilla qubits.

\subsection{Registers and gates}\label{circ:subsec:gates}

Choose real vectors of dimension $r_i^{\lambda\mu}\coloneqq \operatorname{rank}G_i^{\lambda\mu}$ with $\braket{g_i^{\lambda\mu;\beta}}{g_i^{\lambda\mu;\beta'}}=G_i^{\lambda\mu}[\beta,\beta']$ and $\ket{g_1^{\square,\square;\varnothing}}\coloneqq \ket1$.
After $W_i$ we use the memory encoding
\[
 \bigoplus_{\lambda,\mu\vdash_d i}\mathcal{W}_\lambda\otimes\overline{\mathcal{W}_\mu}\otimes\CC^{r_i^{\lambda\mu}}
 \ \lhook\joinrel\longrightarrow\ \mathcal M_i,\qquad
 \ket{\lambda,p}\ket{\mu,q}\ket k\longmapsto
 \ket q_{\reg Q}\ket\mu_{\reg R}\ket k_{\reg K}\ket\lambda_{\reg L}\ket p_{\reg P}.
\]
Each of $\reg L,\reg R$ has one basis state per diagram at level $i$, and $\reg P,\reg Q$ each have dimension $\max_{\lambda\vdash_d i}s(\lambda)$.
Register $\reg K$ has dimension $\max_{j\leq i,\lambda,\mu}r_j^{\lambda\mu}$, with each Gram vector padded by zeros.

Primes distinguish the memory registers after a gate from those before it.
Gate $W_1$ stores the input in $\reg P'$ and prepares a maximally entangled pair on $\reg Y_1,\reg Q'$,
\[
 W_1\ket x\coloneqq \frac1{\sqrt d}\sum_y\ket y_{\reg Y_1}\ket y_{\reg Q'}\ket{\square}_{\reg R'}\ket1_{\reg K'}\ket{\square}_{\reg L'}\ket x_{\reg P'} .
\]

\begin{figure}[htbp]
\centering
\input{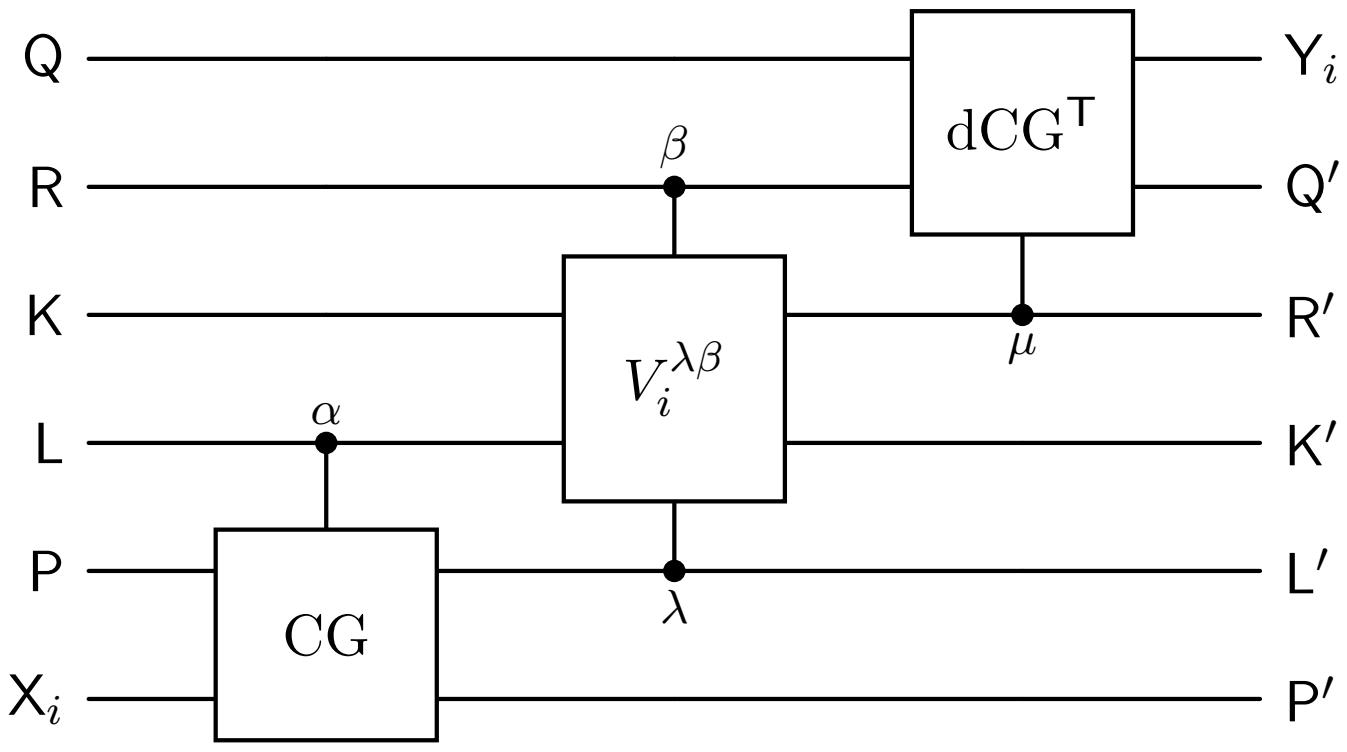}
\caption{Gate $W_i$ of \cref{sdp:fig:circuit} for $2\leq i\leq N$.
The top wire outputs $\reg Y_i$ and the five primed wires carry the memory $\reg M_i$.
The dots mark the controls $\alpha$ for $\CG$, $(\lambda,\beta)$ for $V_i$ and $\mu$ for $\dCG^{\mathsf T}$.
The pair $(\lambda,\beta)$ has distribution $p_{\beta\lambda}$ from \cref{flow:def} (\cref{circ:prop:readout}).}
\label{circ:fig:gate}
\end{figure}

For the later gates and each edge $\beta\to\lambda$ we use the swap coefficients~\eqref{gauge:diamond-coefficient} to define
\begin{equation}\label{circ:xi-zeta}
 \ket{\xi_{\lambda\beta}}\coloneqq \sum_{\substack{\alpha\in\lambda-\square\\\gamma\in(\alpha-\square)\cap(\beta-\square)}}
 S^{\alpha\beta}_{\lambda\gamma}\,\ket{g_{i-1}^{\alpha\beta;\gamma}}_{\reg K}\ket\alpha_{\reg L},
 \qquad
 \ket{\zeta_{\lambda\beta}}\coloneqq \sum_{\mu\in\beta+_d\square}\ket\mu_{\reg R'}\ket{g_i^{\lambda\mu;\beta}}_{\reg K'} .
\end{equation}
Their squared norms are the right and left sides, respectively, of the constraint on edge $\beta\to\lambda$ in~\eqref{eq:edge}.

The first operation within $W_i$ applies $\CG_\alpha$ and the last uses the dual Clebsch--Gordan transform.
For $\beta\in\mu-\square$, contracting the $\mathcal{W}_\square$ factor of $(\CG_\beta^\mu)^\dagger$ with the dual input and normalizing gives the block
\[
 \dCG_\mu^\beta\colon \mathcal{W}_\mu\otimes\overline{\mathcal{W}_\square}\to \mathcal{W}_\beta,\qquad
 \dCG_\mu^\beta(v;q,y)\coloneqq \sqrt{\frac{s(\beta)}{s(\mu)}}\,\CG_\beta^\mu(q;v,y).
\]
Here the coefficients are real by \cref{gauge:lem:real}.
The circuit in \cref{circ:fig:gate} uses the transpose, so the three gates act on the relevant subspaces by
\begin{align}
 \CG\ket\alpha_{\reg L}\ket{p_0}_{\reg P}\ket x_{\reg X_i}
 &\coloneqq \ket\alpha_{\reg L}\sum_{\lambda\in\alpha+_d\square}\sum_{p}\CG_\alpha^\lambda(p;p_0,x)\ket\lambda_{\reg L'}\ket p_{\reg P'},\label{circ:cg}\\*
 V_i\bigl(\ket\lambda_{\reg L'}\ket\beta_{\reg R}\otimes I\bigr)
 &\coloneqq \ket\lambda_{\reg L'}\ket\beta_{\reg R}\otimes V_i^{\lambda\beta},\qquad
 V_i^{\lambda\beta}\ket{\xi_{\lambda\beta}}=\ket{\zeta_{\lambda\beta}},\label{circ:v}\\*
 \dCG^{\mathsf T}\ket v_{\reg Q}\ket\beta_{\reg R}\ket\mu_{\reg R'}
 &\coloneqq \sum_{y,q}\dCG_\mu^\beta(v;q,y)\ket y_{\reg Y_i}\ket q_{\reg Q'}\ket\mu_{\reg R'}
 \qquad(\beta\in\mu-\square).\label{circ:dcg}
\end{align}
For a nonzero pair, complete the normalized vectors to orthonormal bases and map the first basis into the second.
The number of labels and the dimension of $\reg K$ never decrease, so this is possible.
A zero pair imposes no condition.
The factor $\sqrt{s(\beta)/s(\mu)}$ makes the columns of $\dCG^{\mathsf T}$ orthonormal by~\eqref{gauge:trace}.
On these subspaces the composite is
\begin{equation}\label{circ:gate}
 W_i\coloneqq \dCG^{\mathsf T}\,V_i\,\CG\qquad (2\leq i\leq N).
\end{equation}
The register $\reg Y_i$ feeds the next query for $i<N$ and carries the circuit output for $i=N$.

\subsection{Synthesis}\label{circ:subsec:synthesis}

Recall that $\Energy_N$ is the sum of all entries of the final blocks $G_N^{\lambda\lambda}$ and $X_{i-1}$ is the Gram matrix after $i-1$ queries in~\eqref{red:normalization}.

\begin{proposition}[Circuit synthesis]\label{circ:prop:synthesis}
For every feasible family of~\eqref{eq:edge}, the gates $W_1,\ldots,W_N$ form a sequential circuit with $f_U(W)=\Energy_N/d^2$ for every $U$.
After $W_i$ the encoded memory subspace has dimension $\sum_{\lambda,\mu}s(\lambda)s(\mu)r_i^{\lambda\mu}=\operatorname{rank}X_{i-1}$.
For the family of \cref{con:thm}, the register $\reg K$ has dimension at most two.
\end{proposition}

\begin{proof}
For $t\coloneqq i-1$ and the basis~\eqref{red:basis}, define $\widehat{\Psi}_t$ on the primed wires by
\begin{equation}\label{circ:factor}
 \sqrt{s(\mu)d_\beta}\,\widehat{\Psi}_t\ket{B_i^{\lambda\mu;\beta}(p,q)}
 \coloneqq \ket q_{\reg Q'}\ket\mu_{\reg R'}\ket{g_i^{\lambda\mu;\beta}}_{\reg K'}\ket\lambda_{\reg L'}\ket p_{\reg P'} .
\end{equation}
By~\eqref{red:normalization}, $\widehat{\Psi}_t^\dagger \widehat{\Psi}_t=X_t$, the range of $\widehat{\Psi}_t$ is the encoded span, and the congruence keeps the rank.
For the maps~\eqref{sdp:before-after}, $H_0=W_1$, and \cref{sdp:thm:gram,red:lem:program} reduce the claim to $W_iL_t=H_t$.

We evaluate both sides on the edge basis~\eqref{red:edge}.
In~\eqref{red:inclusion}, $\sqrt{d_\gamma/d_\beta}$ cancels $1/\sqrt{d_\gamma}$ in $\widehat{\Psi}_{t-1}$, and $\CG$ undoes each embedding by~\eqref{gauge:orthogonality}.
Expanding $H_t$ by~\eqref{red:extend} and~\eqref{circ:dcg} gives the second line,
\begin{equation}\label{circ:before-after}
\begin{aligned}
 \sqrt{s(\beta)d_\beta}\;\CG\,L_t\ket{E_t^{\lambda|\beta}(p,v)}&=\ket v_{\reg Q}\ket\beta_{\reg R}\ket{\xi_{\lambda\beta}}\ket\lambda_{\reg L'}\ket p_{\reg P'},\\
 \sqrt{s(\beta)d_\beta}\;H_t\ket{E_t^{\lambda|\beta}(p,v)}&=\dCG^{\mathsf T}\ket v_{\reg Q}\ket\beta_{\reg R}\ket{\zeta_{\lambda\beta}}\ket\lambda_{\reg L'}\ket p_{\reg P'} .
\end{aligned}
\end{equation}
The squared norms of $\ket{\xi_{\lambda\beta}}$ and $\ket{\zeta_{\lambda\beta}}$ are the right sides of~\eqref{red:in} and~\eqref{red:out}, respectively.
The controlled gate $V_i$ therefore replaces $\ket{\xi_{\lambda\beta}}$ by $\ket{\zeta_{\lambda\beta}}$ in the first line.
Applying $\dCG^{\mathsf T}$ then gives the second line, with outputs ordered as $\reg Y_i,\reg Q',\reg R',\reg K',\reg L',\reg P'$.
Hence $W_iL_t=H_t$ on the entire edge basis, proving~\eqref{sdp:gate}.
By~\eqref{sdp:kernel}, the inputs $(Z\otimes I)\Psi_{t-1}(Z)\ket\psi$ to $W_i$ span $\operatorname{ran}L_t$.

Adding a cell in the first row injects the old labels into the new ones and increases each factor $\ell_1-\ell_k$ in~\eqref{pre:dimensions}.
Thus all five memory dimensions are nondecreasing.
As $\dim\mathcal X_i=\dim\mathcal Y_i=d$, we can complete orthonormal bases to extend the composite isometry to $W_i$ on the whole input space.
This argument needs no extension of $\dCG^{\mathsf T}$ to invalid pairs of labels or padded data indices.
\Cref{con:thm} bounds the ranks by two for the exact family, so one qubit suffices for $\reg K$.
\end{proof}

For the exact inverter we can give these Gram vectors explicitly in the basis $\ket1,\ket2$ of $\reg K$.
A shell block with the polynomial $q_\eta(z)=A+Bz^2$ in~\eqref{con:matrix} and the block on $E$ with the numbers $t,u,\alpha$ in~\eqref{con:end} use
\[
\begin{aligned}
 \ket{g_{|\eta|}^{\eta\eta;\eta-a}}&\coloneqq \frac{\sqrt A\,\ket1+\sqrt B\,c_a\ket2}{P_\eta'(c_a)},\\
 \ket{g_{d^2}^{EE;E-a}}&\coloneqq \frac{c_a-d-1}{P_E'(c_a)}
 \bigl(\sqrt\alpha\,\ket1+\sqrt{1-t}\,(c_a-u)\ket2\bigr).
\end{aligned}
\]
The final block~\eqref{con:final} uses $\frac{s(\beta)}{s(\Lambda_-)}\ket1$ at the parent $\beta$, and a nonzero scalar $G_i^{\lambda\mu}$ uses $\sqrt{G_i^{\lambda\mu}}\ket1$.

\subsection{Reading the flow from the circuit}\label{circ:subsec:readout}

The flow of \cref{flow:def} assigns a probability $p_{\beta\lambda}$ to each edge $\beta\to\lambda$.
We now show that these are the outcome probabilities of a measurement in the circuit.

\begin{proposition}[Readout of the flow]\label{circ:prop:readout}
Choose one level $2\leq i\leq N$ and run the circuit without measurements up to that level.
Measure the controls $\reg L'$ and $\reg R$ just before $V_i$ in \cref{circ:fig:gate}.
For every $U$ and every input state, the outcome is $(\lambda,\beta)$ with probability $p_{\beta\lambda}$.
\end{proposition}

\begin{proof}
By linearity it suffices to take a pure input $\ket\psi$.
Put $t\coloneqq i-1$ and $\ket{v_t}\coloneqq \ket\psi\otimes\dket U^{\otimes t}$, so the state before $V_i$ is $\CG\,L_t\ket{v_t}$.
By~\eqref{red:extend} and~\eqref{red:query}, the coordinates of $\ket{v_t}$ in the basis~\eqref{red:edge} are
\[
 \braket{E_t^{\lambda|\beta}(p,v)}{v_t}
 =\sqrt{d_\beta}\,\bra p\CG_\beta^\lambda\bigl(\rho_\beta(U)\ket v\otimes\ket\psi\bigr) .
\]
Since $\rho_\beta(U)$ is unitary, their squared moduli sum over $p,v$ to $d_\beta\bra\psi K\ket\psi$ with $K\coloneqq \Tr_{\mathcal W_\beta}\bigl[(\CG_\beta^\lambda)^\dagger\CG_\beta^\lambda\bigr]$.
The operator $K$ on $\CC^d$ commutes with every unitary and has trace $s(\lambda)$, so $K=\frac{s(\lambda)}dI$.

By the first line of~\eqref{circ:before-after}, $\CG\,L_t$ writes the labels $\lambda,\beta$ on the two controls and multiplies these squared norms by $\|\ket{\xi_{\lambda\beta}}\|^2/(s(\beta)d_\beta)$.
The outcome $(\lambda,\beta)$ thus has probability
\[
 \frac{s(\lambda)}{d\,s(\beta)}\,\bigl\|\ket{\xi_{\lambda\beta}}\bigr\|^2=w^+_{\beta\to\lambda}\,\bigl\|\ket{\xi_{\lambda\beta}}\bigr\|^2=p_{\beta\lambda} .
\]
The last equality is the definition of $p_{\beta\lambda}$ in the proof of \cref{flow:thm:fidelity}, because $\|\ket{\xi_{\lambda\beta}}\|^2$ is the right side of the constraint on this edge.
\end{proof}

\subsection{The final memory of an exact inverter}\label{circ:subsec:memory}

An exact inverter leaves its memory in a pure state $\ket{m_U}$ that can depend on $U$.
For the circuit of a feasible family, the weights $\omega_\lambda$ of the final blocks in \cref{lb:lem:final} determine this state.

\begin{lemma}[Final memory]\label{end:lem:memory}
Let a feasible family with $N$ levels have $\Energy_N=d^2$ and the weights $\omega_\lambda$, and let $W$ be a circuit with its Gram matrices~\eqref{red:normalization}.
Then $W(U)\ket\psi=U^\dagger\ket\psi\otimes\ket{m_U}$, and in a fixed isometric encoding the final memory is
\begin{equation}\label{end:encoding}
 \ket{m_U}=\bigoplus_{\lambda\vdash_dN}\sqrt{\frac{\omega_\lambda}{s(\lambda)}}\,\dket{\rho_\lambda(U)} .
\end{equation}
In particular,
\begin{equation}\label{end:kernel}
\braket{m_U}{m_V}=\sum_{\lambda\vdash_dN}\frac{\omega_\lambda}{s(\lambda)}\,\Tr \rho_\lambda(U^\dagger V)\qquad(U,V\in\U(d)).
\end{equation}
\end{lemma}

\begin{proof}
Since $f_U(W)=1$, every Kraus operator is a multiple of $U^\dagger$ by~\eqref{sdp:fidelity}.
Thus the output factors as claimed, and the calculation before~\eqref{sdp:score} gives $d\ket{m_U}=\widehat{\Psi}_n\ket{\omega_n(U)}$.
By polar decomposition, the choice of factor $\widehat{\Psi}_n$ of $X_n$ affects the memory only up to a fixed isometry.
We use the factor~\eqref{circ:factor}, where the final blocks~\eqref{lb:final-block} have the Gram vectors $\sqrt{\omega_\lambda}\,\frac{s(\beta)}{s(\lambda)}\ket1$.
With the expansion~\eqref{red:payoff} of $\ket{\omega_n(U)}$, the factors $\sqrt{d_\beta}$ cancel, and the summand $\lambda$ of $\widehat{\Psi}_n\ket{\omega_n(U)}$ is
\[
 \sum_{\beta\in\lambda-\square}\frac{s(\beta)}{s(\lambda)}\,\sqrt{\frac{\omega_\lambda}{s(\lambda)}}\,\dket{\rho_\lambda(U)}
 =d\,\sqrt{\frac{\omega_\lambda}{s(\lambda)}}\,\dket{\rho_\lambda(U)}
\]
by \cref{lb:lem:moments}.
This is~\eqref{end:encoding}, and taking inner products gives~\eqref{end:kernel}.
\end{proof}

A measurement of the label $\lambda$ in~\eqref{end:encoding} gives $\lambda$ with probability $\omega_\lambda$ and leaves the normalized Choi state of $\rho_\lambda(U)$.
Without this measurement the labels stay in superposition.

\begin{proposition}[Cost of resetting the memory]\label{circ:prop:reset}
Let $w\coloneqq \max\{\lambda_1:\omega_\lambda>0\}$ be the length of the longest first row in~\eqref{end:encoding}.
Resetting this memory and all auxiliary registers to a fixed pure state up to phase requires exactly $dw-N$ further forward queries.
\end{proposition}

\begin{proof}
Every occupied diagram fits in the rectangle $(w^d)$.
Choose a path from each such $\lambda$ to this rectangle by adding $r\coloneqq dw-N$ cells.
The rectangle carries the one-dimensional representation $\det^w$.
Following the path backwards with the adjoints of the Pieri blocks~\eqref{pre:pieri} gives a unit vector $\ket{\chi_\lambda}\in\mathcal W_\lambda\otimes(\CC^d)^{\otimes r}$ satisfying
\[
 \bigl(\rho_\lambda(U)\otimes U^{\otimes r}\bigr)\ket{\chi_\lambda}
 =\det(U)^w\ket{\chi_\lambda}.
\]
Its first marginal commutes with $\rho_\lambda(U)$ for every $U$, so it is $I/s(\lambda)$ by Schur's lemma.
By the Schmidt decomposition, a fixed isometry on the reference maps $\dket I/\sqrt{s(\lambda)}$ to $\ket{\chi_\lambda}$ up to a swap of the factors.
The same isometry and swap take $\dket{\rho_\lambda(U)}/\sqrt{s(\lambda)}$ to $(\rho_\lambda(U)\otimes I)\ket{\chi_\lambda}$.
Apply these isometries coherently controlled by $\lambda$ and query $U$ on each of the $r$ new registers.
All branches acquire the same phase $\det(U)^w$, so a fixed unitary can undo the preparation of $\bigoplus_\lambda\sqrt{\omega_\lambda}\ket{\chi_\lambda}$, including the label.

Conversely, suppose an $r$-query isometry $D(U)$ resets the memory.
For $U=\diag(z_1,\ldots,z_d)$ with $|z_j|=1$, write $D(U)\ket{m_U}=p(z)\ket0$.
By~\eqref{pre:schur-weyl}, the entries of $\rho_\lambda(U)$ are homogeneous of degree $N$ in $z$, so $p$ is homogeneous of degree $N+r$ and $|p(z)|=1$.
Choose an occupied $\lambda$ with $\lambda_1=w$.
The highest weight vector gives the matrix element $z^\lambda\coloneqq \prod_j z_j^{\lambda_j}$ of $\rho_\lambda(U)$.
Acting on this vector by $\rho_\lambda(P)$ for permutation matrices $P$ gives all permutations $z^{\pi\lambda}$ of that weight.
Thus each $z^{\pi\lambda}$ is a fixed linear functional of $\ket{m_U}$.
Now $D(U)^\dagger\ket0=\overline{p(z)}\ket{m_U}$ contains only nonpositive powers of each $z_j$, since every adjoint query acts by $U^\dagger$.
The same holds for $\overline{p(z)}z^{\pi\lambda}$.
Every monomial $z^\alpha$ of $p$ must therefore satisfy $\alpha_j\geq(\pi\lambda)_j$ for all $j$ and $\pi$.
It follows that $\alpha_j\geq w$ for every $j$, whence $N+r=\sum_j\alpha_j\geq dw$.
\end{proof}

\Needspace{10\baselineskip}
\subsection{Ancilla qubits}\label{circ:subsec:ancillas}

The square construction uses $\Theta(d^2)$ ancilla qubits.
The single qubit in \cref{circ:prop:synthesis} stores only $\reg K$.
Most of the memory holds the representation indices in $\reg P$ and $\reg Q$.
We allow arbitrary known unitaries and exclude the single $d$-dimensional wire used for input, queries and output.

\paragraph{Joint encoding.}
For fixed Gram matrices, the minimum number of ancilla qubits is
\begin{equation}\label{circ:ancillas}
 \left\lceil\log_2\max_{1\leq i\leq N}\operatorname{rank}X_{i-1}\right\rceil,
 \qquad
 \operatorname{rank}X_{i-1}
 =\sum_{\lambda,\mu\vdash_d i}s(\lambda)s(\mu)\,r_i^{\lambda\mu}.
\end{equation}
Indeed, $\widehat{\Psi}_{i-1}$ in~\eqref{sdp:coefficient} takes values in $\mathcal M_i$ and has rank $\operatorname{rank}X_{i-1}$.
Conversely, encode the direct sums of \cref{circ:subsec:gates} in a single register of the stated size.
At each step the isometry on the reached subspace extends to a unitary on this register and the query wire.
For $d=2,3,4$ the peak ranks in \cref{lb:prop:qubit,app:examples} are $6,225,22\,455$, giving $3,8,15$ ancilla qubits, respectively.
Other inverters may use less memory.

\paragraph{Separate registers.}
The five padded registers of \cref{circ:fig:gate} use
\[
 2\left\lceil\log_2\bigl|\{\lambda:\lambda\vdash_d N\}\bigr|\right\rceil
 +2\left\lceil\log_2\max_{\lambda\vdash_d N}s(\lambda)\right\rceil+1
\]
qubits for \cref{con:thm}, counting the two labels, the two representation indices and $\reg K$, respectively.
The two labels require only $O(d\log d)$ qubits since each has at most $(N+1)^d$ values.
The two representation indices require $O(d^2)$ qubits since the decomposition preceding~\eqref{red:unique} gives $\sum_{\lambda\vdash_d N}s(\lambda)^2=\dim\mathcal Q_N=\binom{N+d^2-1}N$ and $N=d^2+2$.

\paragraph{Scaling for the square construction.}
Although the final memory has dimension only $\binom d2^2$ by~\eqref{con:final} and~\eqref{end:encoding}, the peak qubit count~\eqref{circ:ancillas} for \cref{con:thm} is
\begin{equation}\label{circ:square-memory}
 2\max_{1\leq k\leq d}\log_2 s(\Sq_k)+O(d\log d)
 =c_{\mathrm{mem}}d^2+O(d\log d),\qquad c_{\mathrm{mem}}\simeq 0.617933 .
\end{equation}
Each diagram on the path through the shells~\eqref{con:diagrams} differs from a square by $O(d)$ cells, and the path rule~\eqref{flow:path-rule} moves at most one cell off this path.
Adding or removing a cell changes the dimension by at most a factor $d$ by~\eqref{prob:weights} and~\eqref{lb:cs}.
There are only $O(d^2)$ nonzero terms in~\eqref{circ:ancillas}, each with $r_i^{\lambda\mu}\leq2$.
Conversely, each $\kappa_k=\Sq_k-(k,k)$ for $2\leq k<d$ carries a nonzero block by~\eqref{con:shell}, so some rank is at least $s(\kappa_k)^2\geq s(\Sq_k)^2/d^2$.
This proves the first estimate since $s(\Sq_1)=d$ and $s(\Sq_d)=1$.

The Weyl dimension formula~\eqref{pre:dimensions} and the estimate $\sum_{r=0}^{m-1}\ln(r!)=\tfrac12m^2\ln m-\tfrac34m^2+O(m\ln(m+1))$ from Stirling's formula give, uniformly in $k$,
\[
 s(\Sq_k)=\prod_{r=0}^{k-1}\frac{(d+r)!\,r!}{(d-k+r)!\,(k+r)!},
 \qquad 2\log_2 s(\Sq_k)=d^2 g(k/d)+O(d\log d),
\]
where, with $0\log_2 0\coloneqq0$,
\[
 g(x)\coloneqq (1+x)^2\log_2(1+x)+(1-x)^2\log_2(1-x)-2x^2\log_2(4x).
\]
Since $g'$ is bounded, replacing the grid maximum by $c_{\mathrm{mem}}\coloneqq\max_{0\leq x\leq1}g(x)$ changes the estimate by $O(d)$ qubits.
As $g'(0)=0$, $g'(1)<0$ and $g''(x)=2\log_2((1-x^2)/(16x^2))$ changes sign once, the unique maximum occurs at the interior zero $x\simeq0.629869$ of $g'$.

\paragraph{Clean reset.}
The reset in \cref{con:prop:clean} fits in the same register even after the output is released.
For $d=2$ it acts on two qubits.
For $d\geq3$, after $j$ of the $d$ factors in~\eqref{end:exterior-memory} have received $U$, the state lies in $\bigwedge^j\CC^d\otimes\bigwedge^{d-j}\CC^d$.
For $2\leq j<d$, split one qudit from the second factor, query it and absorb it into the first.
Including this query wire, the required dimension is at most
\[
 2^{\lceil\log_2 d\rceil}\binom dj\binom d{j+1}
 \leq k^2\binom dk^2\leq s(\kappa_k)^2,
 \qquad k\coloneqq\lceil d/2\rceil .
\]
Here $2^{\lceil\log_2 d\rceil}\leq k^2$, and the $k\binom dk$ distinct permutations of the highest weight $\kappa_k=(k^{k-1},k-1,0^{d-k})$ all occur in $\mathcal W_{\kappa_k}$.
The block on $\kappa_k$ already requires this much memory during inversion.

\section{Why \texorpdfstring{$d^2$}{d squared} queries suffice only for qubits}\label{lb:sec}

For $d\geq3$ this appendix proves the two strict bounds of \cref{intro:sec}.
Exact inversion needs more than $d^2$ queries, and the linear fidelity bound is not attained with $d^2-2$ queries.
Both statements have the same reason.
With two queries left, a perfect $d^2$-query flow needs half of the mass at each of $(d-1,d)$ and $(d,d-1)$.
The budget~\eqref{lb:budget} and \cref{flow:three} allow only the original pair $(1,2)$ and $(2,1)$.

Let $\ell\coloneqq d^2-1$ and $\Sq_d\coloneqq (d^d)$.
Removing $f\coloneqq (d,d)$ from the square gives $\kappa_d$.
Adding $e\coloneqq (1,d+1)$ to $\kappa_d$ or to $\Sq_d$ gives $E$ or $\Omega$, respectively.
Recall that $\Energy_N$ is $d^2$ times the fidelity for $N=n+1$ levels, and that $C(\lambda)=\sum_{b\in\lambda}c_b$ is the total content.
A final diagram is a diagram with a nonzero final block.

\begin{lemma}[Forced final diagrams]\label{lb:lem:forced}
Let $d\geq2$, and consider a feasible family with $N$ levels.
\begin{enumerate}[label=(\alph*),leftmargin=*,itemsep=1pt,topsep=2pt]
\item If $N=\ell$ and $\Energy_N=\ell$, the only final diagram is $\kappa_d$.
\item If $N=\ell+2$ and $\Energy_N=d^2$, the only final diagram is $\Omega$.
\end{enumerate}
\end{lemma}

\begin{proof}
In~(a), the mean of $C(\lambda)$ under the weights $\alpha_\lambda$ of the final diagrams is zero by \cref{fid:prop:linear}.
In~(b), the budget~\eqref{lb:budget} is zero.
By \cref{prob:drift}, every step after the first preserves the mean $\mu_i$ and the second moment $\nu_i$ of the pending content under the edge probabilities.
Thus $\mu_N=1/d$ and $\nu_N=1$.
We average the second parent moment of \cref{lb:lem:moments} with the final probabilities $\omega_\lambda$ and get
\begin{equation}\label{lb:third-moment}
 1=\nu_N=\sum_\lambda\omega_\lambda\left(\frac{2C(\lambda)}d+d^2-N\right),
 \qquad\text{hence}\qquad \sum_\lambda\omega_\lambda C(\lambda)=d .
\end{equation}

Both means are the smallest possible values of $C(\lambda)$.
Indeed, pad the diagram to $d$ rows with zeros, and suppose that its longest and shortest rows differ by at least two.
Move a cell from the lowest row of maximal length to the highest row of minimal length.
The result is a Young diagram, and the content of the cell strictly decreases, since it moves down and to the left.
The unique minimizer therefore has row lengths differing by at most one.
At the two sizes these diagrams are $\kappa_d$ and $\Omega$, with total contents $0$ and $d$ since $C(\Sq_d)=0$.
Hence each distribution is concentrated on its minimizer.
\end{proof}

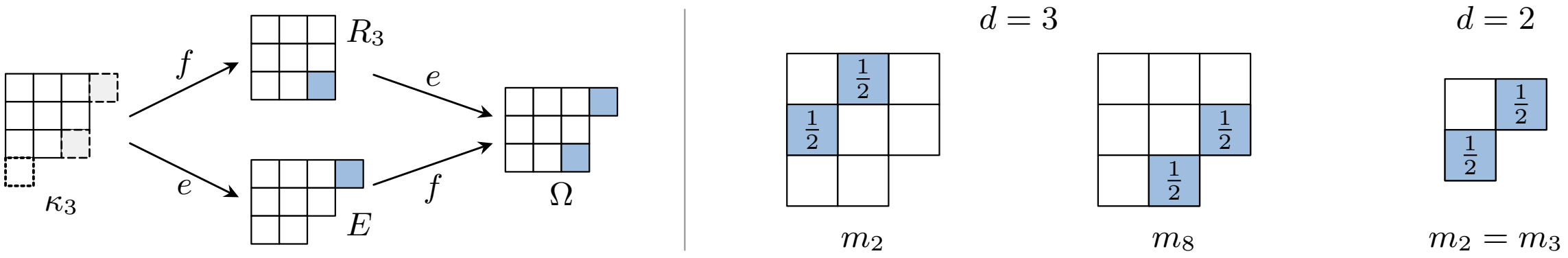
\begin{figure}[htbp]
\centering
\begin{tikzpicture}[inv figure,x=1cm,y=1cm]
  \begin{scope}[shift={(-.27,.54)},x=.27cm,y=.27cm]
    \InvDiagram{3,3,2}
    \InvCell{inv open}{1}{4}{}
    \InvCell{inv open}{3}{3}{}
    \InvCell{inv formal}{4}{1}{}
    \node[inv label,below] at (2,-4.15) {$\kappa_3$};
  \end{scope}
  \begin{scope}[shift={(2.10,1.10)},x=.27cm,y=.27cm]
    \InvDiagram{3,3,2}
    \InvCell{inv marked}{3}{3}{}
    \node[inv label,right] at (3.15,-.6) {$\Sq_3$};
  \end{scope}
  \begin{scope}[shift={(2.10,-.29)},x=.27cm,y=.27cm]
    \InvDiagram{3,3,2}
    \InvCell{inv marked}{1}{4}{}
    \node[inv label,right] at (3.15,-2.30) {$E$};
  \end{scope}
  \begin{scope}[shift={(4.55,.405)},x=.27cm,y=.27cm]
    \InvDiagram{3,3,2}
    \InvCell{inv marked}{3}{3}{}
    \InvCell{inv marked}{1}{4}{}
    \node[inv label,below] at (2,-3.15) {$\Omega$};
  \end{scope}
  \draw[inv arrow] (.93,.13) -- node[inv label,above=1pt] {$f$} (1.98,.65);
  \draw[inv arrow] (.93,-.13) -- node[inv label,below=1pt] {$e$} (1.98,-.65);
  \draw[inv arrow] (3.28,.53) -- node[inv label,above=1pt] {$e$} (4.43,.13);
  \draw[inv arrow] (3.28,-.53) -- node[inv label,below=1pt] {$f$} (4.43,-.13);
  \draw[invGrid,line width=.42pt] (6.28,1.16) -- (6.28,-1.16);
  \node[inv label] at (9.50,1.08) {$d=3$};
  \node[inv label] at (14.1,1.08) {$d=2$};
  \foreach \x/\r/\c/\lab in {8/1/2/{\pend_2},11/2/3/{\pend_8}}{
    \begin{scope}[shift={(\x-.735,.735)},x=.49cm,y=.49cm]
      \InvDiagram{3,3,2}
      \InvCell{inv marked}{\r}{\c}{$\frac12$}
      \InvCell{inv marked}{\c}{\r}{$\frac12$}
    \end{scope}
    \node[inv label] at (\x,-1.08) {$\lab$};
  }
  \begin{scope}[shift={(13.61,.49)},x=.49cm,y=.49cm]
    \InvDiagram{2,1}
    \InvCell{inv marked}{1}{2}{$\frac12$}
    \InvCell{inv marked}{2}{1}{$\frac12$}
  \end{scope}
  \node[inv label] at (14.10,-1.08) {$\pend_2=\pend_3$};
\end{tikzpicture}%
\caption{The last two steps for qutrits (left).
Mass moves between opposite edges with the same label, $f=(3,3)$ or $e=(1,4)$.
The formal cell (dotted) retains its mass.
The grids on the right compare the initial split with the split required at $\kappa_d$.
The contents agree in both cases, but the cells coincide only for $d=2$.}
\label{lb:fig:obstruction}
\end{figure}

We now trace the masses on $\Omega$ back two levels and compare them with the masses required on $\kappa_d$.
The two requirements coincide, and one sign in the block on $\kappa_d$ decides between the two continuations.

\begin{proposition}[Two-query reduction]\label{lb:prop:sign}
For $d\geq2$,
\begin{equation}\label{lb:equivalence}
 \Fopt_{d^2,d}=1\quad\Longleftrightarrow\quad
 \Fopt_{d^2-2,d}=\frac{d^2-1}{d^2}.
\end{equation}
Either equality requires mass $1/2$ on each of the two edges entering $\kappa_d$ at level $\ell=d^2-1$.
Given this split, we can align the two Gram vectors at $\kappa_d$ and stop at level $\ell$ to attain the linear bound.
If we reverse the signs of the two off-diagonal entries instead, two more queries suffice for exact inversion.
\end{proposition}

\begin{proof}
At $N=\ell$, equality forces the diagram $\kappa_d$ by \cref{lb:lem:forced}(a).
Its two removable cells are transposes, so a random standard tableau ends at each of them with probability $1/2$.
By \cref{fid:prop:linear} this is exactly the required split.

For the longer flow, $N=\ell+2$ and perfect fidelity forces $\Omega$ by \cref{lb:lem:forced}(b).
Its two parents $\Sq_d$ and $E$ have Weyl dimensions $1$ and $\ell$, and $s(\Omega)=d$.
By~\eqref{lb:final-measure} the final masses, including the remainder at the formal cell, are
\begin{equation}\label{lb:backwards}
 \pend_N(f)=\frac{\ell}{d^2},\qquad
 \pend_N(e)=\pend_N((d+1,1))=\frac{1}{2d^2}.
\end{equation}
For qutrits the three masses are $8/9$ at $(3,3)$ and $1/18$ at each of $(1,4)$ and $(4,1)$.

Consider the last level with a nonzero inner block, which exists because $f$ receives mass.
Every nonzero block at that level has zero energy by~\eqref{lb:budget} and hence at least three outputs by \cref{flow:three}.
All its outputs survive to the end, so they must be precisely the three cells in~\eqref{lb:backwards}.
Only $\kappa_d$ can add both $e$ and $f$.
Indeed, the cell $e$ requires a first row of length $d$.
The cell $f$ requires $d-1$ rows of length at least $d$ and a last row of length $d-1$.

The block on $\kappa_d$ has order two and zero energy, so its polynomial is a constant $q$ by \cref{flow:prop:block}(a).
No earlier block can emit mass at $f$, since $\kappa_d$ is the smallest diagram to which $f$ is addable.
With $Q_{\kappa_d}(z)=z(z^2-1)(z^2-d^2)$, this block emits $q/Q_{\kappa_d}'(0)=q/d^2$ at $f$, and~\eqref{lb:backwards} gives $q=\ell$.
It thus withdraws the mass $\ell/(2(d^2-1))=\frac12$ at each of its two removable cells.
This is the whole mass, so the flow delivers $\frac12$ to each of the two edges entering $\kappa_d$.

Given this split, the block on $\kappa_d$ can either finish the shorter circuit or continue the longer one.
In order of contents $1,-1$ these choices are
\begin{equation}\label{lb:sign}
 G_\pm\coloneqq \frac{\ell}{4}\begin{pmatrix}1&\pm1\\\pm1&1\end{pmatrix}.
\end{equation}
The diagonals are fixed by~\eqref{lb:mass-and-c1}.
Aligning the Gram vectors gives $G_+$ of energy $\ell$.
Reversing one gives $G_-$ of energy zero and constant polynomial $\ell$.
The residues of $\ell/Q_{\kappa_d}$ then give exactly~\eqref{lb:backwards}.
The two scalar moves in \cref{lb:fig:obstruction} carry the mass at $f$ along $(\kappa_d\to\Sq_d)\leadsto(E\to\Omega)$ and the mass at $e$ along $(\kappa_d\to E)\leadsto(\Sq_d\to\Omega)$.
Finish with the block~\eqref{lb:final-block}.
The only additional nonzero entries, with parents ordered as $(\Sq_d,E)$, are
\begin{equation}\label{lb:extension}
 G_{d^2}^{\Sq_d,E}=\ell,\qquad G_{d^2}^{E,\Sq_d}=1/\ell,\qquad
 G_{d^2+1}^{\Omega\Omega}=\frac1{d^2}\begin{pmatrix}1&\ell\\\ell&\ell^2\end{pmatrix}.
\end{equation}
The scalar values follow by dividing the masses at $f,e$ by $\pi_{\kappa_d}(f)=1/d^2$ and $\pi_{\kappa_d}(e)=\ell/(2d^2)$, respectively.
Both continuations leave the masses on all earlier edges unchanged.
\end{proof}

\begin{corollary}[The two strict bounds]\label{lb:prop:impossible}
For $d\geq3$, no flow with $n\leq d^2$ achieves fidelity one, and $\Fopt_{d^2-2,d}<(d^2-1)/d^2$.
\end{corollary}

\begin{proof}
For $n=0$ the score is $1/d^2$, and the first query rules out $1\leq n<d^2$ by~\eqref{lb:budget}.
At $n=d^2$ every inner block has zero energy by~\eqref{lb:budget}.
By \cref{lb:prop:sign} we need mass $1/2$ at each of $(d-1,d)$ and $(d,d-1)$ at level $\ell$.
By \cref{flow:three} the only possible two-cell distribution there is the initial one on $(1,2)$ and $(2,1)$.
The pairs differ for $d\geq3$.
The second claim follows from~\eqref{lb:equivalence} and \cref{fid:prop:linear}.
\end{proof}

\begin{proposition}[Four queries for a qubit]\label{lb:prop:qubit}
For $d=2$, four queries suffice for exact inversion.
\end{proposition}

\begin{proof}
Here $\kappa_2=(2,1)$, so the two required cells are exactly $(1,2)$ and $(2,1)$.
Start with $[1]$, take $G_2^{(2),(1,1)}=G_2^{(1,1),(2)}=1$ and use $G_+$ on $(2,1)$, with all other entries zero.
The scalars move the two masses of $1/2$ to the required parents, so $\Energy_3=3$.
Changing to $G_-$ and appending~\eqref{lb:extension} with $\ell=3$ gives $\Energy_5=4$, recovering the query count of~\cite{YSM2023qubit}.
\end{proof}

\section{The Gram matrices in dimensions three and four}\label{app:examples}

\begin{figure}[htbp]
\centering
\input{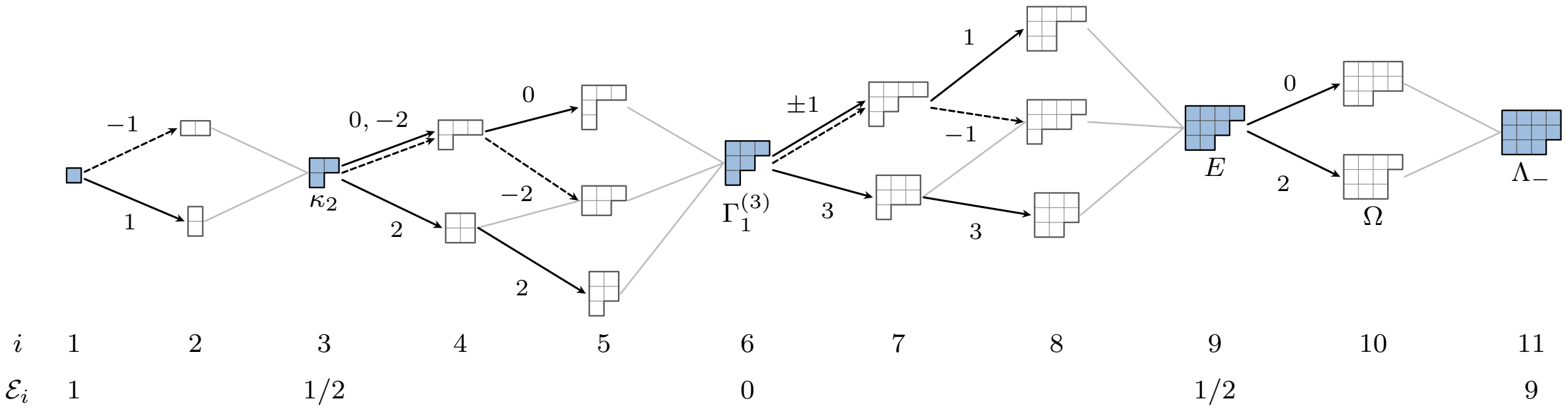}
\caption{The ten-query circuit for $d=3$ in the Bratteli diagram.
Shading marks the nonzero blocks and the row below $i$ gives the level energies $\Energy_i$.
An arrow $\beta\to\mu$ labelled $c_b$ represents the scalar $G^{\beta+b,\mu}$ moving the mass of $b$.
The two arrows labelled $0$ from level $3$ to level $5$ give the moves in \cref{flow:fig:node}.}
\label{ex:fig:three}
\end{figure}

For a block on $\eta$ we order the parents $\eta-a$ by the row of the removed cell $a$, from top to bottom.
\Cref{ex:fig:three,ex:fig:routing} show the diagrams used by the construction.
Pale lines carry no scalar, and dashed arrows indicate negative content.
We write $\Gamma_1^{(K)}$ for the last diagram of shell $K$.

\begin{example}[Ten queries for $d=3$]\label{ex:three}
Let $d=3$, so $N=11$, $E=(4,3,2)$ and $\Lambda_-=(4,4,3)$.
Here $t=\frac12$, $q_{\kappa_2}=\frac12(z^2+5)$, $q_{\Gamma_1}=\frac{45}2$ and $q_E=\frac12(z-4)^2(z^2-2z+6)$.
The blocks of \cref{con:thm} are $G_1^{\square,\square}=[1]$ and
\begin{gather*}
G_3^{(2,1),(2,1)}=\begin{pmatrix}\frac34&-\frac12\\[1pt]-\frac12&\frac34\end{pmatrix},\qquad
G_6^{(3,2,1),(3,2,1)}=\frac{45}{128}\begin{pmatrix}1&-2&1\\-2&4&-2\\1&-2&1\end{pmatrix},\\
G_9^{(4,3,2),(4,3,2)}=\frac1{128}\begin{pmatrix}9&-30&5\\-30&180&-150\\5&-150&225\end{pmatrix},\qquad
G_{11}^{(4,4,3),(4,4,3)}=\begin{pmatrix}1&2\\2&4\end{pmatrix}.
\end{gather*}
The final block gives $\Energy_{11}=(1+2)^2=9$, so the fidelity is $\Energy_{11}/3^2=1$.
The block on $(3,2,1)$ is a ray with $\Energy_6=0$, yet it redistributes the full unit of mass, sending $1/32$ to the formal cell $(4,1)$.
The blocks on $(2,1)$ and $(4,3,2)$ have rank two.
\Cref{ex:tab:three} lists all masses and all $16$ scalars.
For example, the block on $(2,1)$ emits mass $5/8$ at $b\coloneqq (2,2)$.
The next step adds $y\coloneqq (1,3)$.
Since $\pi_{(2,1)}(b)=1/4$, the path rule gives $G^{(2,2),(3,1)}=(5/8)/(1/4)=5/2$.
\end{example}

\begin{table}[!htb]
\centering
\small
\renewcommand{\arraystretch}{1.25}
\begin{tabular}{@{}llll@{}}
\toprule
diagram & $q_\eta$ & withdraws & emits\\
\midrule
$\square$ & $1$ & $(1,1){:}\,1$ & $(1,2){:}\,\tfrac12$, $(2,1){:}\,\tfrac12$\\
$(2,1)$ & $\tfrac{1}{2}(z^2+5)$ & $(1,2){:}\,\tfrac{1}{2}$, $(2,1){:}\,\tfrac{1}{2}$ & $(1,3){:}\,\tfrac{3}{16}$, $(2,2){:}\,\tfrac{5}{8}$, $(3,1){:}\,\tfrac{3}{16}$ \\
$(3,2,1)$ & $\tfrac{45}{2}$ & $(1,3){:}\,\tfrac{3}{16}$, $(2,2){:}\,\tfrac{5}{8}$, $(3,1){:}\,\tfrac{3}{16}$ & $(1,4){:}\,\tfrac{1}{32}$, $(2,3){:}\,\tfrac{15}{32}$, $(3,2){:}\,\tfrac{15}{32}$, $(4,1)^{\ast}{:}\,\tfrac{1}{32}$ \\
$(4,3,2)$ & $q_E$ & $(1,4){:}\,\tfrac{1}{32}$, $(2,3){:}\,\tfrac{15}{32}$, $(3,2){:}\,\tfrac{15}{32}$ & $(2,4){:}\,\tfrac{1}{5}$, $(3,3){:}\,\tfrac{2}{3}$, $(4,1)^{\ast}{:}\,\tfrac{49}{480}$ \\
$(4,4,3)$ & final & $(2,4){:}\,\tfrac15$, $(3,3){:}\,\tfrac23$ & \\
\bottomrule
\end{tabular}

\[
\begin{array}{r@{\;\;}l|r@{\;\;}l|r@{\;\;}l|r@{\;\;}l}
11\,|\,2 & 1 & 2\,|\,11 & 1 & 211\,|\,31 & \tfrac{1}{2} & 22\,|\,31 & \tfrac{5}{2} \\
31\,|\,22 & \tfrac{1}{2} & 311\,|\,32 & \tfrac{15}{32} & 32\,|\,221 & \tfrac{3}{8} & 32\,|\,311 & \tfrac{15}{8} \\
322\,|\,421 & \tfrac{5}{2} & 331\,|\,421 & \tfrac{5}{2} & 421\,|\,331 & \tfrac{1}{10} & 422\,|\,431 & \tfrac{75}{32} \\
431\,|\,332 & \tfrac{3}{40} & 431\,|\,422 & \tfrac{15}{8} & 433\,|\,442 & \tfrac{16}{3} & 442\,|\,433 & \tfrac{4}{3} \\
\end{array}
\]
\caption{The complete family for $d=3$.
The upper table gives the masses withdrawn and emitted at each corner.
A star marks the formal cell.
The lower table gives the $16$ scalar coefficients $G^{\lambda\mu}$ with labels $\lambda\,|\,\mu$ in row lengths.}
\label{ex:tab:three}
\end{table}

\begin{figure}[!htb]
\centering
\input{figures/routing_d4}
\caption{The seventeen-query circuit for $d=4$ in the Bratteli diagram.
Shading marks the chain in \cref{con:fig:chain}, with level energies $\Energy_i$ below the indices $i$.
Read the contents $c_b$ of parallel arrows from top to bottom.
The three arrows from level $6$ to $(3,3,1)$ carry contents $3,-1,-3$.}
\label{ex:fig:routing}
\end{figure}

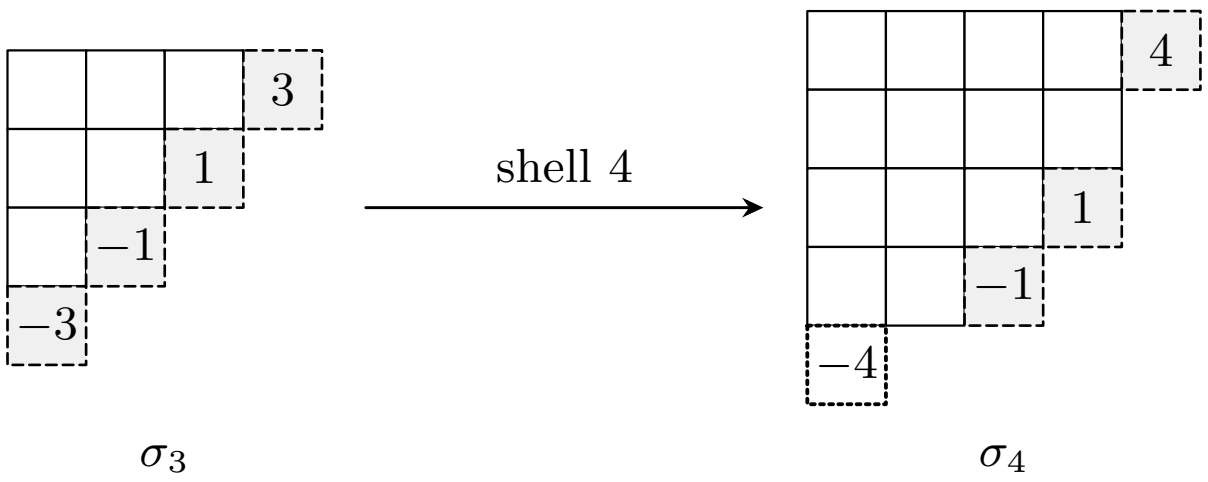
\begin{figure}[htbp]
\centering
\begin{tikzpicture}[inv figure,x=1cm,y=1cm,baseline=(current bounding box.center)]
  \begin{scope}[shift={(0,1.04)},x=.52cm,y=.52cm]
    \InvDiagram{3,2,1}
    \InvCell{inv open}{1}{4}{$3$}
    \InvCell{inv open}{2}{3}{$1$}
    \InvCell{inv open}{3}{2}{$-1$}
    \InvCell{inv open}{4}{1}{$-3$}
  \end{scope}
  \node[inv label] at (1.04,-1.66) {$\sigma_3$};
  \draw[inv arrow] (2.37,0) -- (5.00,0) node[midway,above=3pt,inv label] {shell $4$};
  \begin{scope}[shift={(5.29,1.30)},x=.52cm,y=.52cm]
    \InvDiagram{4,4,3,2}
    \InvCell{inv open}{1}{5}{$4$}
    \InvCell{inv open}{3}{4}{$1$}
    \InvCell{inv open}{4}{3}{$-1$}
    \InvCell{inv formal}{5}{1}{$-4$}
  \end{scope}
  \node[inv label] at (6.59,-1.66) {$\sigma_4$};
\end{tikzpicture}%
\hspace{1.05cm}
{\small\renewcommand{\arraystretch}{1.35}
\begin{tabular}{@{}lcc@{}}
\toprule
Content $c_b$ & $\sigma_3(b)$ & $\sigma_4(b)$\\
\midrule
$\pm1$ & $37/80$ & $12/25$\\
$\pm k$ & $3/80$ & $1/50$\\
\bottomrule
\end{tabular}}%
\caption{The four occupied cells before and after shell $4$ for $d=4$.
The diagrams at levels $6$ and $13$ show the contents of the addable cells carrying $\sigma_3$ and $\sigma_4$.
The dotted cell $(5,1)$ is formal.
The table gives the mass per cell from~\eqref{con:four} for $k=3,4$.}
\label{ex:fig:four}
\end{figure}

\begin{example}[Seventeen queries for $d=4$]\label{ex:four}
Now $N=18$ and $t=3/5$.
The two shells in \cref{con:fig:chain} use
\[
 a_2=\frac{12}{5},\quad V_2(z)=\frac35(36+z^2),\qquad
 a_3=\frac{13}{5},\quad V_3(z)=\frac85(26+z^2).
\]
In shell $4$, the blocks at levels $8,10,13$ use $a_3,5V_3,V_3$, respectively.
For instance, $\eta\coloneqq (4,3,2,1)$ at level $10$ has removable contents $3,1,-1,-3$.
Thus $P_\eta(z)=(z^2-9)(z^2-1)$ and the first diagonal entry in~\eqref{con:matrix} is $5V_3(3)/48^2=35/288$.
At level $16$ we use $q_E=\frac25(z-5)^2(z^2-3z+20)$.

Write $G_i$ for the only nonzero block at level $i$ in the following list.
In addition to $G_1=[1]$, we obtain
\begin{gather*}
 G_3=\frac3{20}\begin{pmatrix}5&-3\\-3&5\end{pmatrix},\qquad
 G_6=\frac3{40}\begin{pmatrix}5&-9&4\\-9&18&-9\\4&-9&5\end{pmatrix},\qquad
 G_8=\frac{13}{20}\begin{pmatrix}1&-1\\-1&1\end{pmatrix},\\[3pt]
 G_{10}=\frac1{288}\begin{pmatrix}35&-87&69&-17\\-87&243&-225&69\\69&-225&243&-87\\-17&69&-87&35\end{pmatrix},\qquad
 G_{13}=\frac1{20}\begin{pmatrix}15&-26&11\\-26&52&-26\\11&-26&15\end{pmatrix},\\[3pt]
 G_{16}=\frac1{375}\begin{pmatrix}16&-110&69\\-110&1200&-1140\\69&-1140&1296\end{pmatrix},\qquad
 G_{18}=\frac49\begin{pmatrix}1&5\\5&25\end{pmatrix}.
\end{gather*}
The final block gives $\Energy_{18}=\tfrac49(1+5)^2=16$, so the fidelity is $\Energy_{18}/4^2=1$.
The path rule gives $39$ nonzero scalars.
\Cref{ex:fig:four} shows how the mass at content $1$ changes position.
Before shell $4$, the mass $37/80$ lies at $(2,3)$.
Afterwards the entire mass $12/25$ at this content lies at $(3,4)$.
\end{example}

\section{Attaining the linear fidelity bound}\label{fid:sec}

We prove the equality in \cref{intro:thm:fidelity}.
Recall that $n$ queries give $N=n+1$ levels in~\eqref{eq:edge}.
The fidelity of a feasible family is $\Energy_N/d^2$, where $\Energy_N$ is the sum of all entries of the final blocks.
By \cref{fid:prop:linear} every feasible family satisfies $\Energy_N\leq N$.

\begin{proposition}[Equality for $N\leq d^2-2$]\label{fid:prop:attain}
Let $d\geq3$ and $1\leq N\leq d^2-2$.
There is a feasible family with $N$ levels and $\Energy_N=N$.
Its nonzero inner blocks lie on a chain of diagrams, and it has at most two final diagrams.
\end{proposition}

\begin{figure}[tbp]
\centering
\begin{tikzpicture}[inv figure,x=.30cm,y=.30cm]
  \foreach \x/\rows/\lab/\pol/\lv in {
    0/{3,2,0,0}/{$\mu$}/{start}/11,
    8/{3,2,1,0}/{$\Gamma_1^{(3)}$}/{$8z^2$}/10,
    16/{3,3,2,0}/{$\kappa_3$}/{$4$}/8,
    24/{4,3,3,1}/{$\Gamma_2^{(4)}$}/{$5V$}/5,
    32/{4,4,3,2}/{$\Gamma_1^{(4)}$}/{$3V$}/3,
    40/{4,4,4,3}/{$\kappa_4$}/{end}/1}{
    \begin{scope}[shift={(\x-2,2)}]
      \foreach \r in {1,...,4} \foreach \c in {1,...,4} \draw[inv marked] (\c-1,1-\r) rectangle ++(1,-1);
      \foreach \w [count=\r] in \rows {
        \ifnum\w>0
          \foreach \c in {1,...,\w} \draw[inv cell] (\c-1,1-\r) rectangle ++(1,-1);
        \fi}
    \end{scope}
    \node[inv label] at (\x,3.1) {\lab};
    \node[inv label] at (\x,-3.1) {\pol};
    \node[inv label] at (\x,-4.9) {$\lv$};
  }
  \foreach \s in {2.7,10.7,18.7,26.7,34.7} \draw[inv arrow] (\s,0) -- (\s+2.6,0);
  \node[inv label,anchor=east] at (-3.0,-3.1) {$q$};
  \node[inv label,anchor=east] at (-3.0,-4.9) {level};
\end{tikzpicture}%
\caption{The construction for $d=4$ and $N=11$, so $h=5$.
In each square, the light cells form a diagram $\lambda$, and the shaded cells form the diagram $\rc4\lambda$ after a rotation through $180^\circ$.
From left to right, the light region grows from $\mu=(3,2)$ to $\kappa_4$, and $\Gamma_j^{(K)}$ is the diagram $\Gamma_j$ with $k=K-1$.
The row $q$ gives the polynomials of this reversed chain, with $V=3z^2+8$ in the second case of \cref{fid:lem:shell}.
From right to left, the shaded region grows from $\square$ to the final diagram $\rc4\mu=(4,4,2,1)$ of the circuit.
The level is the number of shaded cells.
The transposed diagram $\mu=(2,2,1)$ gives the second final diagram.}
\label{fid:fig:reversal}
\end{figure}
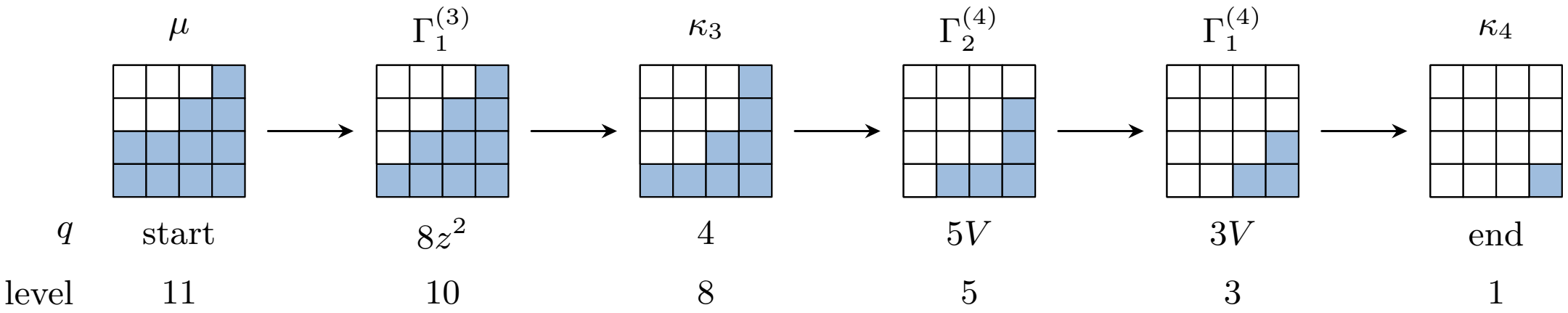

With the strict bound at $N=d^2-1$ in \cref{lb:prop:impossible}, this proves \cref{intro:thm:fidelity}.
For $N=1$ take the block $[1]$.
For $N\geq2$ we work backwards.
We choose the final diagrams inside the $d\times d$ square $\Sq_d$, leaving $h\coloneqq d^2-N$ cells empty.
We rotate the square through $180^\circ$ and let the empty region grow (\cref{fid:fig:reversal}).
The growth starts from an almost square diagram and then follows the shells of \cref{con:subsec:chain}.
Their blocks keep the second moment of the mass at $h$, as they have zero energy.

\subsection{Reversing a chain}\label{fid:subsec:reversal}

For $\mu\subseteq\Sq_d$, the \emph{rotated complement} $\rc d\mu$ is the diagram obtained from $\Sq_d\setminus\mu$ by a rotation through $180^\circ$.
The rotation $b=(i,j)\mapsto\bar b\coloneqq (d+1-i,d+1-j)$ changes the sign of the content.
It maps the addable cells of $\mu$ in $\Sq_d$ to the removable cells of $\rc d\mu$, and conversely.

We use the four masses~\eqref{con:four} with the second moment $h=1+t$.
Thus, for $k\geq2$ and $1\leq h\leq k^2$, the measure $\sigma_k$ has the masses
\begin{equation}\label{fid:sigma}
\sigma_k((k-1,k))=\sigma_k((k,k-1))=\frac{k^2-h}{2(k^2-1)},\qquad
\sigma_k((1,k+1))=\sigma_k((k+1,1))=\frac{h-1}{2(k^2-1)} .
\end{equation}
In the reversed picture, the masses start as the Plancherel weights $\pi_\mu(b)$ from~\eqref{flow:weight-weyl} and end as $\sigma_d$.
A block with the polynomial $q$ on $\lambda$ changes the mass at a corner $b$ of $\lambda$ by $q(c_b)/Q_\lambda'(c_b)$, as in~\eqref{flow:cell-step}.
Write $r_\lambda\coloneqq |\RC(\lambda)|$, and recall that $\kappa_d$ is $\Sq_d$ without the cell $(d,d)$.

\begin{lemma}[Reversal]\label{fid:lem:reversal}
Let $d\geq3$, $2\leq N\leq d^2-2$ and $h\coloneqq d^2-N$.
Let $\alpha$ be a probability distribution on diagrams $\mu\subset\Sq_d$ with $h$ cells.
Let $\lambda_1\subset\cdots\subset\lambda_k\subsetneq\kappa_d$ be self-transpose diagrams that strictly contain each $\mu$ with $\alpha_\mu>0$.
Let $q_1,\ldots,q_k$ be even polynomials that are nonnegative on $\RR$, with $\deg q_i\leq2r_{\lambda_i}-4$.
Suppose that for each cell $b$ of $\Sq_d$
\begin{equation}\label{fid:reversed}
\sum_{\mu:\ b\in\AC(\mu)}\alpha_\mu\,\pi_\mu(b)+\sum_{i}\frac{q_i(c_b)}{Q_{\lambda_i}'(c_b)}=\sigma_d(b) ,
\end{equation}
where the second sum is over the diagrams $\lambda_i$ with the corner $b$.
This condition does not involve the cells $(1,d+1)$ and $(d+1,1)$, which lie outside $\Sq_d$.
Then there is a feasible family with $N$ levels and $\Energy_N=N$.
Its nonzero inner blocks lie on the diagrams $\rc d\lambda_i$, and its final diagrams are the diagrams $\rc d\mu$ with $\alpha_\mu>0$.
\end{lemma}

\begin{proof}
\emph{Final blocks.}
The diagram $\nu\coloneqq \rc d\mu$ has $N$ cells.
Its Weyl module is the dual of $\mathcal W_\mu$ multiplied by $\det(U)^d$, so $s(\nu)=s(\mu)$.
Let $b\in\AC(\mu)$ be a cell of $\Sq_d$.
Then $\nu-\bar b=\rc d(\mu+b)$, and~\eqref{flow:weight-weyl} gives the last-cell probability
\begin{equation}\label{fid:rotated-weight}
 \tau_\nu(\bar b)=\frac{1}{N\pi_{\nu-\bar b}(\bar b)}=\frac{(d+c_{\bar b})\,s(\nu-\bar b)}{N\,s(\nu)}
 =\frac{(d-c_b)\,s(\mu+b)}{N\,s(\mu)}=\frac{d^2-c_b^2}{N}\,\pi_\mu(b) .
\end{equation}
On $\nu$ we take the final block~\eqref{fid:final-blocks} with the weight $\alpha_\mu$.
It withdraws the mass $\alpha_\mu\tau_\nu(\bar b)$ at $\bar b$.

\emph{Inner blocks.}
Put $\beta_i\coloneqq \rc d\lambda_i$.
Since $\lambda_i$ is self-transpose, it has $d$ rows if and only if it has $d$ columns.
If it has fewer rows, the cells $(1,d+1)$ and $(d+1,1)$ are addable to $\beta_i$, and we put $\chi_i\coloneqq 1$.
Otherwise these cells are addable to $\lambda_i$ and are not corners of $\beta_i$, and we put $\chi_i\coloneqq -1$.
The rotation exchanges all other corners of $\lambda_i$ and $\beta_i$.
Since the contents of the corners are symmetric about zero,
\[
 Q_{\beta_i}(z)=(z^2-d^2)^{\chi_i}\,Q_{\lambda_i}(z),\qquad r_{\beta_i}=r_{\lambda_i}+\chi_i .
\]
On $\beta_i$ we take a block with the polynomial $\tilde q_i(z)\coloneqq (z^2-d^2)^{1+\chi_i}\,q_i(z)/N$.
This polynomial is nonnegative and has degree at most $2r_{\beta_i}-2$, so \cref{flow:prop:block}(c) gives the block.
For $\chi_i=1$ it is zero at $\pm d$, so no block emits mass at $(1,d+1)$ or at the formal cell.
The polynomials $q_i$ and $Q_{\lambda_i}'$ are even.
For a corner $b$ of $\lambda_i$ in $\Sq_d$, the block on $\beta_i$ thus changes the mass at $\bar b$ by
\begin{equation}\label{fid:reversed-change}
\frac{\tilde q_i(c_{\bar b})}{Q_{\beta_i}'(c_{\bar b})}=-\frac{d^2-c_b^2}{N}\cdot\frac{q_i(c_b)}{Q_{\lambda_i}'(c_b)} .
\end{equation}

\emph{Balance.}
Multiply~\eqref{fid:reversed} by $(d^2-c_b^2)/N$.
By~\eqref{fid:rotated-weight} and~\eqref{fid:reversed-change}, the left side becomes the mass that the final blocks withdraw at $\bar b$ minus the changes from the inner blocks.
The right side becomes $\frac12$ at the two cells $(d-1,d)$ and $(d,d-1)$, because $d^2-h=N$, and it is zero elsewhere in $\Sq_d$.
These two cells rotate to $(2,1)$ and $(1,2)$, where the first block $[1]$ emits the mass $\frac12$.
Every physical cell except $(1,1)$ is therefore in balance.
The diagrams $\beta_k\subset\cdots\subset\beta_1$ form a chain inside every final diagram.
\Cref{flow:cor:chain} gives the scalars, and \cref{fid:prop:linear} gives $\Energy_N=N$.
\end{proof}

\subsection{Growing the square}\label{fid:subsec:shells}

We now change $\sigma_k$ into $\sigma_{k+1}$ for a fixed second moment $h$.
Let $k\geq2$ and $K\coloneqq k+1$, and write $x\coloneqq z^2$.
Recall the diagrams of~\eqref{con:diagrams}.
We obtain $\Gamma_j^\circ$ from $\kappa_k$ by adding the first $k-j$ cells of column $K$ and their transposes, and $\Gamma_j$ by also filling the cell $(k,k)$.
For $1\leq j<k$ the removable contents of $\Gamma_j$ are $0,\pm(j+1)$, and its addable contents are $\pm j,\pm K$.
Hence
\begin{equation}\label{fid:shell-Q}
Q_{\kappa_k}=z(x-1)(x-k^2),\qquad
Q_{\Gamma_j}=z(x-j^2)\bigl(x-(j+1)^2\bigr)(x-K^2) .
\end{equation}
In \cref{con:sec} the last step of the shell fills the cell $(k,k)$, and the constant $a_k=3-\frac{2t}k$ on $\kappa_k$ is nonnegative only for $t\leq\frac{3k}2$.
For larger second moments we fill this cell first.

\begin{lemma}[Shell]\label{fid:lem:shell}
Let $k\geq2$, $K\coloneqq k+1$ and $\frac32\leq h\leq k^2$.
There is a chain of self-transpose diagrams $\eta$ with $\kappa_k\subseteq\eta\subsetneq\kappa_K$ and with polynomials $q_\eta$ such that for each cell $b$
\begin{equation}\label{fid:shell}
\sigma_k(b)+\sum_{\eta}\frac{q_{\eta}(c_b)}{Q_{\eta}'(c_b)}=\sigma_K(b) .
\end{equation}
Each $q_\eta$ is even and nonnegative on $\RR$ with $\deg q_\eta\leq2r_\eta-4$, and the sum is over the diagrams $\eta$ with the corner $b$.
\end{lemma}

\begin{proof}
\emph{Case $h\leq1+\frac{3k}2$.}
Put $t\coloneqq h-1$ and take the blocks~\eqref{con:shell} without the term $tz^2$.
These are the constant $a_k=3-2t/k$ on $\kappa_k$, the polynomials $(2j+1)V_k$ on $\Gamma_j^\circ$ for $2\leq j<k$, and $V_k$ on $\Gamma_1$.
The calculation in the proof of \cref{con:thm} is valid for every $t$ and gives~\eqref{fid:shell}.
For $\frac12\leq t\leq\frac{3k}2$, we have $a_k\geq0$, and the coefficient $b_k$ of $z^2$ in $V_k$ is at least $(k-2)(2k-1)/(2k)\geq0$.

\emph{Case $\frac K2\leq h\leq k^2$.}
Take the constant $k^2-h$ on $\kappa_k$ and the polynomials $(2j+1)V$ on $\Gamma_j$ for $1\leq j<k$, where
\begin{equation}\label{fid:closed-V}
 V\coloneqq \frac{(2h-K)\,x+K(k^2-h)}{k-1} .
\end{equation}
Both coefficients of $V$ are nonnegative.
Since $2j+1=(j+1)^2-j^2$, partial fractions and telescoping give
\begin{equation}\label{fid:telescope}
 \sum_{j=1}^{k-1}\frac{(2j+1)V}{Q_{\Gamma_j}}
 =\frac{V}{z(x-K^2)}\sum_{j=1}^{k-1}\left(\frac1{x-(j+1)^2}-\frac1{x-j^2}\right)
 =\frac{(k^2-1)\,V}{z(x-1)(x-k^2)(x-K^2)} .
\end{equation}
With the block on $\kappa_k$, the Cauchy transform changes by
\[
 \frac{(k^2-h)(x-K^2)+(k^2-1)V}{z(x-1)(x-k^2)(x-K^2)}
 =\frac{(2k+1)(h-1)\,z}{(x-1)(x-k^2)(x-K^2)} .
\]
By~\eqref{con:four} with $t=h-1$, this is the transform of $\sigma_K-\sigma_k$.
Among the corners, only the contents $\pm1$ belong to two cells each.
The cell $(k,K)$ is a corner of $\Gamma_1$ only.
Since $V(1)=K^2-h$, it receives the mass $3V(1)/Q_{\Gamma_1}'(1)=\frac{K^2-h}{2(K^2-1)}=\sigma_K((k,K))$.
The transform then gives the correct change at the other cell $(k-1,k)$ of content $1$.
Transposition gives the same result at content $-1$.

The two cases cover all $h$ in the lemma, because $\frac K2\leq1+\frac{3k}2$.
The degree bound follows since $\kappa_k$ has two removable cells, $\Gamma_j$ has three for $1\leq j<k$, and $\Gamma_j^\circ$ has four for $2\leq j<k$.
\end{proof}

\subsection{The almost square start}\label{fid:subsec:start}

\begin{proof}[Proof of \cref{fid:prop:attain} for $N\geq2$]
Let $h\coloneqq d^2-N$, so $2\leq h\leq d^2-2$.
Let $K$ be the least positive integer with $h\leq K^2-2$, and put $k\coloneqq K-1$.
Thus $k^2-1\leq h\leq K^2-2$ and $2\leq K\leq d$.
We choose one or two diagrams $\mu$ with $h$ cells and change their mean Plancherel weights into $\sigma_K$.
\Cref{fid:lem:shell} for the squares $\Sq_K,\ldots,\Sq_{d-1}$ then changes $\sigma_K$ into $\sigma_d$, and \cref{fid:lem:reversal} completes the proof.

We extend~\eqref{con:diagrams} by $\Gamma_k\coloneqq \Sq_k$.
Thus $\Gamma_j$ is $\Sq_k$ with the first $k-j$ cells of column $K$ and their transposes, and it has $k^2+2(k-j)$ cells.
In this step each content belongs to a single cell.
For $1\leq i\leq k$ the cell of content $i$ is $(k-i+1,K)$, the cell of content $K$ is $(1,K+1)$, and transposition changes the sign.
By \cref{flow:lem:plancherel}(a), the weights $\pi_\mu$ have the Cauchy transform $P_\mu/A_\mu$.

\emph{Moving the mass.}
Let $1\leq i<k$ and $g>0$.
By~\eqref{fid:shell-Q}, the block with the polynomial $2(2i+1)\,g\,x$ on $\Gamma_i$ changes the masses by
\begin{equation}\label{fid:move}
 -\frac{g}{K^2-(i+1)^2}\ \text{ at }\pm(i+1),\qquad
 +\frac{g}{K^2-i^2}\ \text{ at }\pm i .
\end{equation}
It changes nothing at content $0$, and it emits the rest at $\pm K$.
Suppose that the mass is $g/(K^2-j^2)$ at each of the contents $\pm j$ and that the rest is at $\pm K$.
Then the blocks for $i=j-1,\ldots,1$ leave the mass $g/(K^2-1)$ at each of $\pm1$ and the rest at $\pm K$.
For $g=\frac12(K^2-h)$ this is $\sigma_K$.

\emph{Case $h=k^2+2(k-j)$ with $1\leq j\leq k$.}
Take $\mu\coloneqq \Gamma_j$, whose weights have the transform
\[
 \frac{P_{\Gamma_j}(z)}{A_{\Gamma_j}(z)}=\frac{z\,\bigl(x-(j+1)^2\bigr)}{(x-j^2)(x-K^2)} .
\]
They are $\frac{2j+1}{2(K^2-j^2)}$ at each of $\pm j$, and the rest is at $\pm K$.
Since $K^2-h=2j+1$, we have $g=\frac12(K^2-h)$.

\emph{Case $h=k^2+2(k-j)+1$ with $1\leq j\leq k$.}
Take $\Gamma_j$ with one of its two addable cells of contents $\pm j$, each with probability $\frac12$.
The two diagrams are transposes, and for the added content $j$ the weights have the transform
\[
 \frac{z\,(z-j)(z+j+1)}{(z-j+1)(z+j)(x-K^2)} .
\]
The mean weights are
\[
 \frac{j^2}{(2j-1)(K^2-j^2)}\ \text{ at each of }\pm j,\qquad
 \frac{j(j-1)}{(2j-1)\bigl(K^2-(j-1)^2\bigr)}\ \text{ at each of }\pm(j-1),
\]
and the rest is at $\pm K$.
If $j\geq2$, the block with the polynomial $2j^2x$ on $\Gamma_{j-1}$ moves the masses from $\pm j$ to $\pm(j-1)$ by~\eqref{fid:move}.
The mass at each of $\pm(j-1)$ is then $\frac{j}{K^2-(j-1)^2}$.
For $j=1$ the mass at each of $\pm1$ is already $\frac{1}{K^2-1}$.
Since $K^2-h=2j$, we have $g=j=\frac12(K^2-h)$ in both cases.

\emph{Case $h=k^2-1$.}
Here $k\geq2$, and we take $\mu\coloneqq \kappa_k$, whose weights have the transform
\[
 \frac{x-1}{z(x-k^2)}=\frac{z(x-2)}{(x-1)(x-k^2)}+\frac{1}{z(x-1)(x-k^2)} .
\]
On the right, the first term is the transform of $\sigma_k$.
The second term is the contribution of the constant $k^2-h=1$ on $\kappa_k$, which is the first block in the second case of \cref{fid:lem:shell}.
The remaining blocks of this shell lie on $\Gamma_{k-1},\ldots,\Gamma_1$ and give $\sigma_K$.

These three cases contain every $h$ with $k^2-1\leq h\leq K^2-2$.
In each case the blocks lie on a chain of diagrams $\Gamma_i$ that strictly contain $\mu$ and are strictly contained in $\kappa_K$.
Their polynomials are even and nonnegative, and their degree is at most $2=2r_{\Gamma_i}-4$.
\end{proof}

\begin{example}[Six queries for a qutrit]\label{fid:ex:six}
For $d=3$ and $N=7$ we have $h=2$, so $K=2$ and $j=1$.
The diagram $\mu$ is $(2)$ or $(1,1)$ with probability $1/2$ each, and its mean weights are already $\sigma_2$.
The shell from $k=2$ uses the constant $2$ on $(2,1)$ and the polynomial $3(z^2+6)$ on $(3,2,1)$.
The rotated complements of $(2)$ and $(1,1)$ in $\Sq_3$ are $(3,3,1)$ and $(3,2,2)$, and rotation exchanges $(2,1)$ and $(3,2,1)$.
The feasible family thus has the first block $[1]$ and two inner blocks with the polynomials
\[
 q_{(2,1)}(z)=\frac37(z^2+6),\qquad q_{(3,2,1)}(z)=\frac27(z^2-9)^2 .
\]
By~\eqref{flow:block-masses} the first inner block emits mass $9/14$ at content $0$ and $5/28$ at each of $\pm2$.
The second withdraws all $9/14$ and $5/84$ from each outer cell, emitting $8/21$ at each of $(2,3)$ and $(3,2)$.
This leaves $5/42$ at each of $(1,3)$ and $(3,1)$.
These are exactly the withdrawals in~\eqref{fid:final-blocks}, since the last-cell probabilities on $(3,3,1)$ are $16/21$ and $5/21$, and transposition gives the other diagram.
Thus $\Fopt_{6,3}=7/9$.
\end{example}

\section{Fidelity at the remaining query counts}\label{app:qubit}

For $d\geq3$ the linear bound gives the optimal fidelity up to $n=d^2-3$ queries, and exact inversion is possible from $n=d^2+1$ on.
At the three query counts between them, \cref{flow:thm:fidelity} gives the optimum as a maximum over flows.
\Cref{lb:prop:impossible} shows that the linear bound is strict at $n=d^2-2$ and that the fidelity is below one at $n=d^2$.
We now prove an explicit bound at $n=d^2-1$.
It is attained for qubits, and this completes the qubit curve.
For qutrits we give certified values at all three query counts.

\subsection{A bound with \texorpdfstring{$d^2-1$}{d squared minus one} queries}\label{qb:subsec:bound}

\begin{proposition}[A bound with $d^2-1$ queries]\label{qb:prop:bound}
For each $d\geq2$,
\begin{equation}\label{qb:bound}
\Fopt_{d^2-1,d}\leq\frac{1+\sqrt{1-d^{-2}}}{2} .
\end{equation}
\end{proposition}

\begin{proof}
Let $N=d^2$, consider a feasible family with $N$ levels, and let $w>d$.
Recall the parent sum $\langle f\rangle_\lambda=\sum_{b\in\RC(\lambda)}\frac{s(\lambda-b)}{s(\lambda)}f(b)$ for $\lambda\vdash_dN$.
The coefficients of $z^{-1}$ and $z^{-2}$ in~\eqref{lb:downward} are $\langle1\rangle_\lambda=d-\vartheta_\lambda$ and $\langle c\rangle_\lambda=N-d^2+d\,\vartheta_\lambda=d\,\vartheta_\lambda$ with $\vartheta_\lambda\geq0$.
Hence
\[
\langle w+c\rangle_\lambda=dw-(w-d)\,\vartheta_\lambda\leq dw .
\]
Each removable cell $b$ of $\lambda$ has $c_b\geq1-d$, so $w+c_b>0$.
Apply Cauchy--Schwarz to the middle term of~\eqref{lb:weighted} with the weights $s(\beta)(w+c_b)/s(\lambda)$, where $\lambda=\beta+b$.
With~\eqref{flow:weight-weyl} this gives
\[
 \Energy(G_N^{\lambda\lambda})\leq\langle w+c\rangle_\lambda\sum_\beta\frac{s(\lambda)}{s(\beta)(w+c_b)}\,G_N^{\lambda\lambda}[\beta,\beta]
 \leq dw\sum_{\beta\in\lambda-\square}\frac{d+c_b}{w+c_b}\,\pi_\beta(b)\,G_N^{\lambda\lambda}[\beta,\beta] .
\]
By~\eqref{flow:scaled-edge}, $\pi_\beta(b)\,G_N^{\lambda\lambda}[\beta,\beta]$ is at most the mass on the edge $\beta\to\lambda$.
The sum over $\lambda$ gives
\begin{equation}\label{qb:weighted}
\Energy_N\leq dw\sum_{b}\frac{d+c_b}{w+c_b}\,\pend_N(b) ,
\end{equation}
where the formal cell contributes zero.

We write $\frac{d+c}{w+c}=1-\frac{w-d}{w+c}$ and use the function $S_i(z)=\sum_b\pend_i(b)/(z-c_b)$ of \cref{flow:prop:balance}(b).
The total mass is one, so~\eqref{qb:weighted} is
\[
\Energy_N\leq dw\,\bigl(1+(w-d)\,S_N(-w)\bigr) .
\]
Each corner of a diagram $\beta$ with at most $d$ rows has a content of at least $-d$.
The polynomial $Q_\beta$ is monic of odd degree, so $Q_\beta(-w)<0$.
Each block polynomial is nonnegative, so~\eqref{flow:stieltjes} gives $S_{i+1}(-w)\leq S_i(-w)$ for $i\geq2$.
The first block gives $S_2(z)=\frac{z}{z^2-1}$.
Hence $S_N(-w)\leq-\frac{w}{w^2-1}$, and
\begin{equation}\label{qb:w}
\Energy_N\leq dw\Bigl(1-\frac{(w-d)\,w}{w^2-1}\Bigr)=d^2-\frac{d\,(w-d)}{w^2-1} .
\end{equation}
The right side is smallest where $w^2-1=2w(w-d)$, which gives $w=d+\sqrt{d^2-1}$ and $\frac1w=d-\sqrt{d^2-1}$.
At this point $\Energy_N\leq d^2-\frac d{2w}=\frac12\bigl(d^2+d\sqrt{d^2-1}\bigr)$, and division by $d^2$ gives~\eqref{qb:bound}.
\end{proof}

The right side of~\eqref{qb:bound} is $1-\frac1{4d^2}+O(d^{-4})$.
For $d=3$ it is $0.971405$ to six decimal places, slightly above the certified optimum $0.967585$ (\cref{ex:subsec:certificates}).
Equality requires that each final diagram has $d$ nonzero rows and that each inner block polynomial is zero at $z=-w$.
For $d=2$ one inner block with the double root $-w=-(2+\sqrt3)$ is sufficient.

\subsection{The qubit curve}\label{qb:subsec:qubit}

\begin{proposition}[Three queries for a qubit]\label{qb:prop:family}
Let $d=2$ and $N=4$.
Take $G_1^{\square,\square}=[1]$, the block on $(2,1)$ with the polynomial $q(z)\coloneqq \frac14\bigl((\sqrt3-1)z+\sqrt3+1\bigr)^2$, and the final blocks
\[
G_4^{(2,2),(2,2)}\coloneqq \Bigl[\frac{(\sqrt3+1)^2}4\Bigr],\qquad
G_4^{(3,1),(3,1)}\coloneqq \frac1{36}\proj v,\qquad
\ket v\coloneqq (3\sqrt3-1)\ket{(2,1)}+4\ket{(3)} .
\]
Nonnegative scalars complete these blocks to a feasible family with $\Energy_4=2+\sqrt3$.
\end{proposition}

\begin{proof}
Both final diagrams contain $(2,1)$.
By \cref{flow:cor:chain} it suffices to check the balance at each physical cell except $(1,1)$.
The first block emits the mass $\frac12$ at each of $(1,2)$ and $(2,1)$.
We have $q(1)=3$, $q(-1)=1$, $q(2)=\frac14(3\sqrt3-1)^2$ and $q(0)=\frac14(\sqrt3+1)^2$.
Since $Q_{(2,1)}(z)=z(z^2-1)(z^2-4)$, the block on $(2,1)$ withdraws and emits the masses
\[
\renewcommand{\arraystretch}{1.7}
\begin{array}{c|cc|cc}
 & \multicolumn{2}{c|}{\text{withdrawn}} & \multicolumn{2}{c}{\text{emitted}}\\
\text{cell} & (1,2) & (2,1) & (1,3) & (2,2)\\\hline
\text{mass} & \frac{q(1)}6=\frac12 & \frac{q(-1)}6=\frac16 & \frac{q(2)}{24}=\frac{(3\sqrt3-1)^2}{96} & \frac{q(0)}4=\frac{(\sqrt3+1)^2}{16}
\end{array}
\]
The final blocks must therefore withdraw $\frac13$ at $(2,1)$ and the two emitted masses at $(1,3)$ and $(2,2)$.
The Plancherel weights at the final level are $\pi_{(3)}((2,1))=\frac34$, $\pi_{(2,1)}((1,3))=\frac38$ and $\pi_{(2,1)}((2,2))=\frac14$.
By~\eqref{flow:block-masses}, the final blocks withdraw
\[
 \frac34\cdot\frac{16}{36}=\frac13,\qquad
 \frac38\cdot\frac{(3\sqrt3-1)^2}{36}=\frac{(3\sqrt3-1)^2}{96},\qquad
 \frac14\cdot\frac{(\sqrt3+1)^2}4=\frac{(\sqrt3+1)^2}{16}
\]
at these three cells, as required.
Each final block has the energy $\frac{(\sqrt3+1)^2}4=\frac{(3\sqrt3+3)^2}{36}$, so $\Energy_4=\frac{(\sqrt3+1)^2}2=2+\sqrt3$.
\end{proof}

\begin{corollary}[The qubit curve]\label{qb:cor:curve}
For $d=2$,
\[
\Fopt_{n,2}=\frac{n+1}4\quad(0\leq n\leq2),\qquad
\Fopt_{3,2}=\frac{2+\sqrt3}4\approx0.9330,\qquad
\Fopt_{n,2}=1\quad(n\geq4) .
\]
\end{corollary}

\begin{proof}
\Cref{fid:prop:linear} gives $\Fopt_{n,2}\leq\frac{n+1}4$.
The first block attains this bound for $n=0$, and \cref{red:ex:small} attains it for $n=1$.
For $n=2$, stop at $G_+$ in the proof of \cref{lb:prop:qubit}.
Its entries sum to $3$, giving fidelity $3/4$.
For $n=3$, \cref{qb:prop:bound} gives $\Fopt_{3,2}\leq\frac{2+\sqrt3}4$, and \cref{qb:prop:family} gives equality.
For $n=4$, \cref{lb:prop:qubit} gives an exact family.
A circuit with more queries can apply them to an ancilla, so $\Fopt_{n,2}=1$ for $n\geq4$.
\end{proof}

The value $\Fopt_{3,2}$ agrees with the numerical value of Yoshida, Soeda and Murao~\cite{YSM2023qubit}.
The fourth query therefore improves the optimal qubit fidelity by $(2-\sqrt3)/4\approx0.067$.

\subsection{Certified qutrit values}\label{qb:subsec:qutrit}

\begin{proposition}[Certified qutrit fidelities]\label{ex:subsec:certificates}
For $d=3$ and $n=7,8,9$ queries, the optimal Haar-average fidelity $\Fopt_{n,3}$ lies in the following intervals.
\[
\begin{array}{c|c|ccc}
 n&\text{edge constraints}&\multicolumn{3}{c}{\text{certified interval}}\\ \hline
 7&69 &0.887137105130&\leq\Fopt_{7,3}\leq&0.887137105165\\
 8&94 &0.967584879447&\leq\Fopt_{8,3}\leq&0.967584879735\\
 9&124&0.999785542380&\leq\Fopt_{9,3}\leq&0.999785542417
\end{array}
\]
\end{proposition}

\begin{proof}[Verification by rational arithmetic]
The file \texttt{qutrit.json} in \texttt{anc/fidelity/} contains the certificates.
The script \texttt{check\_qutrit\_fidelity.py} in the same directory specifies the order of the entries and checks both bounds in exact arithmetic.
We describe the checks so that they can also be implemented directly from~\eqref{eq:edge}.

For the primal certificate, the file specifies all scalars and the entries above the diagonal in every block.
Starting with $G_1^{\square,\square}=[1]$, each edge constraint determines one diagonal entry in the block of its child.
The script checks positivity and evaluates $\Energy_N/9$, giving the lower endpoint after rounding down.

For the dual certificate, the file supplies a rational multiplier $y_{\beta\to\lambda}$ for each edge $\beta\to\lambda$ with $2\leq|\lambda|\leq N$.
Let $C_{\beta\to\lambda}(G)$ denote the left side minus the right side of~\eqref{eq:edge} on this edge.
Collecting coefficients gives
\[
 \sum_{\beta\to\lambda} y_{\beta\to\lambda} C_{\beta\to\lambda}(G)-\Energy_N
 =-B\,G_1^{\square,\square}[\varnothing,\varnothing]
  +\sum_{i=2}^{N}\sum_{\lambda,\mu\vdash_3 i}\Tr(\Delta_i^{\lambda\mu}G_i^{\lambda\mu}).
\]
Here $B$ is the sum of the two multipliers at level two.
The symmetric slack matrices $\Delta_i^{\lambda\mu}$ depend affinely on the multipliers, since $-\Energy_N$ contributes $-1$ to every entry of each $\Delta_N^{\lambda\lambda}$.
Every $\Delta_i^{\lambda\mu}$ is positive semidefinite, so feasibility implies $\Energy_N\leq B$.
Rounding $B/9$ upwards gives the upper endpoint.
For both certificates the script checks scalar signs directly and verifies the matrix inequalities by successive Schur complements with positive pivots.
\end{proof}

\section{The final diagrams of an exact family}\label{app:final}

The circuit of \cref{con:thm} has the single final diagram $\Lambda_-=(d+1,d+1,d^{d-2})$, and its final memory carries the antisymmetric square of $U$.
We now find all diagrams that can occur at the end of an exact inverter with $d^2+1$ queries.
The main theorems do not use this classification.

Fix $d\geq3$ and $N=d^2+2$.
An \emph{exact family} is a feasible family with $N$ levels and $\Energy_N=d^2$.
By \cref{lb:lem:final}, its final blocks have the form~\eqref{lb:final-block}, where $\omega_\lambda=\sum_{\beta\in\lambda-\square}p_{\beta\lambda}$ is the probability of reaching $\lambda$.
Its final diagrams are the diagrams $\lambda$ with $\omega_\lambda>0$, and each of them has $d$ nonzero rows.
We write $\Lambda_+\coloneqq (d+2,d^{d-1})$.

\begin{theorem}[Final diagrams]\label{end:thm}
Let $d\geq3$ and $N=d^2+2$.
\begin{enumerate}[label=(\alph*),leftmargin=*,itemsep=1pt,topsep=2pt]
\item An exact family with only one final diagram $\lambda$ exists if and only if $\lambda=\Lambda_+$, or $\lambda=\Lambda_-$, or $d=4$ and $\lambda=(5,5,5,3)$.
\item Let $\nu$ be a probability distribution on the diagrams $\lambda\vdash_dN$ with $\lambda_d>0$.
For each sufficiently small $p>0$, an exact family has the weights
\begin{equation}\label{end:mixture}
\omega=(1-p)\,\frac{\delta_{\Lambda_+}+\delta_{\Lambda_-}}2+p\,\nu .
\end{equation}
\end{enumerate}
\end{theorem}

By part~(b), each diagram with $N$ cells and $d$ nonzero rows is a final diagram of an exact family.
By part~(a), precisely two diagrams can occur alone for $d\neq4$, and three can occur alone for $d=4$.
The weights determine the final memory by \cref{end:lem:memory}.
A column of length $d$ multiplies $\rho_\lambda(U)$ by $\det U$~\cite{FH1991representation}.
Hence $\rho_{\Lambda_+}(U)$ and $\rho_{\Lambda_-}(U)$ are $\det(U)^d$ times the symmetric square and the antisymmetric square of $U$.

\subsection{A necessary condition for a single final diagram}\label{end:subsec:bound}

For a diagram $\lambda$ with $d$ nonzero rows, put
\begin{equation}\label{end:R}
\Theta_d(\lambda)\coloneqq \prod_{j=1}^d\Bigl(1+\frac{1}{\lambda_j+d-j}\Bigr) .
\end{equation}

\begin{proposition}[A bound on the weights]\label{end:prop:bound}
Let $d\geq3$.
The weights of each exact family satisfy
\begin{equation}\label{end:bound}
\sum_{\lambda}\omega_\lambda\,\Theta_d(\lambda)=2-\pend_N((d+1,1))\leq2 .
\end{equation}
Equality holds if and only if no block below the final level emits mass at the formal cell.
\end{proposition}

\begin{proof}
Let $\lambda\vdash_dN$ with $\lambda_d>0$.
In the proof of \cref{lb:lem:moments}, the function $1-A_\lambda(z)/((z+d)P_\lambda(z))$ is the sum of $\frac{s(\lambda-b)}{s(\lambda)\,(z-c_b)}$ over $b\in\RC(\lambda)$.
By~\eqref{flow:weyl-product}, we have $A_\lambda(z)/((z+d)P_\lambda(z))=\prod_{j}\frac{z-\ell_j-1}{z-\ell_j}$ with $\ell_j=\lambda_j-j$.
At $z=-d$ this product is $\Theta_d(\lambda)$, so
\begin{equation}\label{end:block-mass}
\sum_{b\in\RC(\lambda)}\frac{s(\lambda-b)}{(d+c_b)\,s(\lambda)}=\Theta_d(\lambda)-1 .
\end{equation}
By~\eqref{lb:final-measure}, the final block on $\lambda$ thus withdraws the total mass $\omega_\lambda\,(\Theta_d(\lambda)-1)$.

Each scalar of level $N$ is zero.
The sum of these masses over $\lambda$ is thus the mass of all physical cells at level $N$.
This mass is $1-\pend_N((d+1,1))$, because $M_0(N)=1$.
With $\sum_\lambda\omega_\lambda=1$ we get~\eqref{end:bound}.
The mass of the formal cell is a sum of nonnegative emissions.
\end{proof}

\begin{lemma}[The values of $\Theta_d$]\label{end:lem:R}
Let $d\geq3$ and $N=d^2+2$, and let $\lambda\vdash N$ have $d$ nonzero rows.
\begin{enumerate}[label=(\alph*),leftmargin=*,itemsep=1pt,topsep=2pt]
\item We have $\Theta_d(\Lambda_+)=2-\frac{2}{d(2d+1)}$ and $\Theta_d(\Lambda_-)=2-\frac{2}{d(2d-1)}$.
\item Let $\lambda\neq\Lambda_+$ and $\lambda\neq\Lambda_-$.
For $d=3$ we have $\Theta_3(\lambda)\geq\frac{72}{35}$, with equality only for $\lambda=(5,4,2)$.
For $d\geq4$ we have $\Theta_d(\lambda)\geq2+\frac{d-4}{2(d-1)^2(d+1)}$, with equality only for $\lambda=((d+1)^3,d^{d-4},d-1)$.
\end{enumerate}
\end{lemma}

\begin{proof}
Write $x_j\coloneqq \lambda_j+d-j$, so $x_1>x_2>\cdots>x_d\geq1$ and $\Theta_d(\lambda)=\prod_j\frac{x_j+1}{x_j}$.

(a)~For $\Lambda_+$ the numbers $x_j$ are $2d+1$ and $2d-2,2d-3,\ldots,d$.
The product is $\frac{2d+2}{2d+1}\cdot\frac{2d-1}{d}$.
For $\Lambda_-$ they are $2d$, $2d-1$ and $2d-3,\ldots,d$, and the product is $\frac{2d+1}{2d-1}\cdot\frac{2d-2}{d}$.

(b)~A diagram with $N$ cells and $\lambda_d\geq d$ contains $\Sq_d$, and it is $\Lambda_+$ or $\Lambda_-$.
Let $\mathcal D$ consist of the diagrams $\lambda\vdash_d N$ with $1\leq\lambda_d\leq d-1$.
A \emph{move} takes the last cell of a row $i$ to the end of a row $j>i$ such that the result is a diagram.
It changes $x_i,x_j$ to $x_i-1,x_j+1$, and $x_i-1>x_j+1$.
The function $\log(1+1/x)$ is strictly convex, so each move decreases $\Theta_d$.

Let $\lambda$ have the least value $\Theta_d(\lambda)$ in $\mathcal D$.
Then no move changes $\lambda$ into a diagram of $\mathcal D$.
First, the lengths of the first $d-1$ rows differ by at most one.
Otherwise move a cell from the last of the longest rows to the first of the shortest among these rows.
The gap of at least two ensures that the result still belongs to $\mathcal D$.

Second, $\lambda_d=d-1$.
Otherwise the rows $1,\ldots,d-1$ have at least $d^2-d+4$ cells, so each of them has at least $d$ cells.
The move from row $d-1$ to row $d$ then gives a diagram of $\mathcal D$.

The rows $1,\ldots,d-1$ thus have $d(d-1)+3$ cells and differ by at most one cell.
For $d=3$ this is $\lambda=(5,4,2)$ with $\Theta_3(\lambda)=\frac87\cdot\frac65\cdot\frac32$.
For $d\geq4$ it is $\lambda=((d+1)^3,d^{d-4},d-1)$, and the numbers $x_j$ are $2d,2d-1,2d-2$, then $2d-4,\ldots,d+1$, and $d-1$.
The product is $\frac{2d+1}{2d-2}\cdot\frac{2d-3}{d+1}\cdot\frac{d}{d-1}=2+\frac{d-4}{2(d-1)^2(d+1)}$.
\end{proof}

\begin{proof}[Proof of the necessary condition in \cref{end:thm}(a)]
Let $\lambda$ be the only final diagram of an exact family, so $\omega_\lambda=1$.
Then $\Theta_d(\lambda)\leq2$ by~\eqref{end:bound}.
By \cref{end:lem:R}, this holds only for $\Lambda_+$, for $\Lambda_-$, and for $(5,5,5,3)$ with $d=4$.
\end{proof}

\subsection{Constructions with a single final diagram}\label{end:subsec:signs}

Recall from \cref{con:sec} that $\kappa_d=\Sq_d-(d,d)$, $e=(1,d+1)$, $f=(d,d)$, $g=(2,d+1)$ and $E=\kappa_d+e$.
For $\varepsilon\in\{1,-1\}$ let $g_\varepsilon$ be the addable cell of $E$ with the content $d+\varepsilon$, and put $\Lambda_\varepsilon\coloneqq E+f+g_\varepsilon$.
Thus $g_1=(1,d+2)$ and $\Lambda_1=\Lambda_+$, and $g_{-1}=g$ and $\Lambda_{-1}=\Lambda_-$.

We use the shells of \cref{con:subsec:chain} with $t=\frac12$, so~\eqref{con:V} gives $a_k=3-\frac1k$ and $b_k=\frac{(k-2)(2k-1)}{2k}$.
Only the last two inner blocks and the final block depend on $\varepsilon$.
The last diagram of the last shell is $\Gamma_1$ for $k=d-1$, which is $\kappa_d$ without its two removable cells.
We denote it by $\Xi_d\coloneqq \kappa_d\setminus\{(d-1,d),(d,d-1)\}$.

\begin{proposition}[One final diagram $\Lambda_\varepsilon$]\label{end:prop:signs}
Let $d\geq3$ and $\varepsilon\in\{1,-1\}$.
Take the following blocks.
\begin{enumerate}[label=(\roman*),leftmargin=*,itemsep=1pt,topsep=2pt]
\item The first block $G_1^{\square,\square}=[1]$ and, for $2\leq k<d$, the blocks~\eqref{con:shell} with $t=\frac12$, except for the block on $\Xi_d$.
\item The block on $\Xi_d$ with the polynomial
\begin{equation}\label{end:late}
q_\varepsilon(z)\coloneqq V_{d-1}(z)+z(z^2-4)\bigl(\tfrac z2+2\varepsilon\bigr)=\tfrac12\bigl(z^2+2\varepsilon z-4\bigr)^2+b_{d-1}z^2+a_{d-1}d^2-8 .
\end{equation}
\item The block on $E$ with the polynomial $q_E^\varepsilon(z)\coloneqq d(d+2\varepsilon)(z-d+\varepsilon)^2$.
\item The final block~\eqref{lb:final-block} on $\Lambda_\varepsilon$ with $\omega_{\Lambda_\varepsilon}=1$.
\end{enumerate}
Nonnegative scalars complete these blocks to a feasible family with $\Energy_N=d^2$.
Its only final diagram is $\Lambda_\varepsilon$, and its only positive inner energies are $\Energy_3=\Energy_{d^2-3}=\frac12$.
\end{proposition}

\begin{proof}
Since $a_{d-1}\geq\frac52$ and $b_{d-1}\geq0$, the polynomial $q_\varepsilon$ is positive.
With the polynomial $V_{d-1}$ on $\Xi_d$, the masses after the last shell would be $\sigma_d$ by the proof of \cref{con:thm}.
These are $\frac{d^2-3/2}{2(d^2-1)}$ at $(d-1,d)$ and $(d,d-1)$, and $\frac{1}{4(d^2-1)}$ at $e$ and the formal cell.

The difference $q_\varepsilon-V_{d-1}$ is zero at the removable contents $0,\pm2$ of $\Xi_d$, so the withdrawals do not change.
By~\eqref{con:corners}, $Q_{\Xi_d}(z)=z(z^2-1)(z^2-4)(z^2-d^2)$.
The emissions change by the residues of $\frac{z/2+2\varepsilon}{(z^2-1)(z^2-d^2)}$ at $z=\pm1$ and at $z=\pm d$.
After this block, the physical masses are
\begin{equation}\label{end:four}
\pend_\varepsilon((d-1,d))=\frac{d^2-2-2\varepsilon}{2(d^2-1)},\qquad
\pend_\varepsilon((d,d-1))=\frac{d^2-2+2\varepsilon}{2(d^2-1)},\qquad
\pend_\varepsilon(e)=\frac{d+2\varepsilon}{2d(d^2-1)} .
\end{equation}

As in the proof of \cref{con:thm}, $Q_E(z)=z(z^2-1)(z^2-d^2)(z-d+1)(z-d-1)$.
At the physical corners of $E$ we obtain
\[
\renewcommand{\arraystretch}{1.7}
\begin{array}{c|cccccc}
c & d & \varepsilon & -\varepsilon & 0 & d+\varepsilon & d-\varepsilon\\\hline
\dfrac{q_E^\varepsilon(c)}{|Q_E'(c)|} & \dfrac{d+2\varepsilon}{2d(d^2-1)} & \dfrac{d^2-4}{2(d^2-1)} & \dfrac{d^2}{2(d^2-1)} & \dfrac{(d+2\varepsilon)(d-\varepsilon)}{d(d+\varepsilon)} & \dfrac{2}{(d+\varepsilon)(2d+\varepsilon)} & 0
\end{array}
\]
The block thus withdraws exactly the three masses~\eqref{end:four}.
At $f$ and $g_\varepsilon$ it emits the masses of the columns $0$ and $d+\varepsilon$.
It emits no mass at the cell with the content $d-\varepsilon$.

By~\eqref{pre:dimensions}, the dimension $s(\lambda)$ does not change if we remove a column of length $d$ from $\lambda$.
Thus $s(\Lambda_\varepsilon)=\frac{d(d+\varepsilon)}2$ and $s(\Lambda_\varepsilon-g_\varepsilon)=s(E+f)=d$.
\Cref{lb:lem:moments} gives $s(\Lambda_\varepsilon-f)+s(\Lambda_\varepsilon-g_\varepsilon)=d\,s(\Lambda_\varepsilon)$, so $s(\Lambda_\varepsilon-f)=\frac{d(d+2\varepsilon)(d-\varepsilon)}2$.
By~\eqref{lb:final-measure}, the final block withdraws $\frac{(d+2\varepsilon)(d-\varepsilon)}{d(d+\varepsilon)}$ at $f$ and $\frac{2}{(d+\varepsilon)(2d+\varepsilon)}$ at $g_\varepsilon$.
These are exactly the two physical emissions of the block on $E$.

The nonzero inner blocks lie on a chain inside $\Lambda_\varepsilon$, and every physical cell except $(1,1)$ is in balance.
\Cref{flow:cor:chain} gives the scalars, and \cref{lb:lem:final} gives $\Energy_N=d^2$.
The two positive inner energies are $[z^2]\,q_{\kappa_2}=\frac12$ and $[z^4]\,q_\varepsilon=\frac12$.
\end{proof}

The third moment $M_3$ of the masses distinguishes the two final diagrams, and it fixes the coefficient $2\varepsilon$ of $z^3$ in~\eqref{end:late}.
Let $\nu_N$ be the second moment of the content under the final probabilities.
Then $\nu_N=M_2(N)+M_3(N)/d$ by~\eqref{flow:probability}, with $M_2(N)=2$ by~\eqref{flow:moments} and~\eqref{lb:budget}.
With $C(\Lambda_\pm)=2d\pm1$ in \cref{lb:lem:moments} we get $M_3(N)=2\,(\omega_{\Lambda_+}-\omega_{\Lambda_-})$ if no other final diagram occurs.
The polynomials before $\Xi_d$ are even and give $M_3=0$, and the block on $E$ has zero energy and does not change $M_3$.
The block on $\Xi_d$ must therefore add $[z^3]\,q_\varepsilon=2\varepsilon$.

The remaining possibility occurs at $d=4$, where $N=18$ and $\Theta_4((5,5,5,3))=2$.
If $(5,5,5,3)$ is the only final diagram, equality in \cref{end:prop:bound} excludes any emission at the formal cell, which has the content $-4$.
The final diagram has no cell in column $6$, so we also emit no mass at the cell $(1,6)$ with the content $5$.
We thus give each polynomial a double root at $-4$ and at $5$ if these numbers are contents of addable cells.

\begin{proposition}[The final diagram $(5,5,5,3)$]\label{end:prop:four}
Let $d=4$ and $N=18$.
Take the first block $[1]$, blocks with the polynomials $q_\eta$ of \cref{end:tab:four} on its five inner diagrams, and the final block $G_{18}^{\lambda\lambda}\coloneqq \bigl(\begin{smallmatrix}4&4\\4&4\end{smallmatrix}\bigr)$ on $\lambda=(5,5,5,3)$.
Nonnegative scalars complete these blocks to a feasible family with $\Energy_{18}=16$.
\end{proposition}

\begin{table}[t]
\centering
\small
\renewcommand{\arraystretch}{1.4}
\begin{tabular}{@{}llcl@{}}
\toprule
diagram $\eta$ & $q_\eta(z)$ & energy & masses after the block on $\eta$\\
\midrule
$\square$ & $1$ & $1$ & $(1,2){:}\,\tfrac12$, $(2,1){:}\,\tfrac12$\\
$(2,1)$ & $3$ & $0$ & $(1,3){:}\,\tfrac18$, $(2,2){:}\,\tfrac34$, $(3,1){:}\,\tfrac18$\\
$(3,2,1)$ & $\tfrac1{24}(7z^4-100z^2+648)$ & $\tfrac7{24}$ & $(1,4){:}\,\tfrac7{384}$, $(2,3){:}\,\tfrac{185}{384}$, $(3,2){:}\,\tfrac{185}{384}$, $(4,1){:}\,\tfrac7{384}$\\
$(4,3,2,1)$ & $\tfrac1{72}(z+4)^2\,r(z)$ & $\tfrac{11}{72}$ & $(1,5){:}\,\tfrac1{54}$, $(2,4){:}\,\tfrac18$, $(3,3){:}\,\tfrac{25}{36}$, $(4,2){:}\,\tfrac{35}{216}$\\
$(5,4,3,2)$ & $\tfrac13(z+4)^2(z-5)^2(z^2-4z+5)$ & $\tfrac13$ & $(2,5){:}\,\tfrac7{90}$, $(3,4){:}\,\tfrac{10}{27}$, $(4,3){:}\,\tfrac12$, $(4,2){:}\,\tfrac7{135}$\\
$(5,5,4,2)$ & $\tfrac29(z+4)^2(z-5)^2$ & $\tfrac29$ & $(3,5){:}\,\tfrac13$, $(4,3){:}\,\tfrac23$\\
\bottomrule
\end{tabular}
\caption{The family of \cref{end:prop:four} for $d=4$, where $r(z)\coloneqq 11z^4-24z^3+76z^2-864z+1800$.
The last column lists all masses after each block, so the entries of each row sum to one.
The energies of the five inner blocks also sum to one, as~\eqref{lb:budget} requires.}
\label{end:tab:four}
\end{table}

\begin{proof}
Each $q_\eta$ has degree at most $2r_\eta-2$, where $r_\eta$ is the number of removable cells of $\eta$.
It is also nonnegative on $\RR$.
On $(3,2,1)$ this holds because $7x^2-100x+648$ has a negative discriminant.
On $(4,3,2,1)$ we use
\[
 r(z)=10\,(z^2-z-5)^2+z^2(z-2)^2+2\,(81z^2-482z+775) ,
\]
where the last quadratic polynomial has a negative discriminant.
On $(5,4,3,2)$ we have $z^2-4z+5=(z-2)^2+1$.
\Cref{flow:prop:block}(c) thus gives the blocks.
By~\eqref{flow:cell-step}, the block on $\eta$ changes the mass at each corner $b$ of $\eta$ by $q_\eta(c_b)/Q_\eta'(c_b)$.
This gives the masses of \cref{end:tab:four}, and no block emits mass at the formal cell or at $(1,6)$.

By~\eqref{pre:dimensions}, $s(\lambda)=10$ for $\lambda=(5,5,5,3)$, and $s(\beta)=20$ for each of its parents $(5,5,4,3)$ and $(5,5,5,2)$.
The final block is thus the block~\eqref{lb:final-block} with $\omega_\lambda=1$.
By~\eqref{lb:final-measure} it withdraws $\frac13$ at $(3,5)$ and $\frac23$ at $(4,3)$, which are the masses in the last row of the table.
Hence every physical cell except $(1,1)$ is in balance.
The inner diagrams are a chain, and the final diagram contains them.
\Cref{flow:cor:chain} gives the scalars, and \cref{lb:lem:final} gives $\Energy_{18}=16$.
\end{proof}

\Cref{end:prop:signs} for $\varepsilon=1$ and $\varepsilon=-1$ and \cref{end:prop:four} complete the proof of \cref{end:thm}(a).

\subsection{Mixtures}\label{end:subsec:mixtures}

To prove \cref{end:thm}(b), we route probability $p$ through the cell $(d,1)$ to the final diagrams according to $\nu$ in~\eqref{end:mixture}.
For each unit of probability assigned to the branch in Step~2, the column $(1^{d-1})$ delivers $d^{-2}$ to $(d,1)$.
We therefore allocate $d^2p$ to this branch and return the remaining $(d^2-1)p$ to the main chain at $\Xi_d$.

A \emph{partial family} is a set of positive semidefinite blocks and nonnegative scalars that need not satisfy~\eqref{eq:edge}.
On an edge $\beta\to\lambda$ its \emph{surplus} is the right side minus the left side of~\eqref{eq:edge}, multiplied by $w^+_{\beta\to\lambda}$.
This is the probability that arrives on the edge minus the probability that leaves it.
The surplus is linear in the blocks and scalars.
A partial family with the first block $[1]$ is feasible exactly when every surplus is zero.

We use two facts.
A block below the final level emits as much probability as it withdraws, because $\Racah_\lambda$ is an isometry.
The final block~\eqref{lb:final-block} on $\lambda$ withdraws the probability $\omega_\lambda$.
Let $b_\circ\coloneqq (d,1)$.

\emph{Step 1. A descent from $\nu$.}
Take the final blocks~\eqref{lb:final-block} with the weights $\nu_\lambda$.
From level $N-1$ down to level $d$, we define a block on each diagram $\eta$ with $d$ nonzero rows.
Let $\pend_b$ be the mass that the block on $\eta+b$ withdraws at $b\in\AC_d(\eta)$.
The diagram $\eta$ has as many physical addable cells as removable cells.
Let $C$ be the square matrix with the rows $\bra{u_\eta(c_b)}$ for $b\in\AC_d(\eta)$.
Its entries are $1/(c_b-c_a)$ with $a\in\RC(\eta)$, so it is an invertible Cauchy matrix.
The block
\begin{equation}\label{end:back}
G^{\eta\eta}\coloneqq C^{-1}\,\diag\bigl(\pend_b/\pi_\eta(b)\bigr)\,C^{-\mathsf T}\succeq0
\end{equation}
emits the mass $\pi_\eta(b)\,\bra{u_\eta(c_b)}G^{\eta\eta}\ket{u_\eta(c_b)}=\pend_b$ at each $b\in\AC_d(\eta)$.

Call this partial family $\mathcal A$.
Its surplus is zero on every edge from a background with $d$ nonzero rows.
Its blocks withdraw from a background $\gamma$ with $d-1$ nonzero rows only at the cell $b_\circ$.
Let $P(\gamma)\geq0$ be the probability withdrawn there, so the surplus on the edge $\gamma\to\gamma+b_\circ$ is $-P(\gamma)$.
The final blocks withdraw the total probability $1$, and the other blocks conserve probability.
Hence $\sum_\gamma P(\gamma)=1$.

\emph{Step 2. A supply for the cell $b_\circ$.}
For $1\leq j\leq d-1$, take the block $[1]$ on the column $(1^j)$, where $Q_{(1^j)}(z)=(z+j-1)(z-1)(z+j)$.
It withdraws the mass $\frac1j$ at $(j,1)$, and it emits $\frac1{j+1}$ at $(j+1,1)$ and $\frac1{j(j+1)}$ at $(1,2)$.
For $j=1$ it is the first block.
The column $(1^{d-1})$ thus delivers the mass $\frac1d$ at $b_\circ$, which has the probability $d^{-2}$ by~\eqref{flow:probability}.
Each background $\gamma$ of Step~1 contains $(1^{d-1})$, and $b_\circ$ is addable to both.
By \cref{flow:lem:routing}, scalars move the probability $d^{-2}P(\gamma)$ to each edge $\gamma\to\gamma+b_\circ$.

The remaining probability $1-d^{-2}$ is at the cell $(1,2)$ on the backgrounds $(1^j)$ with $1\leq j\leq d-1$.
Since $d\geq3$, the diagram $\Xi_d$ contains all these columns, and we carry the probability to the background $\Xi_d$ along a path through them.
At a step $\zeta\to\zeta+y$, the scalar~\eqref{flow:route} moves the mass of a cell $b\neq y$ to the new background.
The mass of the cell $y$ is withdrawn by a block on $\zeta+y$ whose only nonzero entry belongs to the parent $\zeta$.
This block emits nonnegative masses on the new background, and these masses move along the path in the same way.

Call this partial family $\mathcal B$.
Its surplus is $d^{-2}P(\gamma)$ on each edge $\gamma\to\gamma+b_\circ$ of Step~1.
The other nonzero surpluses are numbers $P_{\mathcal B}(b)\geq0$ on the three edges $\Xi_d\to\Xi_d+b$ with $b\in\AC_d(\Xi_d)$, and $\sum_bP_{\mathcal B}(b)=1-d^{-2}$.

\emph{Step 3. The main chain.}
Let $\bar q\coloneqq \frac12(q_1+q_{-1})$ for the polynomials~\eqref{end:late}, and let $a_0,a_1$ be real numbers.
Let $\mathcal C$ contain the blocks~(i) of \cref{end:prop:signs}, the block on $\Xi_d$ with the polynomial
\[
\bar q(z)+z(z^2-4)(a_1z+a_0) ,
\]
and the scalars that move each mass to the block that withdraws it or to the background $\Xi_d$.
Since $\bar q$ is positive and has degree four, this polynomial is positive for sufficiently small $|a_0|$ and $|a_1|$.
The surplus of $\mathcal C$ is a probability distribution $P_{\mathcal C}(b)$ on the three edges $\Xi_d\to\Xi_d+b$ and zero elsewhere.
For $a_0=a_1=0$ it is $\bar P\coloneqq \frac12(P_1+P_{-1})$, where $P_\varepsilon(b)\coloneqq (1+c_b/d)\,\pend_\varepsilon(b)$ is the probability that belongs to the mass~\eqref{end:four}.
As in the proof of \cref{end:prop:signs}, the masses at the contents $1$ and $-1$ change by $-\frac{a_1+a_0}{2(d^2-1)}$ and $-\frac{a_1-a_0}{2(d^2-1)}$.
These are independent linear functions of $a_0,a_1$, and the total probability fixes the change on the third edge.
Every distribution $P_{\mathcal C}$ sufficiently close to $\bar P$ is therefore possible.

For $\varepsilon=\pm1$ let $\mathcal T_\varepsilon$ contain the blocks~(iii) and~(iv) of \cref{end:prop:signs}.
It also contains the scalars of \cref{flow:lem:routing} that connect these blocks to each other and to the background $\Xi_d$.
Its surplus is $-P_\varepsilon(b)$ on the three edges $\Xi_d\to\Xi_d+b$ and zero elsewhere.

\emph{Step 4. The sum.}
For $0<p<d^{-2}$ consider the partial family
\[
p\,\mathcal A+d^2p\,\mathcal B+(1-d^2p)\,\mathcal C+\tfrac{1-p}2\,(\mathcal T_1+\mathcal T_{-1}) .
\]
Its first block is $[d^2p+(1-d^2p)]=[1]$.
Its surplus on each edge $\gamma\to\gamma+b_\circ$ of Step~1 is $-p\,P(\gamma)+d^2p\,d^{-2}P(\gamma)=0$.
On the three edges $\Xi_d\to\Xi_d+b$ the surplus is zero if
\[
P_{\mathcal C}(b)=\frac{(1-p)\,\bar P(b)-d^2p\,P_{\mathcal B}(b)}{1-d^2p} .
\]
The sum of the right side over $b$ is $\frac{(1-p)-d^2p\,(1-d^{-2})}{1-d^2p}=1$, and it tends to $\bar P(b)$ as $p\to0$.
By Step~3 this choice of $P_{\mathcal C}$ is possible for every sufficiently small $p$.
The sum is then a feasible family.
Its final blocks are the blocks~\eqref{lb:final-block} with the weights~\eqref{end:mixture}, and the converse part of \cref{lb:lem:final} gives $\Energy_N=d^2$.
This proves \cref{end:thm}(b).

\section{Repeated inversion with a catalyst}\label{app:choi}

One forward query prepares the normalized Choi state $\ket{u_U}\coloneqq d^{-1/2}\dket U$.
We use two such states as a catalyst for inversion (see~\cite{Chen2026catalytic} for catalytic qutrit transposition).

\begin{theorem}[Inversion with two Choi states]\label{choi:thm}
Let $d\geq3$.
\begin{enumerate}[label=(\alph*),leftmargin=*,itemsep=1pt,topsep=2pt]
\item There is a sequential circuit with $d^2-1$ queries whose first gate acts on the input and on two Choi states.
With a fixed unit vector $\ket0$ in an auxiliary memory, it maps
\begin{equation}\label{choi:catalysis}
\ket\psi\otimes\ket{u_U}^{\otimes2}\ \longmapsto\ \det(U)^d\;U^\dagger\ket\psi\otimes\ket{u_U}^{\otimes2}\otimes\ket0
\qquad\text{for all }U\in\U(d)\text{ and all }\ket\psi .
\end{equation}
\item Let $n'<d^2-1$, and let $\ket{a_U}$ be unit vectors in an auxiliary memory.
No sequential circuit with $n'$ queries maps $\ket\psi\otimes\ket{u_U}^{\otimes2}$ to $U^\dagger\ket\psi\otimes\ket{u_U}^{\otimes2}\otimes\ket{a_U}$ for all $U$ and $\ket\psi$.
\end{enumerate}
\end{theorem}

Replacing $U$ by $e^{i\theta}U$ multiplies both sides of~\eqref{choi:catalysis} by $e^{i\theta(d^2+1)}$.

\paragraph{Optimal repeated inversion.}
For $d\geq3$, preparing the two Choi states once and using~\eqref{choi:catalysis} on $r\geq1$ inputs costs $2+r(d^2-1)$ queries.
Assume a fixed query schedule, $U$-independent initial memory and no final reset.
As Yu-Ao Chen pointed out, this is optimal if each output is released before the next input arrives.
The first round needs at least $d^2+1$ queries by \cref{intro:thm:main}.
Fixing earlier inputs to $\ket0$ makes the memory a program independent of the next input.
Each later round needs at least $d^2-1$ queries even if it consumes the program~\cite[Theorem~3]{Chen2026catalytic}.

\subsection{Preparing the two Choi states}\label{choi:subsec:prefix}

Let $n\geq2$.
The \emph{preparation gates} put one half of a maximally entangled state on each of the first two query wires.
With wires $\reg A_1,\reg A_2,\reg B$ of dimension $d$ and $\ket{u_I}=d^{-1/2}\sum_a\ket a\otimes\ket a$, they are
\begin{equation}\label{choi:prep}
W_1^{\mathrm{pr}}\ket\psi\coloneqq \ket{u_I}_{\reg Y_1\reg A_1}\otimes\ket\psi_{\reg B},\qquad
W_2^{\mathrm{pr}}\ket\varphi\coloneqq \ket{u_I}_{\reg Y_2\reg A_2}\otimes\ket\varphi_{\reg X_2\reg A_1\reg B} .
\end{equation}
The memory registers are $\reg M_1\coloneqq (\reg A_1,\reg B)$ and $\reg M_2\coloneqq (\reg A_2,\reg X_2,\reg A_1,\reg B)$.
The gate $W_2^{\mathrm{pr}}$ stores the output $\reg X_2$ of the first query in memory.
After the second query, the state on $\mathcal X_3\otimes\mathcal M_2$ is
\begin{equation}\label{choi:after-prep}
\ket{u_U}_{\reg A_1\reg X_2}\otimes\ket{u_U}_{\reg A_2\reg X_3}\otimes\ket\psi_{\reg B} .
\end{equation}

\begin{lemma}[The first two gates]\label{choi:lem:prefix}
Let $d\geq2$ and $n\geq2$.
\begin{enumerate}[label=(\alph*),leftmargin=*,itemsep=1pt,topsep=2pt]
\item The preparation gates have the Gram matrices $X_0=I/d$ and $X_1=I/d^2$.
\item A family has $X_1=I/d^2$ in~\eqref{red:normalization} if and only if
\begin{equation}\label{choi:level-two}
G_2^{\lambda\mu}=\frac{s(\mu)}{d^2}\qquad\text{for all }\lambda,\mu\in\{(2),(1,1)\} .
\end{equation}
\item Each feasible family with~\eqref{choi:level-two} has a circuit with the Gram matrices~\eqref{red:normalization} whose first two gates are the preparation gates.
\end{enumerate}
\end{lemma}

\begin{proof}
(a)~By~\eqref{sdp:coefficient} and~\eqref{choi:prep}, the coefficient operators of the preparation gates are
\[
\widehat{\Psi}_0\bigl(\ket\psi\otimes\ket y\bigr)=d^{-1/2}\,\ket y_{\reg A_1}\otimes\ket\psi_{\reg B},\qquad
\widehat{\Psi}_1\bigl(\ket\psi\otimes\dket Z\otimes\ket y\bigr)=d^{-1}\,\ket y_{\reg A_2}\otimes\dket Z_{\reg A_1\reg X_2}\otimes\ket\psi_{\reg B} .
\]
The operators $d^{1/2}\widehat{\Psi}_0$ and $d\,\widehat{\Psi}_1$ only change the order of the wires, so they are unitary.
Thus $X_0=\widehat{\Psi}_0^\dagger \widehat{\Psi}_0=I/d$ and $X_1=\widehat{\Psi}_1^\dagger \widehat{\Psi}_1=I/d^2$.

(b)~The diagrams $(2)$ and $(1,1)$ have the only parent $\square$, and $d_\square=1$.
By~\eqref{red:normalization}, each matrix $M_2^{\lambda\mu}$ is thus the number $G_2^{\lambda\mu}/s(\mu)$.
The operator $X_1$ is $I/d^2$ if and only if each of these four numbers is $d^{-2}$.

(c)~The first block $[1]$ gives $X_0=I/d$, and~\eqref{choi:level-two} gives $X_1=I/d^2$.
The proof of \cref{sdp:thm:gram} builds a circuit from arbitrary factors $X_t=\widehat{\Psi}_t^\dagger \widehat{\Psi}_t$.
We choose the factors $\widehat{\Psi}_0$ and $\widehat{\Psi}_1$ of part~(a), which map onto $\mathcal M_1$ and $\mathcal M_2$, so these memories need no padding.
Then $W_1=H_0=W_1^{\mathrm{pr}}$.
For $t=1$, the maps $L_1$ and $H_1$ of~\eqref{sdp:before-after} give the states of the preparation gates before and after $W_2^{\mathrm{pr}}$.
The vectors $L_1\ket v$ span $\mathcal X_2\otimes\mathcal M_1$, so~\eqref{sdp:gate} gives $W_2=W_2^{\mathrm{pr}}$.
\end{proof}

By \cref{red:ex:small}, the two edge constraints at level $2$ are $G_2^{(2),(2)}+G_2^{(2),(1,1)}=1$ and $G_2^{(1,1),(1,1)}+G_2^{(1,1),(2)}=1$.
The entries in~\eqref{choi:level-two} satisfy both constraints, and the two diagonal blocks give level energy $\Energy_2=\frac{d+1}{2d}+\frac{d-1}{2d}=1$.
By the budget identity~\eqref{lb:budget}, an exact family with $n=d^2+1$ has $\sum_{i=2}^n\Energy_i=1$.
Thus the preparation uses the whole energy budget, and each later inner block has zero energy.

\subsection{Inverting the unitary and returning the states}\label{choi:subsec:family}

Every inner block after level $2$ has zero energy, so the moments $M_j=\sum_b\pend_i(b)\,c_b^{\,j}$ with $j\leq3$ stay fixed from level $3$ onwards by~\eqref{flow:moments}.
Their values are $M_0=1$, $M_1=0$, $M_2=2$ and $M_3=2\cdot\frac{d+1}{2d}-2\cdot\frac{d-1}{2d}=\frac2d$, where the two terms come from the blocks on $(2)$ and on $(1,1)$.
We keep the four cells of~\eqref{con:four}, on which these moments determine the masses.
For $k\geq2$, let $\tilde\sigma_k$ be the measure on cells with
\begin{equation}\label{choi:sigma}
\begin{aligned}
\tilde\sigma_k((k-1,k))&\coloneqq \frac{k^2-2-2/d}{2(k^2-1)},&\qquad
\tilde\sigma_k((1,k+1))&\coloneqq \frac{k+2/d}{2k(k^2-1)},\\
\tilde\sigma_k((k,k-1))&\coloneqq \frac{k^2-2+2/d}{2(k^2-1)},&\qquad
\tilde\sigma_k((k+1,1))&\coloneqq \frac{k-2/d}{2k(k^2-1)} .
\end{aligned}
\end{equation}
Its Cauchy transform is
\begin{equation}\label{choi:cauchy}
\sum_b\frac{\tilde\sigma_k(b)}{z-c_b}=\frac{z\,(z^2-k^2+1)+2/d}{(z^2-1)(z^2-k^2)} .
\end{equation}
The coefficient $\frac2d$ makes the masses at opposite contents different.
To the shell of \cref{con:subsec:chain} we therefore add a block on the diagram $E_k\coloneqq \kappa_k+(1,k+1)$, which is not self-transpose.
For $k=d$ this is the diagram $E$ of~\eqref{con:final}.
Recall also the cells $e=(1,d+1)$, $f=(d,d)$ and $g=(2,d+1)$ and the diagrams $\Lambda_+=(d+2,d^{d-1})$ and $\Lambda_-=(d+1,d+1,d^{d-2})$.

\begin{proposition}[A family with the preparation gates]\label{choi:prop:family}
Let $d\geq3$ and $N=d^2+2$.
Take the following blocks.
\begin{enumerate}[label=(\roman*),leftmargin=*,itemsep=1pt,topsep=2pt]
\item The first block $G_1^{\square,\square}=[1]$ and the blocks $G_2^{(2),(2)}=\bigl[\frac{d+1}{2d}\bigr]$ and $G_2^{(1,1),(1,1)}=\bigl[\frac{d-1}{2d}\bigr]$.
\item For each $3\leq K\leq d$, put $k\coloneqq K-1$ and
\begin{equation}\label{choi:shell-data}
\begin{gathered}
g_K\coloneqq \frac{2(K+1)}d,\qquad
\alpha_K\coloneqq \frac2{K-1}\Bigl(K^2-3K+3-\frac{2K}d\Bigr),\qquad
h_K\coloneqq 2K-1-g_K-\alpha_K,\\
V_K(z)\coloneqq \alpha_Kz^2-\frac6d\,z+3(K^2-2)-\alpha_K .
\end{gathered}
\end{equation}
Here the index $K$ is the shell, whereas $V_k$ in~\eqref{con:V} belongs to shell $k+1$.
Take the constant $h_K$ on $\kappa_k$ and the polynomial $g_K(z-k+1)^2$ on $E_k$, where for $K=3$ we omit the square and take the constant $g_3$.
Then take $(2j+1)V_K$ on $\Gamma_j^\circ$ for $2\leq j<k$, and $V_K$ on $\Gamma_1$, with the diagrams~\eqref{con:diagrams}.
\item The constant $d^2-3$ on $\kappa_d$, and the polynomial $5z^2-4dz+d^2-1$ on $E$.
\item The final blocks~\eqref{lb:final-block} on $\Lambda_+$ and $\Lambda_-$ with the weights $\omega_{\Lambda_\pm}=\frac{d\pm1}{2d}$.
\end{enumerate}
Nonnegative scalars complete these blocks to a feasible family with~\eqref{choi:level-two} and $\Energy_N=d^2$.
Its inner energies are $\Energy_2=1$ and $\Energy_i=0$ for $3\leq i\leq d^2+1$.
\end{proposition}

\begin{proof}
We follow the masses through the blocks, starting from the unit mass at $(1,1)$.

\emph{Level 2.}
After the first block the Cauchy transform is $z/(z^2-1)$.
A block $[q]$ on a diagram with one removable cell has the constant polynomial $q$.
Since $Q_{(2)}=(z^2-1)(z-2)$ and $Q_{(1,1)}=(z^2-1)(z+2)$, the two blocks at level $2$ add
\[
 \frac1{z^2-1}\left(\frac{d+1}{2d\,(z-2)}+\frac{d-1}{2d\,(z+2)}\right)=\frac{z+2/d}{(z^2-1)(z^2-4)} .
\]
The sum is~\eqref{choi:cauchy} for $k=2$.
Each of the contents $\pm1,\pm2$ belongs to a single cell here, so the masses are $\tilde\sigma_2$.

\emph{Signs in the shells.}
Let $3\leq K\leq d$.
Since $\frac Kd\leq1$, we have $\alpha_K\geq\frac{2(K^2-3K+1)}{K-1}\geq1$ and $\alpha_K\leq\frac{2(K^2-3K+3)}{K-1}\leq2K-3$.
The constant term of $V_K$ is thus at least $3K^2-2K-3\geq18$, and $V_K$ has a negative discriminant.
Also $(K-1)h_K=3K-5-\frac2d(K^2-2K-1)\geq K-1+\frac2K>0$.
All polynomials of item~(ii) are therefore nonnegative.

\emph{The shell from $k$ to $K$.}
We show that the blocks of item~(ii) for $K$ change $\tilde\sigma_k$ into $\tilde\sigma_K$.
Put $D\coloneqq z(z^2-1)(z^2-K^2)$.
We have $Q_{\kappa_k}(z)\,(z^2-K^2)=D\,(z^2-k^2)$.
The addable cell $(1,K)$ of $\kappa_k$ is a removable cell of $E_k$.
For $k\geq3$, the new addable cells $(1,K+1)$ and $(2,K)$ have the contents $K$ and $k-1$, so $Q_{E_k}=Q_{\kappa_k}\,(z-K)(z-k+1)$.
For $k=2$ we have $E_2=(3,1)$, where $(2,3)$ is not addable and $(1,2)$ is no longer removable, so $Q_{E_2}=Q_{\kappa_2}\,(z-3)/(z-1)$.
In both cases the block on $E_k$ adds $g_K(z-k+1)/\bigl(Q_{\kappa_k}\,(z-K)\bigr)$ to the Cauchy transform.

The telescoping sum~\eqref{con:telescope} holds for every polynomial $V$.
All blocks together thus change the Cauchy transform by
\begin{equation}\label{choi:step}
\frac{h_K(z^2-K^2)+g_K(z-k+1)(z+K)+V_K(z)}{D\,(z^2-k^2)}
=\frac{(2K-1)\,z\,(z+2/d)}{D\,(z^2-k^2)} .
\end{equation}
Indeed, the coefficients of $z^2$ and $z$ in the first numerator are $h_K+g_K+\alpha_K=2K-1$ and $2g_K-\frac6d=\frac{2(2K-1)}d$.
Its constant term is $-(2K-1)K^2+3K^2-6+2Kg_K+(K^2-1)\alpha_K=0$.
By~\eqref{choi:cauchy}, the right side is the transform of $\tilde\sigma_K-\tilde\sigma_k$.

Among the corners of these diagrams, only the contents $\pm1$ belong to two cells each.
The cells $(k,K)$ and $(K,k)$ are corners of $\Gamma_1$ only, where $Q_{\Gamma_1}'(\pm1)=6(K^2-1)$.
Since $V_K(\pm1)=3\bigl(K^2-2\mp\frac2d\bigr)$, the block on $\Gamma_1$ emits exactly $\tilde\sigma_K$ at these two cells.
The transform then gives the correct change at every other cell.

\emph{The last two inner blocks.}
After the shell $d$, the masses are $\tilde\sigma_d$.
The constant $d^2-3$ on $\kappa_d$ withdraws $\frac{d^2-3}{2(d^2-1)}$ at $(d-1,d)$ and at $(d,d-1)$.
It emits $\frac{d^2-3}{d^2}$ at $f$ and $\frac{d^2-3}{2d^2(d^2-1)}$ at each of $e$ and the formal cell.
The masses available to the block on $E$ are then $\frac{d-2}{2d(d^2-1)}$, $\frac{d+2}{2d(d^2-1)}$ and $\frac{2d^2-1}{2d^2(d^2-1)}$ at $(d-1,d)$, $(d,d-1)$ and $e$.
The polynomial $q_E(z)\coloneqq 5z^2-4dz+d^2-1$ has the discriminant $20-4d^2<0$.
With $Q_E(z)=z(z^2-1)(z^2-d^2)(z-d+1)(z-d-1)$, its values at the physical corners of $E$ are
\[
\renewcommand{\arraystretch}{1.7}
\begin{array}{c|cccccc}
c & 1 & -1 & d & 0 & d+1 & d-1\\\hline
q_E(c) & (d-2)^2 & (d+2)^2 & 2d^2-1 & d^2-1 & 2(d+1)(d+2) & 2(d-1)(d-2)\\
\dfrac{q_E(c)}{|Q_E'(c)|} & \dfrac{d-2}{2d(d^2-1)} & \dfrac{d+2}{2d(d^2-1)} & \dfrac{2d^2-1}{2d^2(d^2-1)} & \dfrac1{d^2} & \dfrac{1}{d(2d+1)} & \dfrac{1}{d(2d-1)}
\end{array}
\]
The first three columns are exactly the three masses that the block on $E$ must withdraw.
Together the blocks on $\kappa_d$ and $E$ emit the masses $1-\frac{2}{d^2}$ at $f$, $\frac{1}{d(2d+1)}$ at $(1,d+2)$ and $\frac{1}{d(2d-1)}$ at $g$.

\emph{Final blocks.}
By~\eqref{lb:final-measure} and the dimensions in the proof of \cref{end:prop:signs}, the final blocks withdraw $\frac{1}{d(2d+1)}$ at $(1,d+2)$ and $\frac{1}{d(2d-1)}$ at $g$.
At $f$ they withdraw $\frac{(d+2)(d-1)}{2d^2}+\frac{(d-2)(d+1)}{2d^2}=1-\frac2{d^2}$.
Thus every physical cell except $(1,1)$ is in balance.

\emph{Scalars.}
The first block emits $\frac12$ at $(1,2)$ and at $(2,1)$.
This covers the mass $\frac{d+1}{4d}$ that the block on $(2)$ withdraws and the mass $\frac{d-1}{4d}$ that the block on $(1,1)$ withdraws.
All other withdrawals occur on diagrams of the items~(ii) to~(iv).
The inner diagrams of these items form a chain that starts at $(2,1)$, and both final diagrams contain it.
All of them contain $(2)$ and $(1,1)$, so the condition~\eqref{flow:nested} holds for all matched masses.
The proof of \cref{flow:cor:chain} thus gives the scalars, and \cref{lb:lem:final} gives $\Energy_N=d^2$.

The two edge constraints at level $2$ give $G_2^{(2),(1,1)}=\frac{d-1}{2d}$ and $G_2^{(1,1),(2)}=\frac{d+1}{2d}$.
With $s((2))=\frac{d(d+1)}2$ and $s((1,1))=\frac{d(d-1)}2$, this is~\eqref{choi:level-two}.
The polynomials of the items~(ii) and~(iii) satisfy $\deg q_\eta\leq2r_\eta-4$, so these blocks have zero energy.
\end{proof}

\subsection{Proof of the theorem}\label{choi:subsec:proof}

\begin{proof}[Proof of \cref{choi:thm}]
(a)~Take the family of \cref{choi:prop:family} and the circuit of \cref{choi:lem:prefix}(c).
Its gates are $W_1^{\mathrm{pr}}$, $W_2^{\mathrm{pr}}$ and $W_3,\ldots,W_N$.
By~\eqref{choi:after-prep}, the gate $W_3$ acts on the state $\ket{u_U}^{\otimes2}\otimes\ket\psi$.
The gates $W_3,\ldots,W_N$ with the $d^2-1$ queries between them are thus a circuit that maps this state to $W(U)\ket\psi$.
By \cref{end:lem:memory}, $W(U)\ket\psi=U^\dagger\ket\psi\otimes\ket{m_U}$ with the inner products~\eqref{end:kernel}.

Recall that $\rho_{\Lambda_+}(U)$ and $\rho_{\Lambda_-}(U)$ are $\det(U)^d$ times the symmetric square and the antisymmetric square of $U$.
Together these two squares are $U\otimes U$, and both weights satisfy $\omega_{\Lambda_\pm}/s(\Lambda_\pm)=d^{-2}$.
With $\braket{u_U}{u_V}=\frac1d\Tr(U^\dagger V)$, equation~\eqref{end:kernel} becomes
\[
 \braket{m_U}{m_V}=\frac{\det(U^\dagger V)^d}{d^2}\,\Tr\bigl(U^\dagger V\otimes U^\dagger V\bigr)
 =\det(U^\dagger V)^d\,\braket{u_U}{u_V}^2 .
\]
The vectors $\det(U)^d\ket{u_U}^{\otimes2}$ have the same inner products.
An isometry that does not depend on $U$ thus maps $\ket{m_U}$ to $\det(U)^d\ket{u_U}^{\otimes2}\otimes\ket0$ for every $U$.
The auxiliary register allows us to define this isometry on the entire final memory, and we include it in $W_N$.

(b)~Suppose that, given the two states, a circuit inverts $U$ with $n'$ queries.
Prepending the preparation gates~\eqref{choi:prep} and two queries gives an exact inverter with $n'+2$ queries, regardless of the final memory.
Thus \cref{intro:thm:main} gives $n'+2\geq d^2+1$.
\end{proof}

\subsection{Repeated inversion with a clean reset}\label{choi:subsec:reset}

Yu-Ao Chen showed us how to reuse the antisymmetric memory of \cref{end:subsec:clean} as a catalyst for $d\geq4$.
We give a simplified proof of his result.

\begin{theorem}[Optimal query count]\label{choi:thm:reset}
For $d\geq3$, consider $r\geq2$ exact inversions of the same $U\in\U(d)$ on a fixed sequential query schedule.
Each output is released before the next input arrives.
The memory may change between rounds.
Including a final reset of all auxiliary registers and environments to their initial pure state, the minimum query count is
\begin{equation}\label{choi:clean-cost}
 \nclean(d,r)=r(d^2-1)+
 \begin{cases}
  6 & d=3,\\
  d & d\geq4 .
 \end{cases}
\end{equation}
Two queries prepare a catalyst that each inversion returns in $d^2-1$ queries.
After any output we can reuse it or reset it with four more queries for $d=3$ and $d-2$ for $d\geq4$.
\end{theorem}

\begin{proof}
Count the preparation in the first round and the reset in the last.
The first round needs at least $d^2+1$ queries by \cref{intro:thm:main}.
The same bound holds for the last round by running it backwards.
Indeed, fix the earlier inputs to $\ket0$.
Their outputs are pure, so they factor from the remaining memory $\ket{h_U}$.
Extend the last round to a unitary $W(U)$ by padding the memory.
Up to a global phase,
\[
 W(U)\bigl(\ket\psi\otimes\ket{h_U}\bigr)=U^\dagger\ket\psi\otimes\ket0
 \quad\Longrightarrow\quad
 W(U^\dagger)^\dagger\bigl(\ket\psi\otimes\ket0\bigr)
 =U^\dagger\ket\psi\otimes\ket{h_{U^\dagger}} .
\]
Every reversed query is a forward call to $U$, so \cref{intro:thm:main} applies again.
For each intervening round, fixing the earlier inputs makes its incoming memory a program state.
Chen's bound for $U\in\SU(d)$ already requires $d^2-1$ queries per such round~\cite[Theorem~3]{Chen2026catalytic}.
Thus the total $n$ satisfies
\[
 n\geq 2(d^2+1)+(r-2)(d^2-1)=r(d^2-1)+4 .
\]
Now supply $U\ket0$ as each of the first $r-1$ inputs.
Their outputs are $\ket0$, so the resulting circuit is a single clean inverter with $n+r-1$ queries.
By \cref{con:prop:clean}, $d\mid n+r$.
Thus $n-r(d^2-1)$ is divisible by $d$ and at least four, proving the lower bound in~\eqref{choi:clean-cost}.

\emph{The catalyst.}
For $d=3$, use \cref{choi:thm} and reset each Choi state with two queries by completing the antisymmetric state in~\eqref{end:exterior-memory} with $k=1$.
For $d\geq4$, use the normalized Choi state of $\bigwedge^2 U$.
With $\ket S$ the normalized antisymmetrization of a two-element subset $S\subseteq\{1,\ldots,d\}$, put
\begin{equation}\label{choi:antisymmetric}
 \ket{u_U^-}\coloneqq\frac{1}{\sqrt{\binom d2}}\sum_{|S|=2}\ket S\otimes U^{\otimes2}\ket S .
\end{equation}
Two calls prepare this state from $\ket{u_I^-}$, and~\eqref{end:exterior-memory} with $k=2$ resets it in $d-2$ calls.
It remains to return it after each inversion.

\emph{Matching the two ends of the flow.}
Take $N=d^2+2$.
We seek an exact family with
\begin{equation}\label{choi:reset-ends}
 G_2^{\lambda\mu}=\delta_{\mu,(1,1)}\quad\bigl(\lambda,\mu\in\{(2),(1,1)\}\bigr),
 \qquad \omega_{\Lambda_-}=1,\qquad \Lambda_-=(d+1,d+1,d^{d-2}) .
\end{equation}
Let $P_-$ project onto the antisymmetric subspace of $\mathcal Y_1\otimes\mathcal Y_2$.
By~\eqref{red:normalization}, the first condition gives $X_1=I_{\mathcal X_1\otimes\mathcal X_2}\otimes P_-/\binom d2$ up to wire order.
In~\eqref{sdp:before-after} take $\widehat\Psi_1=X_1^{1/2}$ with its range as the memory.
The state just before $W_3$ is then
\[
 L_2\bigl(\ket\psi\otimes\dket U^{\otimes2}\bigr)
 =\ket\psi\otimes\frac{(P_-\otimes I)\dket U^{\otimes2}}{\sqrt{\binom d2}}
 =\ket\psi\otimes\ket{u_U^-} .
\]
Since $\rho_{\Lambda_-}(U)=\det(U)^d\bigwedge^2 U$, the second condition and \cref{end:lem:memory} give final memory $\det(U)^d\ket{u_U^-}$ in a fixed encoding with all other registers reset.
Thus $W_3,\ldots,W_N$ implement~\eqref{choi:catalysis} with $\ket{u_U^-}$ in place of $\ket{u_U}^{\otimes2}$ using $N-3=d^2-1$ queries.

\emph{Constructing the flow.}
Take the blocks $[1]$ on $\square$ and $(1,1)$ and zero on $(2)$.
The two edge equations of \cref{red:ex:small} force the scalars in~\eqref{choi:reset-ends}.
By~\eqref{flow:block-masses}, the masses after level two are $2/3$ at $(1,2)$ and $1/3$ at $(3,1)$.
Their third moment is $-2$ and stays fixed by~\eqref{flow:moments} since $\Energy_2=1$ exhausts the budget~\eqref{lb:budget}.
The four masses~\eqref{choi:sigma} have third moment $2/d$, so we replace $1/d$ by $-1$ there.
The resulting distribution $\sigma_k^-$ has Cauchy transform
\[
 \widehat\sigma_k^-(z)=\frac{z}{x-1}+\frac{z-2}{(x-1)(x-k^2)},\qquad x\coloneqq z^2 .
\]
The masses after level two give $\sigma_2^-$.
At $k=d$ the physical masses are precisely~\eqref{end:four} for $\varepsilon=-1$, so items~(iii) and~(iv) of \cref{end:prop:signs} finish the flow on $\Lambda_-$.

The same substitution in~\eqref{choi:shell-data} would give $g_3=-8$.
Instead we pass directly from $k=2$ to $k=4$ with four blocks,
\begin{equation}\label{choi:reset-start}
\begin{array}{c|cccc}
 \beta &(2,1^2)&(3,2,1^2)&(4,3,2,1)&(4^2,3,2)\\ \hline
 q_\beta(z)&8&(z-4)^2+32&\tfrac12\bigl[(2z^2-2z-23)^2+209\bigr]&(z+3)^2+32 .
\end{array}
\end{equation}
Summing over these diagrams in~\eqref{flow:stieltjes} gives
\[
 \sum_{\beta}\frac{q_\beta(z)}{Q_\beta(z)}
 =\frac{12(z-2)}{(x-1)(x-4)(x-16)}
 =\widehat\sigma_4^-(z)-\widehat\sigma_2^-(z) .
\]
The residues give the total mass at each content.
The first block empties both initial cells.
The second empties $(1,3)$ and $(2,2)$, withdrawing $1/5$ and $2/3$, respectively.
Only the contents $\pm1$ still occur twice.
The last block emits the full masses $8/15$ and $2/5$ of $\sigma_4^-$ at the new cells $(3,4)$ and $(4,3)$.

For $4\leq k<d$, put $K\coloneqq k+1$ and use the diagrams $\Gamma_{k-1}^\circ,\ldots,\Gamma_2^\circ,\Gamma_1$ of~\eqref{con:diagrams}.
Only $\Gamma_1$ emits at the new cells $(k,K)$ and $(K,k)$.
By~\eqref{con:one} their required masses fix $q_{\Gamma_1}(\pm1)=3(K^2-2\pm2)$.
Choose the remaining quadratic coefficient to be $k-1$ and set
\begin{equation}\label{choi:reset-shell}
\begin{aligned}
 q_{\Gamma_1}(z)&\coloneqq (k-1)z^2+6z+(k+2)(3k-1),\qquad
 q_{\Gamma_j^\circ}(z)\coloneqq(2j+1)V_k^\circ(z)\quad(2\leq j<k),\\
 V_k^\circ(z)&\coloneqq\frac{(2k+1)z(z-2)(x-4)-(x-k^2)q_{\Gamma_1}(z)}{k^2-4} .
\end{aligned}
\end{equation}
The partial fractions in~\eqref{con:telescope} hold for any polynomial.
With $D\coloneqq z(x-1)(x-K^2)$, the change in the transform is
\[
 \frac{V_k^\circ(z)}{D}\left(\frac1{x-k^2}-\frac1{x-4}\right)+\frac{q_{\Gamma_1}(z)}{D(x-4)}
 =\frac{(2k+1)z(z-2)}{D(x-k^2)}
 =\widehat\sigma_K^-(z)-\widehat\sigma_k^-(z).
\]
Again, only $\pm1$ occur at two cells each, and we have already fixed the new masses there.

The choice $k-1$ lets us complete the square,
\begin{equation}\label{choi:reset-square}
 (k-2)V_k^\circ(z)=
 \left(z(z-2)-\frac{3k+2}{2}\right)^2
 +(k^2-3k-3)z^2+k^2(3k-1)-\frac{(3k+2)^2}{4} .
\end{equation}
For $k\geq4$, we have $k^2-3k-3\geq1$ and $3k+2<4k$, and $q_{\Gamma_1}$ has negative discriminant.
Thus \cref{flow:prop:block} gives positive semidefinite blocks.
All nonzero inner blocks form a chain inside $\Lambda_-$, so \cref{flow:cor:chain} supplies the scalars.
The resulting family satisfies~\eqref{choi:reset-ends} and attains~\eqref{choi:clean-cost}.
\end{proof}

For a reusable catalyst prepared with two queries and returned after each inversion with $d^2-1$ queries, taking $r=2$ in~\eqref{choi:clean-cost} proves that the stated reset costs are optimal.
For a single qutrit inversion, \cref{intro:thm:main} gives eleven queries including the reset.

\section{A direct flow for exact inversion}\label{app:perfect-flow}

For $d\geq3$ we can simplify the construction of \cref{con:subsec:chain} when the memory need not be reset.
There we had to suppress one of the two ways of adding two cells to the $d\times d$ square.
Here we use both ways with equal probability.
This lets us spend the entire energy budget~\eqref{lb:budget} at level three and use an affine polynomial for every interference step.

\begin{proposition}[A perfect flow]\label{j:prop:flow}
For every $d\geq2$ there is an explicit flow of fidelity one with $n=d^2+1$ queries.
For $d\geq3$ the flow assigns probability $1/2$ to each of the two final diagrams
\[
 \Lambda_+\coloneqq(d+2,d^{d-1}),\qquad \Lambda_-\coloneqq(d+1,d+1,d^{d-2}) .
\]
\end{proposition}

\begin{proof}
Assume first that $d\geq3$.
We specify the amplitudes, edge probabilities and transport amounts of \cref{flow:def} directly.

\paragraph{One polynomial per vertex.}
Recall that $P_\eta$ and $Q_\eta$ in~\eqref{flow:corner-polys} have as roots the removable contents and all corner contents of $\eta$, respectively.
For an affine polynomial $\phi_\eta$ with $\deg\phi_\eta<|\RC(\eta)|$, set
\begin{equation}\label{j:amplitude}
 \boxed{\displaystyle
 \braket{a}{h_\eta}\coloneqq \sqrt{w^+_{\eta-a\to\eta}}\,
                 \frac{\phi_\eta(c_a)}{P_\eta'(c_a)} .}
 \qquad
 \bra y\Racah_\eta\ket{h_\eta}=\sqrt{w^+_{\eta\to\eta+y}}\,
                 \frac{\phi_\eta(c_y)}{P_\eta(c_y)} .
\end{equation}
The second identity follows from~\eqref{flow:local-map} by expanding $\phi_\eta(z)/P_\eta(z)$ in partial fractions at the removable contents $c_a$ and evaluating at the addable content $c_y$.
By \cref{flow:lem:plancherel}, the signed change in probability at a corner $b$ is
\begin{equation}\label{j:delta}
 \Delta_\eta(b)\coloneqq \left(1+\frac{c_b}{d}\right)\frac{|\phi_\eta(c_b)|^2}{Q_\eta'(c_b)} .
\end{equation}
It is the probability emitted at an addable cell or the negative of the probability withdrawn at a removable cell.
The formal cell of content $-d$ contributes zero.

\paragraph{Working back from the final diagrams.}
Let $\kappa_d$ be the $d\times d$ square missing $f\coloneqq (d,d)$ and set $E\coloneqq \kappa_d+(1,d+1)$.
Write $g_+\coloneqq (1,d+2)$ and $g_-\coloneqq (2,d+1)$, so $\Lambda_\varepsilon=E+f+g_\varepsilon$ for $\varepsilon=\pm1$.
Each $\Lambda_\varepsilon$ has two parents.
Removing $d$ full columns leaves the symmetric or antisymmetric square, so $s(\Lambda_\varepsilon)=d(d+\varepsilon)/2$ and $s(E+f)=d$.
The reverse weights~\eqref{prob:weights} sum to one since $\Lambda_\varepsilon$ has $d$ rows.
Thus the target~\eqref{prob:perfect} at level $N=d^2+2$ is
\begin{equation}\label{j:terminal}
 p_{E+f,\Lambda_\varepsilon}=u_\varepsilon,\qquad
 p_{E+g_\varepsilon,\Lambda_\varepsilon}=\tfrac12-u_\varepsilon,\qquad
 u_\varepsilon\coloneqq \frac{1}{d(d+\varepsilon)} .
\end{equation}
At $E$ we therefore need to emit $u_\varepsilon$ at $g_\varepsilon$ and the remaining $1-u_+-u_-=(d^2-3)/(d^2-1)$ at $f$.
We seek an affine amplitude $\phi_E$, so $|\phi_E(z)|^2$ is a polynomial of degree at most two for real $z$.
The three physical outputs have contents $0,d-1,d+1$.
Substituting their required probabilities and $Q_E(z)=z(z^2-1)(z^2-d^2)((z-d)^2-1)$ into~\eqref{j:delta} gives
\[
 |\phi_E(0)|^2=d^2(d^2-3),\qquad
 |\phi_E(d\pm1)|^2=2d(d\pm2).
\]
These three values determine the polynomial uniquely.
Completing the square gives the following choice of amplitude,
\begin{equation}\label{j:end}
 |\phi_E(z)|^2=[d(z-d)+2]^2+d^2-4,\qquad
 \boxed{\phi_E(z)\coloneqq d(z-d)+2+\mathrm i\sqrt{d^2-4}.}
\end{equation}
Evaluating~\eqref{j:delta} at the three removable cells of $E$ now gives the required inputs,
\[
\renewcommand{\arraystretch}{1.5}
\begin{array}{c|cc|cc}
 &\multicolumn{2}{c|}{\text{withdrawn}}&\multicolumn{2}{c}{\text{emitted}}\\
 c_b & d & \pm1 & 0 & d\pm1\\ \hline
 \text{probability}&\dfrac1{d^2-1}&
 \left(1\pm\dfrac1d\right)\dfrac{d^2-2}{2(d^2-1)}&
 \dfrac{d^2-3}{d^2-1}&\dfrac1{d(d\pm1)}
\end{array}
\]
The last two columns give the desired outputs, and the first two show what the last square must supply.

\paragraph{Growing the square.}
The withdrawals at $E$ agree with the four-cell distribution~\eqref{con:four} for $k=d$ and $t=1$, after converting masses to probabilities.
This fixes the parameter for every smaller square.
For $2\leq k\leq d$ the target probability at a pending cell $b$, summed over backgrounds, is
\begin{equation}\label{j:profile}
 p^{(k)}(b)\coloneqq \left(1+\frac{c_b}{d}\right)
 \begin{cases}
 (k^2-2)/[2(k^2-1)] & b=(k-1,k),\ (k,k-1),\\
 1/[2(k^2-1)] & b=(1,k+1),\ (k+1,1).
 \end{cases}
\end{equation}
At $k=d$ the cell $(d+1,1)$ has zero probability.
At $k=2$ the formula describes an intermediate calculation within a single interference step.
We start with $\phi_\square\coloneqq 1$.
For $2\leq k<d$, put $K\coloneqq k+1$ and enlarge the $k\times k$ square missing $(k,k)$ along the chain of~\eqref{con:diagrams},
\[
 \kappa_k,\ \Gamma_{k-1}^\circ,\ldots,\Gamma_2^\circ,\ \Gamma_1,
 \qquad
 \Gamma_j^\circ=\kappa_k\cup\{(r,K),(K,r):1\leq r\leq k-j\},\quad
 \Gamma_1=\Gamma_1^\circ+(k,k).
\]
For $k=2$ we go directly from $\kappa_2$ to $\Gamma_1$.
Keeping $(k,k)$ empty lets us withdraw from the old pair of contents $\pm1$ until we can emit at the new pair $(k,K),(K,k)$.

\Needspace{7\baselineskip}
Set $a_k\coloneqq 3-2/k$ and $U_k(z)\coloneqq K\sqrt{a_k}+\mathrm i z\sqrt{2k+1-a_k}$.
Both square roots are real.
Use
\begin{equation}\label{j:shell}
 \boxed{\begin{aligned}
 \phi_{\kappa_k}(z)&\coloneqq \sqrt{a_k}+\mathrm i z\,\delta_{k,2},\\
 \phi_{\Gamma_j^\circ}(z)&\coloneqq \sqrt{2j+1}\,U_k(z)\qquad(2\leq j<k),\\
 \phi_{\Gamma_1}(z)&\coloneqq U_k(z).
 \end{aligned}}
\end{equation}
Set all unspecified amplitudes to zero.

To check the probabilities, observe that $|\phi_\eta(z)|^2$ for real $z$ gives exactly~\eqref{con:shell} at $t=1$.
The first split gives $(1\pm1/d)/2$ at contents $\pm1$.
The $z^2$ term in $|\phi_{\kappa_2}(z)|^2=2+z^2$ subtracts $(1\pm1/d)/6$ there and adds $(1\pm2/d)/6$ at $\pm2$, giving $p^{(2)}$ before we count the constant term.
For each shell, putting $x=z^2$ in~\eqref{con:telescope} gives
\[
 \frac{a_k}{Q_{\kappa_k}(z)}
 +\sum_{j=2}^{k-1}\frac{|\phi_{\Gamma_j^\circ}(z)|^2}{Q_{\Gamma_j^\circ}(z)}+\frac{|\phi_{\Gamma_1}(z)|^2}{Q_{\Gamma_1}(z)}
 =\frac{z}{x-1}\left(\frac1{x-K^2}-\frac1{x-k^2}\right).
\]
Multiplying by $1+z/d$ and taking residues gives $p^{(K)}-p^{(k)}$ grouped by content.
Only $\pm1$ occur at two positions each.
At the new positions, $\Gamma_1$ alone emits $(1\pm1/d)|U_k(1)|^2/[6(K^2-1)]$ by~\eqref{con:one}.
Since $|U_k(1)|^2=3(K^2-2)$, this accounts for the entire new pair and leaves zero at the old pair.
The shells therefore supply exactly the inputs at $E$.

\paragraph{Transport.}
For each pending cell $b$, match emissions to withdrawals in increasing order of level, splitting amounts as needed.
Include the initial unit at $(1,1)$ as an emission and the targets~\eqref{j:terminal} as withdrawals.
The balances just proved ensure that the totals agree.
All active vertices form a chain contained in both final diagrams.
An emitter $\eta$ omits $b$ and a receiver $\nu$ contains it, so $\eta\subseteq\nu-b$.
Fill the gaps in the chain in row order and, on the path from $\eta$ to $\nu$, skip the step that adds $b$.
This leaves $b$ addable throughout because it is removable from $\nu$.
Carry the matched amount along this path by the moves~\eqref{prob:move}.
Summing the amounts that leave $\beta\to\lambda$ by adding $z$ gives $t_{\beta\to\lambda}(z)$, and summing all amounts on the edge gives $p_{\beta\lambda}$.

In particular, at $E$ we carry $g_\varepsilon$ by adding $f$, and carry $f$ in amounts $1/2-u_\varepsilon$ by adding $g_\varepsilon$.
This gives~\eqref{j:terminal}, so each diagram contributes $1/2$ to the fidelity in~\eqref{flow:fidelity} (\cref{j:fig:diamonds}).

\begin{center}
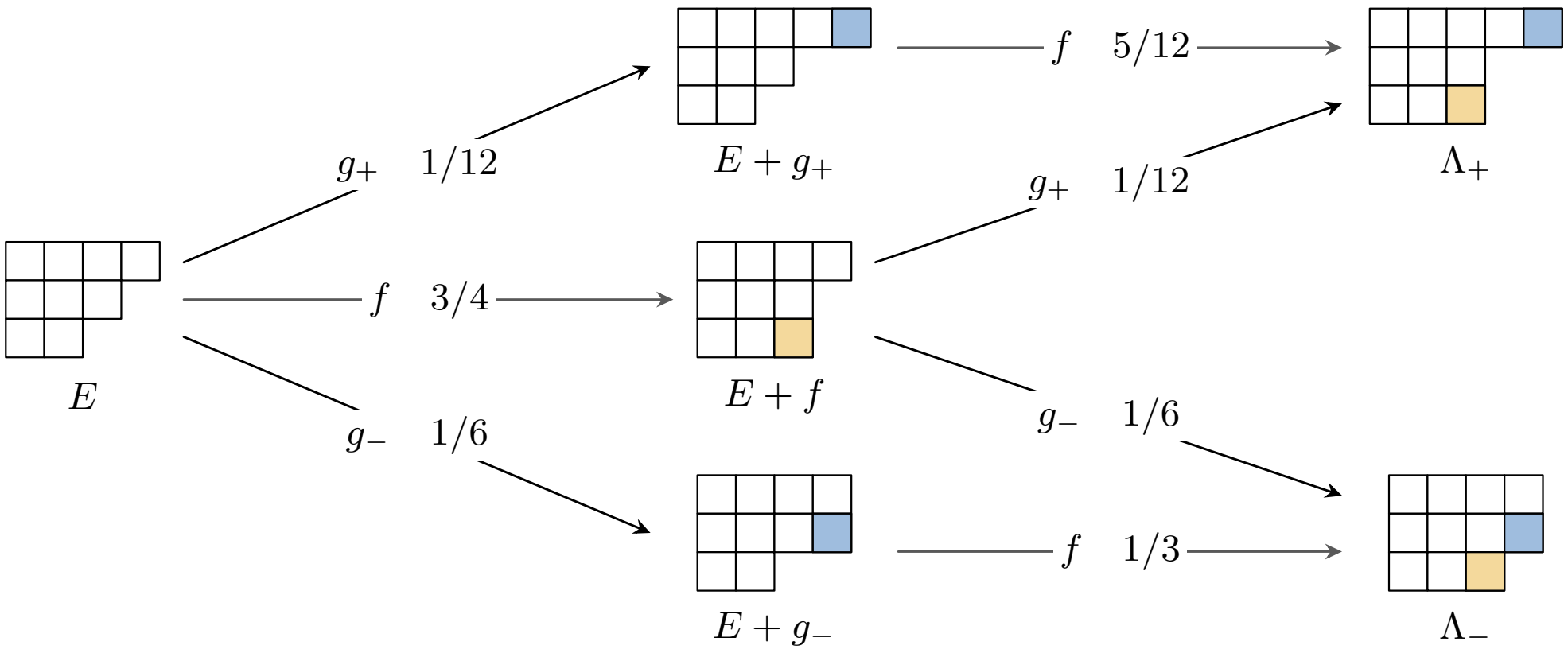

\begin{minipage}{\linewidth}
\centering
\begin{tikzpicture}[inv figure,x=1cm,y=1cm]
  \foreach \x/\y/\width/\lengths/\name in {
    0/0/4/{4,3,2}/E,
    5.75/1.94/5/{5,3,2}/{E+g_+},
    5.75/0/4/{4,3,3}/{E+f},
    5.75/-1.94/4/{4,4,2}/{E+g_-},
    11.5/1.94/5/{5,3,3}/{\Lambda_+},
    11.5/-1.94/4/{4,4,3}/{\Lambda_-}}{
    \begin{scope}[shift={(\x-.16*\width,\y+.48)},x=.32cm,y=.32cm]
      \expandafter\InvDiagram\expandafter{\lengths}
      \ifdim\x pt>0pt
        \ifdim\y pt>0pt \InvCell{inv marked}{1}{5}{}\fi
        \ifdim\y pt<0pt \InvCell{inv marked}{2}{4}{}\fi
        \ifdim\x pt>10pt \InvCell{inv secondary}{3}{3}{}\fi
        \ifdim\y pt=0pt \InvCell{inv secondary}{3}{3}{}\fi
      \fi
    \end{scope}
    \node[inv label] at (\x,\y-.80) {$\name$};
  }
  \foreach \side/\sign/\prob/\share in {1/+/{1/12}/{5/12},-1/-/{1/6}/{1/3}}{
    \draw[inv arrow] (.84,.31*\side) -- (4.72,1.94*\side)
      node[midway,inv label,fill=white] {$g_{\sign}\quad\prob$};
    \draw[inv arrow] (6.59,.31*\side) -- (10.47,1.63*\side)
      node[midway,inv label,fill=white] {$g_{\sign}\quad\prob$};
    \draw[inv secondary arrow] (6.78,2.095*\side) -- (10.47,2.095*\side)
      node[midway,inv label,fill=white] {$f\quad\share$};
  }
  \draw[inv secondary arrow] (.84,0) -- (4.91,0)
    node[midway,inv label,fill=white] {$f\quad 3/4$};
\end{tikzpicture}%
\captionof{figure}{The last two steps of the flow for $d=3$.
Each edge shows the pending cell and its probability.
The $3/4$ at $f$ splits into $5/12$ and $1/3$, while the probabilities at $g_+$ and $g_-$ stay fixed.
Each final diagram receives $1/2$.}
\label{j:fig:diamonds}
\end{minipage}
\end{center}

\paragraph{Qubits.}
For $d=2$, the optimal four-query flow is in \cref{lb:prop:qubit}.
For five queries, take $\braket{(1,1)}{h_\square}\coloneqq 1$ and transport the split $(3/4,1/4)$ across the first diamond to $(2,1)$.
In decreasing content order use
\[
 \ket{h_{(2,1)}}\coloneqq \tfrac12\begin{pmatrix}\sqrt3\\-1\end{pmatrix},\qquad
 \ket{h_{(3,2)}}\coloneqq \tfrac12\begin{pmatrix}-1\\\sqrt3\end{pmatrix},\qquad
 \Racah_{(2,1)}=\Racah_{(3,2)}=\tfrac12\begin{pmatrix}\sqrt3&1\\-1&\sqrt3\end{pmatrix}.
\]
The first vertex emits $(1/4,3/4)$, which we transport across the next diamond to $(3,2)$.
The second sends probability one to $(3,3)$, whose unique parent has reverse weight one.
\end{proof}

\paragraph{Why the final diagram matters.}
For $d\geq3$ both constructions release the inverted state after $d^2+1$ queries, at level $N=d^2+2$.
By \cref{circ:prop:reset}, the reset cost is the number of cells needed to complete the widest occupied diagram to a rectangle with $d$ rows.
The equal split puts positive weight on $\Lambda_+$, of width $d+2$, so the reset takes $d(d+2)-N=2d-2$ further queries.
The construction of \cref{con:thm} uses only $\Lambda_-$, of width $d+1$, and hence needs just $d(d+1)-N=d-2$ further queries.

\Needspace{34\baselineskip}
\section{Haar-average fidelity and diamond-norm error}\label{diamond:sec}

Recall from \cref{sdp:subsec:setup} that an $n$-query circuit implements an isometry $W(U)$ with final memory $\mathcal M_N$, where $N=n+1$.
Write $\mathcal U(\sigma)\coloneqq U\sigma U^\dagger$ and let $\mathcal C_U(\sigma)\coloneqq \Tr_{\mathcal M_N}[W(U)\sigma W(U)^\dagger]$ be the output channel.
For $d\geq2$ and $n\geq0$, the minimum worst-case error and the optimal Haar-average entanglement fidelity $\Fopt_{n,d}$ satisfy
\begin{equation}\label{diamond:opt}
 \boxed{\displaystyle
 \min_W\max_{U\in\U(d)}\frac12\|\mathcal C_U-\mathcal U^{-1}\|_\diamond
 =1-\Fopt_{n,d}.}
\end{equation}
Quintino and Ebler~\cite[Theorem~2]{QE2022deterministic} showed that symmetrizing an inverter preserves its Haar-average fidelity and leaves only depolarizing noise.
For the depolarizing channel $\sigma\mapsto\eta\sigma+(1-\eta)I/d$, the diamond distance to the identity is $(1-\eta)(1-d^{-2})$~\cite[Eq.~(5.9) in the arXiv version]{MGE2012benchmarking}.
This is precisely its entanglement infidelity~\cite[proof of Lemma~2]{YRC2020programming}.
We derive~\eqref{diamond:opt} directly from the symmetry of the Gram matrix.

Half the diamond norm of the channel difference is the largest difference in acceptance probabilities over all inputs with a reference and all binary tests.
Apply $\mathcal U$ followed by the candidate inverse to one half of the maximally entangled state $\Phi\coloneqq\dproj I/d$, then project onto $\Phi$.
The ideal inverse passes with probability one, while $\mathcal C_U$ passes with probability $f_U(W)$ by~\eqref{sdp:fidelity}.
Hence
\[
 1-f_U(W)\leq\tfrac12\|\mathcal C_U-\mathcal U^{-1}\|_\diamond .
\]
Averaging over $U$ proves the lower bound in~\eqref{diamond:opt}.

The maximally entangled test is optimal for every $U$ if the final Gram matrix $X_n=\widehat{\Psi}_n^\dagger\widehat{\Psi}_n$ is invariant under~\eqref{red:action}.
Indeed, $(B^\dagger\otimes I)W(AUB^\dagger)A$ has coefficient operator $\widehat{\Psi}_nR_n(A,B)$ by~\eqref{sdp:coefficient}, hence the same Gram matrix as $W$.
The two coefficient operators differ only by a unitary on the memory, so $\mathcal C_{AUB^\dagger}=\mathcal B\circ\mathcal C_U\circ\mathcal A^{-1}$.
Taking $U=I$ and then $B=I$ or $B=A$ shows that $\mathcal C_A\circ\mathcal A=\mathcal C_I$ and that $\mathcal C_I$ commutes with every unitary conjugation.

Thus the normalized Choi state $J\coloneqq \operatorname{Choi}(\mathcal C_I)/d$ commutes with every $\overline A\otimes A$.
Since $\dket I$ spans the common fixed space, it is an eigenvector of $J$.
Its eigenvalue is $\Tr(J\Phi)=f_U(W)=f(W)$.
Consequently
\[
 J-f(W)\Phi\succeq0,\qquad
 \Tr_{\mathcal Y_N}\bigl[J-f(W)\Phi\bigr]=(1-f(W))I/d .
\]
Hence $\mathcal C_I=f(W)\,\mathrm{id}+(1-f(W))\mathcal D$ for some channel $\mathcal D$.
By unitary invariance and the bound $\|\mathcal D-\mathrm{id}\|_\diamond\leq2$,
\[
 \tfrac12\|\mathcal C_U-\mathcal U^{-1}\|_\diamond
 =\tfrac12\|\mathcal C_I-\mathrm{id}\|_\diamond
 \leq1-f(W).
\]
An invariant optimum exists by \cref{red:lem:program}, proving~\eqref{diamond:opt}.

\clearpage
\section{Flows for parallel, sequential and general strategies}\label{app:models}

An $n$-slot strategy $\mathfrak S$ transforms $n$ channels into one channel.
Slot $j$ accepts a channel $\Phi_j\colon\reg I_j\to\reg O_j$.
Write $\reg I^n\coloneqq\reg I_1\cdots\reg I_n$ and $\reg O^n\coloneqq\reg O_1\cdots\reg O_n$ for the input and output registers of all slots.
The resulting channel $\mathfrak S[\Phi_1,\ldots,\Phi_n]$ acts from the external input $\reg P$ to the external output $\reg R$.
All these registers have dimension $d$, and the strategy may use auxiliary memory of arbitrary finite dimension.
We follow Quintino and Ebler~\cite[Definitions~2--4]{QE2022deterministic}.

\paragraph{Parallel circuits ($\mathrm{PAR}$).}
An encoder $\mathcal E\colon\reg P\to\reg I^n\reg M$ prepares all slot inputs and a memory $\reg M$ before any query.
A decoder $\mathcal D\colon\reg O^n\reg M\to\reg R$ receives all slot outputs and the memory~\cite[Theorem~1]{CDP2008supermaps},
\[
 \mathfrak S[\Phi_1,\ldots,\Phi_n]
 =\mathcal D\circ(\Phi_1\otimes\cdots\otimes\Phi_n\otimes\mathrm{id}_{\reg M})\circ\mathcal E .
\]

\paragraph{Sequential circuits ($\mathrm{SEQ}$).}
The quantum comb formalism~\cite{CDP2008architecture,CDP2009framework} allows a fixed order $1,\ldots,n$ with memory between queries.
After slot $j<n$, the channel $\mathcal E_{j+1}\colon\reg O_j\reg M_j\to\reg I_{j+1}\reg M_{j+1}$ can use the output of that slot to prepare the next input.
With an initial encoder $\mathcal E_1$ and a final decoder $\mathcal E_{n+1}$, the circuit of \cref{sdp:subsec:setup} gives
\[
 \mathfrak S[\Phi_1,\ldots,\Phi_n]
 =\mathcal E_{n+1}\circ(\Phi_n\otimes\mathrm{id}_{\reg M_n})\circ\mathcal E_n
 \circ\cdots\circ(\Phi_1\otimes\mathrm{id}_{\reg M_1})\circ\mathcal E_1 .
\]
Storing the unused inputs and the previous outputs in memory realizes any parallel circuit in this form.

\paragraph{General processes ($\mathrm{GEN}$).}
The general model includes all fixed-order circuits and also allows processes with indefinite causal order~\cite{OCB2012correlations,CDPV2013causal}.
A strategy is specified by a positive semidefinite operator $X$ on $\reg P\reg I^n\reg O^n\reg R$, the transpose of its process Choi matrix.
With $C_j\coloneqq\operatorname{Choi}(\Phi_j)$ in the convention of~\eqref{pre:choi}, the output is defined by
\[
 \operatorname{Choi}\bigl(\mathfrak S[\Phi_1,\ldots,\Phi_n]\bigr)^{\mathsf T}
 \coloneqq\Tr_{\reg I^n\reg O^n}\Bigl[X\Bigl(I_{\reg P\reg R}\otimes\bigotimes_{j=1}^n C_j\Bigr)\Bigr].
\]
Positivity of $X$ ensures complete positivity of the output.
For determinism we require trace preservation for \emph{every} tuple of channels~\cite[Definition~4]{QE2022deterministic}.
Tracing out the external output $\reg R$ gives the marginal $M\coloneqq\Tr_{\reg R}X$ on $\reg P\reg I^n\reg O^n$.
Trace preservation is equivalent to
\[
 \Tr_{\reg I^n\reg O^n}\Bigl[M\Bigl(I_{\reg P}\otimes\bigotimes_{j=1}^n C_j\Bigr)\Bigr]=I_{\reg P}
 \qquad(C_j\succeq0,\ \Tr_{\reg O_j}C_j=I_{\reg I_j}).
\]
Parallel and sequential circuits satisfy this condition automatically.
For example, with two slots, $\mathfrak S[\mathrm{id},\Phi]$ must be a channel even if $\Phi$ discards its input and prepares $I/d$.
There is no requirement to invert either channel in this example.

\paragraph{Inversion fidelity.}
To evaluate a strategy, we draw a single Haar-random $U$ and place the same channel $\mathcal U(\sigma)\coloneqq U\sigma U^\dagger$ in every slot.
We compare the resulting channel with $\mathcal U^{-1}$ using the entanglement fidelity of~\eqref{sdp:fidelity},
\[
 f(\mathfrak S)\coloneqq\frac1{d^2}\int_{\U(d)}
 \dbra{U^\dagger}\operatorname{Choi}\bigl(\mathfrak S[\mathcal U,\ldots,\mathcal U]\bigr)
 \dket{U^\dagger}\,\mathrm dU .
\]

\paragraph{Normalization in the general model.}
For a register $\reg A$, write $\mathcal D_{\reg A}(M)\coloneqq (I_{\reg A}/\dim\mathcal A)\otimes\Tr_{\reg A}M$, with the factors restored to their original order.
In terms of $X$ and its marginal $M=\Tr_{\reg R}X$, the general process constraints are
\begin{equation}\label{models:normalization}
 X\succeq0,\qquad
 \mathcal L(M)=I/d^n,\qquad
 \mathcal L\coloneqq\prod_{j=1}^n
 \bigl(\mathrm{id}-\mathcal D_{\reg O_j}+\mathcal D_{\reg I_j\reg O_j}\bigr).
\end{equation}
Indeed, the Choi matrices of channels on one slot span $\RR I+\ker\Tr_{\reg O_j}$ in the Hermitian operators, since $I/d$ admits small perturbations in every direction of the kernel.
The $j$th factor in $\mathcal L$ is the orthogonal projection onto this span.
Thus~\eqref{models:normalization} imposes exactly the same normalization as $I/d^n$ on every product of channels.

\Needspace{10\baselineskip}
\subsection{Constraints on the final edges}

For a strategy in any of the three models, let $X$ be the transpose of its process Choi matrix.
Tracing out the external output $\reg R$ gives the marginal $M$ on $\reg P\reg I^n\reg O^n$.
In the notation of \cref{sdp:subsec:setup}, $\reg P=\reg X_1$, $\reg I_j=\reg Y_j$, $\reg O_j=\reg X_{j+1}$ and $\reg R=\reg Y_{n+1}$.
Let $\Pi$ project onto $\mathcal X_1\otimes\mathcal Q_n$, the subspace fixed by permutations of the $n$ slot pairs.
For each final edge $\beta\to\nu$ with $\beta\vdash_d n$, the basis~\eqref{red:edge} gives the edge projector and the joint probability of parent $\beta$ and child $\nu$,
\begin{equation}\label{models:edge}
 M\coloneqq\Tr_{\reg R}X,\qquad
 \Pi_{\beta\to\nu}\coloneqq
 \sum_{u=1}^{s(\nu)}\sum_{v=1}^{s(\beta)}
 \proj{E_n^{\nu|\beta}(u,v)},\qquad
 p_{\beta\nu}\coloneqq\frac{d_\beta}{d\,s(\beta)}
       \Tr(\Pi_{\beta\to\nu}M).
\end{equation}
Here $s(\nu)=\dim\mathcal W_\nu$, $d_\beta=\dim\mathcal S_\beta$ and $\sum_{\beta\to\nu}\Pi_{\beta\to\nu}=\Pi$.
Testing $M$ on identical unitary channels and tracing out $\reg P$ gives $\sum_{\beta\to\nu}p_{\beta\nu}=1$ by Schur orthogonality in~\eqref{red:query},
\[
 I_{\reg P}\otimes\int_{\U(d)}(\dproj U)^{\otimes n}\,\mathrm dU
 =\sum_{\beta\to\nu}\frac{d_\beta}{s(\beta)}\,\Pi_{\beta\to\nu}.
\]

Sequential circuits and general processes obey the same two balance equations.
At level $i$, let $B_\beta$ be a Hermitian matrix indexed by the removable cells of $\beta\vdash_d i$.
For each edge $\gamma\to\beta$, let $t_{\gamma\to\beta}(z)$ be the real coefficient of the scalar move~\eqref{prob:move}.
With the Racah isometry $\Racah_\beta$ of~\eqref{flow:local-map}, the balances for $a\in\RC(\beta)$ and $y\in\AC_d(\beta)$ are
\[
 \begin{aligned}
 p_{\beta-a,\beta}
 &=B_\beta[a,a]+\sum_{z\in\AC_d(\beta-a)\setminus\{a\}}t_{\beta-a\to\beta}(z),\\
 p_{\beta,\beta+y}
 &=(\Racah_\beta B_\beta\Racah_\beta^{\mathsf T})[y,y]
 +\sum_{z\in\RC(\beta+y)\setminus\{y\}}t_{\beta-z\to\beta+y-z}(z).
 \end{aligned}
\]
In the sequential model $B_\beta$ is the rescaled Gram matrix of~\eqref{prob:normalized}.
By \cref{flow:prop:block} we may take it real of rank at most two without changing either balance.
Thus $B_\beta=\operatorname{Re}(\proj{h_\beta})$ for a single complex ket $\ket{h_\beta}$, recovering~\eqref{prob:interference}.

For $n\geq1$, write $\gamma\to\beta\to\nu$ for the last two steps of a path through levels $n-1,n,n+1$.
In all three models we optimize over the final probabilities $p_{\beta\nu}$.
For general processes the incoming probabilities $p_{\gamma\beta}=s(\beta)d_\gamma/d^n$ are fixed, as for $n-1$ maximally mixed query inputs.
The outgoing probabilities $p_{\beta\nu}$ must all arise from a single family of matrices satisfying~\eqref{models:paths}--\eqref{models:transfer}.

\begin{theorem}[Three models of inversion]\label{flow:models}
Let $d\geq2$, $n\geq1$ and $N=n+1$.
With the weights~\eqref{prob:weights}, the following tests characterize the attainable final distributions $p$ in $\mathcal P_{\mathrm{PAR}}\subseteq\mathcal P_{\mathrm{SEQ}}\subseteq\mathcal P_{\mathrm{GEN}}$, respectively.
\begin{equation}\label{models:sets}
 \renewcommand{\arraystretch}{1.45}
 \begin{array}{c@{\quad}l}
 \toprule
 \text{Model}&\text{Constraint on the final probabilities}\\
 \midrule
 \mathrm{PAR}&
 p_{\beta\nu}=q_\beta w^+_{\beta\to\nu},\qquad
 q_\beta\coloneqq\displaystyle\sum_{\mu\in\beta+_d\square}p_{\beta\mu},\qquad
 \displaystyle\sum_{\beta\vdash_d n}q_\beta=1\\
 \mathrm{SEQ}&
 \text{balances at }i=1,\ldots,n,\qquad p_{\varnothing\square}=1,\qquad B_\beta\succeq0,\quad t\geq0\\
 \mathrm{GEN}&
 \text{balances at }i=n,\qquad p_{\gamma\beta}=\dfrac{s(\beta)d_\gamma}{d^n}
 \quad(\gamma\to\beta),\qquad B_\beta,t\text{ from~\eqref{models:paths} and~\eqref{models:transfer}}\\
 \bottomrule
 \end{array}
\end{equation}
With the fidelity matrix $K_{n,d}$ and vector $\ket{\sqrt p}$ of \cref{flow:thm:fidelity}, each model $\mathsf C$ has optimal fidelity
\begin{equation}\label{models:common}
 \boxed{\displaystyle
 \Fopt_{n,d}(\mathsf C)=\max_{p\in\mathcal P_{\mathsf C}}\bra{\sqrt p}K_{n,d}\ket{\sqrt p}
 =\max_{p\in\mathcal P_{\mathsf C}}\sum_{\nu\vdash_d N}
 \Bigl(\sum_{\beta\in\nu-\square}\sqrt{w^-_{\nu\to\beta}p_{\beta\nu}}\Bigr)^2 .}
\end{equation}
For $n=0$ all three models have $p_{\varnothing\square}=1$ and fidelity $1/d^2$.
\end{theorem}

For general processes, rank two still suffices for $B_\beta$, though its eigenvalues may have opposite signs (\cref{models:prop:rank}).

\paragraph{Which transfers are allowed?}
For the general model we keep two paths, one for the outputs and one for the inputs.
For each edge $\gamma\to\beta$ let $J_{\gamma\beta}\colon\mathcal S_\gamma\to\mathcal S_\beta$ append the last cell, $J_{\gamma\beta}\ket T\coloneqq\ket{T\to\beta}$.
For $\lambda\vdash_d n$ and $\nu\in\lambda+_d\square$ put $V_{\lambda\nu}\coloneqq\varphi_\nu((n,n+1))J_{\lambda\nu}$.
Thus $V_{\lambda\nu}$ appends the last output and moves $\reg P$ back to the last position by~\eqref{pre:swap}.
Write $\operatorname{Av}_{\nu\beta}$ for the average of conjugation by $\varphi_\nu(\sigma)\otimes\varphi_\beta(\sigma)$ over $\sigma\in S_n$, fixing the last label in $\nu$.

Choose Hermitian matrices $H^{\lambda\beta}$ on $\mathcal S_\lambda\otimes\mathcal S_\beta$ for $\lambda,\beta\vdash_d n$.
The two conditions on pairs of paths are
\begin{equation}\label{models:paths}
 \boxed{\begin{aligned}
 \sum_{\mu\in\gamma+_d\square}w^+_{\gamma\to\mu}
 (I\otimes J_{\gamma\mu})^\dagger H^{\beta\mu}(I\otimes J_{\gamma\mu})
 &=I &&(\beta\vdash_d n,\ \gamma\vdash_d n-1),\\
 R^{\nu\beta}\coloneqq\operatorname{Av}_{\nu\beta}\!
 \left[\sum_{\lambda\in\nu-\square}
 (V_{\lambda\nu}\otimes I)H^{\lambda\beta}(V_{\lambda\nu}\otimes I)^\dagger\right]
 &\succeq0 &&(\nu\vdash_d N,\ \beta\vdash_d n).
 \end{aligned}}
\end{equation}
Positivity is imposed after averaging over slots, even for pairs $\nu,\beta$ with no edge between them.
For any edge $\beta\to\nu$, pair equal paths as in~\eqref{red:edge} to define $\ket{v_{\nu|\beta}}$.
On the final edges this gives
\begin{equation}\label{models:read}
 \ket{v_{\nu|\beta}}\coloneqq\frac1{\sqrt{d_\beta}}\sum_{T\in\SYT(\beta)}\ket{T\to\nu}\otimes\ket T,
 \qquad
 p_{\beta\nu}=\frac{s(\nu)d_\beta}{d^{n+1}}\bra{v_{\nu|\beta}}R^{\nu\beta}\ket{v_{\nu|\beta}}\quad(|\beta|=n).
\end{equation}

Equations~\eqref{models:paths} and~\eqref{models:read} suffice to test $p$.
To recover the transfers, for each common parent $\gamma$ of $\beta,\mu$ put
\[
 \ket{r_\gamma^{\beta\mu}}\coloneqq
 \sqrt{\frac{s(\beta)w^+_{\gamma\to\mu}}{d^n}}
 \sum_{T\in\SYT(\gamma)}\ket{T\to\beta}\otimes\ket{T\to\mu}.
\]
Then
\begin{equation}\label{models:transfer}
 \begin{aligned}
 B_\beta[a,a']&=\bra{r_{\beta-a}^{\beta\beta}}H^{\beta\beta}\ket{r_{\beta-a'}^{\beta\beta}}
 &&(a,a'\in\RC(\beta)),\\
 t_{\gamma\to\beta}(z)&=\bra{r_\gamma^{\beta\mu}}H^{\beta\mu}\ket{r_\gamma^{\beta\mu}}
 &&(\mu=\gamma+z\ne\beta).
 \end{aligned}
\end{equation}
Taking the expectation of the first line of~\eqref{models:paths} in $\ket{v_{\beta|\gamma}}$ and multiplying by $s(\beta)d_\gamma/d^n$ gives the incoming balance for $p_{\gamma\beta}$.
The outgoing balance follows from the same swap as in the sequential case.

\begin{proof}[Proof of \cref{flow:models}]
Average $X$ over the basis changes~\eqref{red:action} and complex conjugation, preserving the model, score and probabilities~\eqref{models:edge}.
By~\eqref{red:unique}, the compression $\Pi M\Pi$ of $M=\Tr_{\reg R}X$ is scalar on each edge space of dimension $s(\nu)s(\beta)$.
Thus $p$ determines this compression,
\[
 \Pi M\Pi=\sum_{\beta\to\nu}
 \frac{d\,p_{\beta\nu}}{s(\nu)d_\beta}\,\Pi_{\beta\to\nu}.
\]

\emph{General processes.}
Averaging over slot permutations fixes the range of $\Pi$ pointwise, preserving $p$ and the score.
Write $\operatorname{Av}$ for this average.
For some Hermitian operator $H$ on $\reg P\reg I^n\reg O^{n-1}$, the averaged marginal has the form
\begin{equation}\label{models:signed}
 M=\frac1{d^n}\operatorname{Av}(H\otimes I_{\reg O_n})\succeq0,
 \qquad H=H^\dagger,\qquad \Tr_{\reg I_n}H=dI .
\end{equation}
Indeed, $d^n M-I\in\ker\mathcal L$ by~\eqref{models:normalization}.
Since $\mathcal L$ is a product of commuting orthogonal projections, its kernel is the sum of their kernels,
\[
 \ker\mathcal L=\sum_{j=1}^n\{A_j\otimes I_{\reg O_j}:\Tr_{\reg I_j}A_j=0\}.
\]
In the average we can relabel each distinguished slot $j$ as slot $n$.
Adding the relabelled $A_j$ to the identity gives $H$.
Conversely, the same kernel identity gives~\eqref{models:normalization} from~\eqref{models:signed}.
Every such $M$ admits the extension $X=M\otimes I_{\reg R}/d$.

Average $H$ over the two basis changes and use Schur--Weyl duality on $(\reg O_1,\ldots,\reg O_{n-1},\reg P)$ and $(\reg I_1,\ldots,\reg I_n)$.
Its blocks on the path spaces are precisely $H^{\lambda\beta}$, with identities on the Weyl modules.
Tracing out $\reg I_n$ on a branch $\gamma\to\mu$ multiplies the identity on $\mathcal W_\gamma$ by $s(\mu)/s(\gamma)$, by Schur's lemma and the trace.
Thus $\Tr_{\reg I_n}H=dI$ gives the first line of~\eqref{models:paths}.
Appending $I_{\reg O_n}$, swapping $\reg P$ and $\reg O_n$, and averaging gives the second line, with $R^{\nu\beta}$ the blocks of $d^nM$.
This proves~\eqref{models:read} by~\eqref{models:edge} in both directions.

The vector $\ket{v_{\nu|\beta}}$ is fixed by all simultaneous permutations, so its expectation is unchanged by the average.
For $\nu=\beta+y$, expanding the swap~\eqref{pre:swap} gives
\[
 \sqrt{\frac{s(\nu)d_\beta}{d^{n+1}}}(V_{\lambda\nu}^\dagger\otimes I)\ket{v_{\nu|\beta}}
 =
 \begin{cases}
 \displaystyle\sum_{a\in\RC(\beta)}\Racah_\beta[y,a]\ket{r_{\beta-a}^{\beta\beta}},&\lambda=\beta,\\
 \ket{r_{\beta-z}^{\lambda\beta}},&\lambda=\nu-z,\quad z\ne y .
 \end{cases}
\]
Here the factors follow from~\eqref{prob:diamond}.
Taking the quadratic forms with $H^{\lambda\beta}$ and summing over $\lambda$ gives the outgoing balance for general processes with~\eqref{models:transfer}.

\emph{Parallel circuits.}
Treating the slots as one joint channel gives $M=I_{\reg O^n}\otimes D$ with $D\succeq0$ and $\Tr_{\reg I^n}D=I_{\reg P}$ by the comb realization theorem~\cite{CDP2009framework}.
After averaging over bases and slot permutations this becomes
\[
 M=I_{\reg O^n\reg P}\otimes\sum_{\beta\vdash_d n}
 \frac{q_\beta}{s(\beta)d_\beta}\,\Pi^{\reg I^n}_\beta,\qquad
 q_\beta\geq0,\quad\sum_\beta q_\beta=1,
\]
where $\Pi^{\reg I^n}_\beta$ projects onto the Schur sector $\beta$ of the slot inputs.
Substitution in~\eqref{models:edge} gives $p_{\beta\nu}=q_\beta w^+_{\beta\to\nu}$ for any distribution $q$ of the parent.
For $q_\beta>0$, the conditional probability of $\nu$ given $\beta$ is therefore $w^+_{\beta\to\nu}$.

\emph{Sequential circuits.}
Write $X_n$ for the compression of $X$ to the range of $\Pi\otimes I_{\reg R}$.
For a sequential circuit this is the final Gram matrix $\widehat\Psi_n^\dagger\widehat\Psi_n$ by~\eqref{sdp:coefficient}.
Thus~\eqref{red:out} gives $p_{\beta\nu}=w^+_{\beta\to\nu}\sum_{\mu\in\beta+_d\square}G_N^{\nu\mu}[\beta,\beta]$.
Rescaling the Gram blocks and scalars as in the proof of \cref{flow:thm:fidelity} gives the sequential row of~\eqref{models:sets}.
Conversely, taking real parts preserves both balances since $\Racah_\beta$ is real, and undoing the rescaling recovers the Gram constraints~\eqref{eq:edge}.

\emph{Optimal output.}
In all three models the Haar operator $\Omega_n$ of~\eqref{sdp:payoff} gives the score $\Tr(\Omega_n X_n)$, since $\ket{\omega_n(U)}=\dket U^{\otimes n}\otimes\dket{U^{\mathsf T}}$ up to wire order.
The terminal bound~\eqref{lb:weighted} uses only $X_n\succeq0$ and $\Tr_{\reg R}X_n=\Pi M\Pi$.
The maximizing blocks in \cref{flow:thm:fidelity} give an $X_n$ with precisely this marginal.
For parallel and general strategies, slot averaging makes $M$ commute with $\Pi$.
Extend $X_n$ by zero and take
\[
 X\coloneqq X_n+(I-\Pi)M(I-\Pi)\otimes I_{\reg R}/d .
\]
This preserves the marginal $M$ and the score, proving~\eqref{models:common}.
\end{proof}

\begin{example}[Two qubit queries]\label{models:example}
Write $+\coloneqq(2)$, $-\coloneqq(1,1)$, $x\coloneqq p_{+\,(3)}$ and $y\coloneqq p_{+\,(2,1)}$.
For $B_+=[a]$ and $B_-=[b]$ the balances give $x=8a/9$ and $y=x/8+1/4-b$.
Thus at $x=0$ a sequential circuit has $y\leq1/4$.
For general processes, the swap~\eqref{pre:swap} in~\eqref{models:paths} gives $R^{(3)\beta}=H^{+\beta}$ and, using~\eqref{models:read},
\[
 (H^{\lambda\beta})_{\lambda,\beta=+,-}
 =\begin{pmatrix}2x&4-6x\\(16y-2x)/3&4-16y+2x\end{pmatrix},
 \qquad
 \begin{aligned}
 R^{(2,1)+}&=\diag(4y,4(x+y)/3),\\
 R^{(2,1)-}&=\diag(4-12y,4(1-x-y)).
 \end{aligned}
\]
Hence positivity is equivalent to $0\leq x\leq2/3$ and $0\leq y\leq1/3$.
By~\eqref{models:common}, the fidelity and its gradient at the upper left corner satisfy
\[
 f(x,y)\coloneqq\frac{3x}{8}+\frac14\bigl(\sqrt{3y}+\sqrt{1-x-y}\bigr)^2,\qquad
 \nabla f(0,1/3)=\tfrac18(1-\sqrt6,4+\sqrt6).
\]
Since $f$ is concave, its maximum is $f(0,1/3)=(1+\sqrt{2/3})^2/4$, attained with $b=-1/12$.
\end{example}

\clearpage
\subsection{Rank reduction for general processes}\label{models:rank}

\begin{proposition}[Rank two suffices]\label{models:prop:rank}
For general processes we may keep the marginal $M$ and scalar transfers $t$ fixed and choose every block in~\eqref{models:transfer} of the form
\[
 B_\lambda=\epsilon_1\proj{u_1}+\epsilon_2\proj{u_2},
 \qquad \ket{u_j}\in\RR^{\RC(\lambda)},\quad \epsilon_j\in\{1,-1\}.
\]
\end{proposition}

\begin{proof}
Fix $\lambda\vdash_d n$ with $r\coloneqq|\RC(\lambda)|\geq2$ and undo the rescaling~\eqref{prob:normalized} to obtain $G$.
The diagonals of $B_\lambda$ and $\Racah_\lambda B_\lambda\Racah_\lambda^{\mathsf T}$ specify the values of $q(z)\coloneqq\bra{L_\lambda(z)}G\ket{L_\lambda(z)}$ at the physical corners by~\eqref{flow:block-masses}, which is linear in $G$.
Thus fixing both diagonals is equivalent to fixing $q$, since $\deg q\leq2r-2$ and there are at least $2r$ such corners.

If $q$ has constant sign, \cref{flow:prop:block}(c) applies to $q$ or $-q$.
Otherwise $q$ has a real linear factor, so products of its real irreducible factors attain every degree from $0$ to $\deg q$.
We can therefore write $q=fg$ with $\deg f,\deg g\leq r-1$ and use $4q=(f+g)^2-(f-g)^2$.
In either case interpolation~\eqref{flow:block-entry} gives a real matrix of rank at most two with the same $q$.

We now lift every change of $G$ preserving $q$ to a change of $H$ preserving~\eqref{models:signed}.
Fix $b\in\RC(\lambda)$, put $\mu\coloneqq\lambda-b$ and, for each $a\ne b$, choose a path $T_a$ to $\lambda-a-b$.
On the path spaces of $(\reg O^{n-2}\reg P,\reg I^n)$ take any skew-Hermitian $D$ supported on the span of
\[
 \ket{x_a}\coloneqq\ket{T_a\to\mu}\otimes\ket{T_a\to\lambda-a\to\lambda}
 \qquad(a\in\RC(\lambda)\setminus\{b\}).
\]
Extend $D$ by identities on the Weyl factors.
For the swap $\tau$ of the last two inputs, set $\Delta H\coloneqq[D,\tau]\otimes I_{\reg O_{n-1}}$.
Exchanging the last two slots negates $\Delta H\otimes I_{\reg O_n}$, so its slot average vanishes.
By~\eqref{pre:swap}, the commutator connects only distinct penultimate input shapes.
Thus $\Tr_{\reg I_n}\Delta H=0$ by~\eqref{gauge:trace}, and~\eqref{models:transfer} leaves $t$ and all blocks except $B_\lambda$ unchanged.
Both diagonals are therefore fixed by the balances.

Let $C$ apply $V_{\mu\lambda}\otimes I$ at level $n-1$, discard unequal path pairs and send each equal pair ending in cell $a$ to $\ket{\lambda-a}$.
By~\eqref{models:transfer}, $\Delta G=(s(\lambda)/d^n)C[D,\tau]C^\dagger$.
With $\xi_a\coloneqq(c_a-c_b)^{-1}$ and $\eta_a\coloneqq\sqrt{1-\xi_a^2}$, the two swaps in~\eqref{pre:swap} give
\[
 C\ket{x_a}=\eta_a\ket{\lambda-a},\qquad
 C\tau\ket{x_a}=\eta_a\xi_a(\ket{\lambda-a}-\ket{\lambda-b}).
\]
Thus for $a,a'\ne b$,
\[
 \Delta G[\lambda-a,\lambda-a']
 =\frac{s(\lambda)}{d^n}\eta_a\eta_{a'}(\xi_{a'}-\xi_a)\bra{x_a}D\ket{x_{a'}} .
\]
Since the $\xi_a$ are distinct, real skew-symmetric $D$ gives $\binom{r-1}{2}$ independent changes.
These exhaust the real symmetric kernel of $G\mapsto q$.
Indeed, products of coordinates of $\ket{L_\lambda(z)}$ span the polynomials of degree at most $2r-2$, so the kernel has dimension $r(r+1)/2-(2r-1)=\binom{r-1}{2}$.
Finally $D=\mathrm i\proj{x_a}$ changes only the imaginary part of the pair $a,b$, by a nonzero multiple of $\eta_a^2\xi_a$.
Varying $b$ covers all pairs.
\end{proof}

\begin{example}[Both signs are necessary]\label{models:rank-example}
For $n=3$, $d=2$, let $A,B$ be the paths to $\lambda=(2,1)$ through $(2),(1,1)$, respectively.
Take $H=I$ except for $H^{\lambda\lambda}\coloneqq I-2(\ket{AA}\!\bra{BB}+\ket{BB}\!\bra{AA})$.
The distinct parents preserve the trace constraint.
For $\nu=(3,1),(2,2)$ put $\ket{\psi_\nu}\coloneqq(V_{\lambda\nu}\otimes I)(\ket{AA}+\ket{BB})/\sqrt2$.
Then $R^{\nu\lambda}\succeq I-2\operatorname{Av}_{\nu\lambda}(\proj{\psi_\nu})\succeq0$.
Indeed, the transposition $(1,2)$ fixes $\ket{\psi_\nu}$, excluding the sign representation, and $|\braket{v_{\nu|\lambda}}{\psi_\nu}|^2$ equals $(1/3+1)^2/4$ and $(1-1)^2/4$, respectively, by~\eqref{pre:swap}.
On the remaining two-dimensional irreducibles each eigenvalue of the averaged projector occurs at least twice, so it is at most $1/2$ by the trace.

By~\eqref{models:transfer}, in parent order $(2),(1,1)$,
\[
 B_\lambda=\begin{pmatrix}1/12&-1/(2\sqrt3)\\-1/(2\sqrt3)&1/4\end{pmatrix},
 \qquad \det B_\lambda=-1/16 .
\]
The final probabilities force this real part.
Indeed, $(3)\to(4)$ fixes $B_{(3)}$, and $(3)\to(3,1)$ then fixes $t_{(2)\to\lambda}((1,3))$.
This is the only scalar move from the two incoming edges of $\lambda$, so both diagonal entries are fixed.
The edge $\lambda\to(2,2)$ receives no scalar transfer, so its Racah row $(\sqrt3/2,-1/2)$ fixes the real off-diagonal entry.
An imaginary part can only decrease the determinant.
\end{example}

\end{document}